\documentclass[aps,prx,reprint,superscriptaddress,floatfix,longbibliography]{revtex4-2}
\usepackage[T1]{fontenc}
\usepackage{lmodern}
\usepackage[utf8]{inputenc}
\ifdefined\pdfgentounicode
  \input{glyphtounicode}\pdfgentounicode=1
\fi
\usepackage{amsmath,amssymb,amsthm}
\usepackage{mathtools}
\usepackage{array}[=2016-10-06]
\usepackage{tikz,pgfplots}
\pgfplotsset{compat=1.17}
\usetikzlibrary{arrows.meta,positioning,calc,decorations.pathreplacing}
\usepgfplotslibrary{fillbetween}
\makeatletter
\@ifl@t@r\fmtversion{2023-06-01}{%
  \def\label#1{\@bsphack
     \begingroup
     \UseHookWithArguments{label}{1}{#1}%
     \protected@write\@auxout{}%
         {\string\newlabel{#1}{{\@currentlabel}{\thepage}%
         {\@currentlabelname}{\@currentHref}{\@kernel@reserved@label@data}}}%
  \endgroup
  \@esphack}%
  \let\ltx@label\label}{}
\makeatother
\usepackage{hyperref}
\hypersetup{colorlinks=true,allcolors=blue!60!black,
  pdftitle={What It Costs Quantum Observers to Disagree},
  pdfauthor={Marcel Mordarski and Ismail Akhalwaya}}

\newtheorem{theorem}{Theorem}
\newtheorem{proposition}{Proposition}
\newtheorem{corollary}{Corollary}
\theoremstyle{definition}
\newtheorem{criterion}{Criterion}
\theoremstyle{plain}
\newtheorem{stheorem}{Theorem}

\newtheorem{slemma}[stheorem]{Lemma}
\newtheorem{sproposition}[stheorem]{Proposition}
\newtheorem{scorollary}[stheorem]{Corollary}
\theoremstyle{definition}
\newtheorem{sdefinition}[stheorem]{Definition}
\newtheorem{scriterion}[stheorem]{Criterion}
\newtheorem{sremark}[stheorem]{Remark}

\newcommand{\Tr}{\operatorname{Tr}}
\newcommand{\Fix}{\operatorname{Fix}}
\newcommand{\Fcert}{\mathcal{F}_{\mathrm{cert}}}
\newcommand{\ok}{\textsf{\upshape ok}}
\newcommand{\fail}{\textsf{\upshape fail}}
\newcommand{\B}{\mathcal{B}(\mathcal{H})}
\newcommand{\Zd}{\mathcal{Z}}
\newcommand{\qlow}{q_{\mathrm{low}}}
\newcommand{\GLF}{\mathcal{G}_{\mathrm{LF}}}
\newcommand{\Vis}{\mathcal{V}_{\pm}}
\newcommand{\SN}[1]{Supplementary Note~\ref{S-#1}}
\newcommand{\proofref}[1]{\par{\noindent\raggedright(#1)\par}}
\begin{document}
\title{What It Costs Quantum Observers to Disagree}
\author{Marcel Mordarski}
\email[Corresponding author: ]{marcel.mordarski25@imperial.ac.uk}
\affiliation{Department of Computing, Imperial College London, London SW7 2AZ, United Kingdom}
\author{Ismail Akhalwaya}
\thanks{Visiting supervisor.}
\affiliation{School of Computer Science and Applied Mathematics, University of the Witwatersrand, Johannesburg, WITS 2050, South Africa}

\begin{abstract}
Quantum theory allows an observer to describe another observer and their laboratory as a
quantum system. Frauchiger and Renner showed that agents who borrow certainty from one
another under natural assumptions reach a conclusion that
disagrees with Born probabilities.
This article derives a criterion that decides when one agent may adopt a proposition that
another has established with certainty. Its object is the quantum channel between the
recording of an outcome and the inference that uses it. The leakage of the record across
this channel, an expectation value measurable without tomography, sets the price of the
borrowed certainty: a transfer avoids a sure loss against the recipient's Born probabilities
if and only if the leakage vanishes. Deciding the leakage across an inverse-polynomial gap
is BQP-complete, deciding whether it vanishes is coNQP-complete, and certifying a channel,
unitary or general, across all states that make the record certain is QMA-complete. In the
paradox, the criterion refuses the transfer of a single prediction, whose leakage, weighted
by the probability of the triggering outcome, equals the Born probability of the
contradiction. Licensed propositions are consistent in each recipient's state, and a
leakage--information tradeoff explains why the refused transfer loses half of its certainty.
\end{abstract}
\maketitle

\section{Introduction}
\label{sec:intro}

An observer who measures a quantum system records a definite outcome. A second
observer may treat the first observer's entire laboratory as a quantum system
and assign it a superposition in which no outcome is definite. Quantum theory
licenses both descriptions, and Wigner identified the tension between them
\cite{Wigner1967}, which Deutsch sharpened \cite{Deutsch1985}.

\begin{figure*}[tp]
\centering
\begin{tikzpicture}[font=\small,
  lab/.style={draw,rounded corners,minimum width=3.6cm,minimum height=1.55cm,align=center},
  obs/.style={draw,circle,minimum size=0.9cm,align=center}]
\node[lab] (L1) at (0,0) {laboratory $\bar L$, register $q_0$\\ coin; $\bar F$ records $r$ at $t_1$};
\node[lab] (L2) at (6.6,0) {laboratory $L$, register $q_1$\\ spin; $F$ records $z$ at $t_2$};
\draw[-{Stealth[length=2mm]},thick] (L1.east) -- node[above,font=\footnotesize]{spin prepared} node[below,font=\footnotesize]{according to $r$} (L2.west);
\node[obs] (W1) at (0,2.5) {$\bar W$};
\node[obs] (W2) at (6.6,2.5) {$W$};
\draw[-{Stealth[length=2mm]},dashed] (W1) -- node[right,align=left,font=\footnotesize]{$t_3$: measures $\bar L$\\ as a quantum system} (L1.north);
\draw[-{Stealth[length=2mm]},dashed] (W2) -- node[right,align=left,font=\footnotesize]{$t_4$: measures $L$\\ as a quantum system} (L2.north);
\end{tikzpicture}
\caption{The four agents of the Frauchiger--Renner protocol. The steps occur in
the order $t_1<t_2<t_3<t_4$. At $t_1$, friend $\bar F$ reads a biased coin, records
$r$ and prepares a spin accordingly, and at $t_2$ friend $F$ measures the spin and
records $z$. At $t_3$ and $t_4$, the outside observers $\bar W$ and $W$ measure the
closed laboratories in a basis that contains superpositions of the friends'
records. The solid arrow denotes physical transmission, and the dashed arrows
denote measurements of a whole laboratory. The state \hyperref[eq:psi]{Eq.~(\ref*{eq:psi})} is prepared
by a rotation $R_y\bigl(2\arccos\sqrt{a}\bigr)$ of $q_0$ followed by a Hadamard gate on $q_1$
controlled by $q_0$.}
\label{fig:protocol}
\end{figure*}
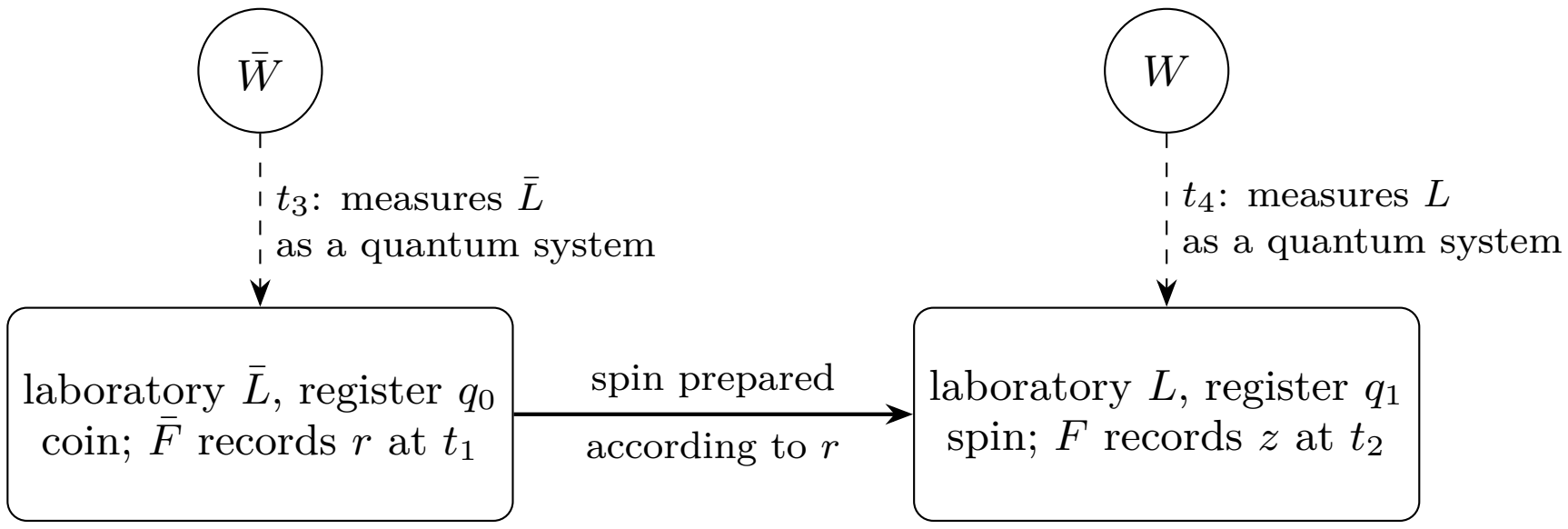

Frauchiger and Renner \cite{Frauchiger2018} turned this tension into a
contradiction by letting observers reason about one another's reasoning. Their
argument places four agents in an extended Wigner's friend scenario
(\hyperref[fig:protocol]{Fig.~\ref*{fig:protocol}}) and shows that no physical theory satisfies three
assumptions together. Assumption (Q) lets an agent apply quantum theory to any system, including laboratories that
contain other agents, and conclude with certainty any outcome of probability one. Assumption
(C) lets certainty be borrowed: an agent who establishes that another agent is certain of a
proposition may adopt that proposition. By assumption (S), a measurement yields a single
outcome. Chained together, the assumptions assign probability zero to a joint outcome to
which the Born rule assigns $\frac{1}{12}$.

The argument prompted further no-go theorems
\cite{Brukner2018,Bong2020,Haddara2023,Schmid2024,Walleghem2025,Ormrod2026,Walleghem2026Free,DelSantoGisin2026}
and analyses of its reasoning
\cite{Pusey2018,Nurgalieva2019,Nurgalieva2020,Utreras2024,Brukner2017,Walleghem2026GHZ,Adlam2026},
photonic tests of the underlying correlations \cite{Proietti2019,Bong2020} and runs of the
reasoning itself on quantum computers \cite{Nurgalieva2023,Zeng2025,Laux2026}. In a recent
protocol, Wigner even uses a friend's laboratory as a universal quantum computer
\cite{Cladera2026}. Most responses give up or restrict one of the three assumptions.
Objective-collapse models reject (Q), as Bohmian analyses \cite{Lazarovici2019} do in the
reading of del Rio and Renner \cite{delRio2024}, while Everettian accounts reject (S),
although it remains debated whether decoherence suffices \cite{Relano2020,Kastner2020}.
QBism, relational quantum mechanics and pragmatist accounts relativise outcomes to the agent
\cite{Fuchs2014,Stacey2019,Rovelli1996,DiBiagio2021,Adlam2023,Healey2018}. Other analyses
turn to the inferences themselves, which may fail to compose across incompatible contexts
\cite{Bub2021,Sudbery2019,Waaijer2021,Zukowski2021,Renes2021} or rest on a memory that a
superobserver disturbs
\cite{Baumann2018,Yang2019,Federico2023,Elouard2021,Cavalcanti2021,BaumannBrukner2024Memory}.
Closest to the present question are proposals that restrict whose certainty may be borrowed.
Lalo\"e accepts a statement only from an agent whose memory holds a definite result
\cite{Laloe2018}, and Polychronakos confines certainty transfer to agents who are not
measured coherently before the predicted outcome \cite{Polychronakos2024}. Narasimhachar
restricts the borrower instead, who must add their own definite observations to the premises
that they impute to others \cite{Narasimhachar2020}.

More recent frameworks address the reasoning between agents directly. In the quantum-circuit
framework of Vilasini and Woods, setting-labelled channels represent the choices of
Heisenberg cuts, and predictions conditioned on distinct cut settings cannot be combined,
which blocks contradictions of the Frauchiger--Renner type \cite{Vilasini2026}. Del Santo,
Manzano and Brukner analyse when observers may adopt and verify state assignments across
information bubbles \cite{DelSantoManzanoBrukner2025}, and Baumann shows how classical
communication interpolates between paradoxical and collapsed regimes
\cite{Baumann2023ClassicalInfo}. A related question is when quantum agents must agree.
Garc\'{\i}a D\'{\i}az, Brandenburger and Scarpa prove that common certainty on a fixed state
forces agreement for commuting measurements and permits disagreement otherwise
\cite{GarciaDiaz2026}. Leifer and Duarte trace the impossibility of agreeing to
disagree, in quantum theory and in generalised probability theories, to how agents condition
on new information \cite{LeiferDuarte2026}.

All of these responses say which inference to give up. They leave open how much a borrowed
certainty costs, where in the chain the cost arises and how hard it is to certify, and
quantitative rules have remained to be formulated \cite{Polychronakos2024}. A ban on
reasoning across ``destructive'' measurements, for instance, gives no verdict for a slightly
rotated one that disturbs the record only in part, while a rule that conditions an inference
on later measurements makes its licence depend on future events \cite{delRio2024}. Circuit
frameworks presuppose cut choices across the whole protocol, which an individual agent may
not know, and agreement theorems, which start from a fixed state, leave out the dynamics
that acts on a friend's memory between recording and inference.

The gap has practical consequences. Agent-like friends already run inside Local Friendliness
circuits on noisy processors \cite{Laux2026}, and quantum networks will pass certified
records between parties who cannot inspect one another's laboratories. Without a local,
measurable rule for the intervening channel, neither theorists nor experimentalists can tell
which shared conclusions remain valid, or what a wrong one costs. Such a rule must state how
much of the certainty attached to a record persists across the channel that follows it, and
how hard that persistence is to certify. It must also meet the desiderata posed for modified
rules of inference \cite{delRio2024,Polychronakos2024}.

This article shows that one Born expectation value, measurable without tomography, sets the
price of borrowing certainty. A recorded proposition is a projector $\Pi_B$, and the process
between its recording and a later inference is a completely positive trace-preserving (CPTP)
map $\Lambda$, the channel. For a state $\rho_B$ that makes the record certain, the leakage
$L(\rho_B)=1-\Tr\bigl[\Lambda(\rho_B)\Pi_B\bigr]$ is the probability that a later reading no
longer returns the record. It equals the largest sure-loss rate that the import incurs on
any proposition excluded by the record, so its vanishing is necessary and sufficient for a
transfer free of Dutch books. Applied to the paradox, the criterion refuses the one transfer
on which the contradiction rests, in which the first friend's prediction crosses the second
friend's own measurement. The leakage of the chain, weighted by the probability of its
trigger, equals the Born probability $\frac{1}{12}$ of the contradiction.

Agents who know less about the channel can rely on two sufficient certificates, one from the
fixed points of the adjoint channel and one from the registers on which the process acts.
Within a recipient's state, the licensed propositions form a filter, which makes them
consistent, and along a chain the decrements add up to the total leakage.
\hyperref[sec:results]{Section~\ref*{sec:results}} develops these results, explains through an information--leakage
tradeoff why the refused transfer loses half of its certainty and determines the complexity
of certification. It then follows borrowed certainty into tests of the absoluteness of
observed events \cite{Bong2020}, where the paradoxical state family violates a genuine Local
Friendliness facet, and on to noisy hardware and the redundant memories of Darwinian
observers. \hyperref[sec:discussion]{Section~\ref*{sec:discussion}} sets the criterion against the desiderata of del Rio
and Renner and against recent frameworks.

\section{Results}
\label{sec:results}

\subsection{The Frauchiger--Renner paradox as a sure-loss game}
\label{sec:game}
A rule for certainty transfer needs a cost against which a transfer can fail.
Restating the contradiction of Frauchiger and Renner as a sequence of bets
supplies one.

Each friend's measurement correlates a memory with the measured system, so
each laboratory occupies the two-dimensional subspace spanned by its two
possible records. An isometric encoding maps a logical qubit onto each
laboratory, and the argument then depends on two registers (\SN{sn:protocol}).
Register $q_0$ holds the coin laboratory of $\bar F$, and $q_1$ the spin laboratory
of $F$. Their joint state is
\begin{equation}
\begin{aligned}
\bigl|\psi(a)\bigr\rangle&\;=\;\alpha\,|00\rangle+\beta\,\bigl(|10\rangle+|11\rangle\bigr),\\
\alpha&\;=\;\sqrt{a},\qquad \beta\;=\;\sqrt{\frac{1-a}{2}},
\end{aligned}
\label{eq:psi}
\end{equation}
where the first label refers to $q_0$ and $a\in(0,1)$ is the probability of heads,
canonically $a=\frac{1}{3}$. Friend $\bar F$ prepares the spin with the controlled-Hadamard
gate $CH=|0\rangle\langle0|_{q_0}\otimes\mathbb{I}_{q_1}+|1\rangle\langle1|_{q_0}\otimes H_{q_1}$, which leaves
the spin in $|0\rangle$ when the coin reads heads, $|0\rangle$, and prepares
$|{\rightarrow}\rangle=H|0\rangle$ when it reads tails, $|1\rangle$. $\bar F$ records the coin as $r$, and $F$ records the spin
in the computational basis as $z$. The outside observers $\bar W$ and $W$ measure
$q_0$ and $q_1$ in the basis $|{\pm}\rangle=\frac{1}{\sqrt{2}}\bigl({|0\rangle\pm|1\rangle}\bigr)$ and obtain
$\bar w$ and $w$. A coherent measurement of a laboratory undoes the friend's
recording, rotates the measured system and reads it. On the encoded qubit, it
amounts to a Hadamard gate $H$ followed by a computational readout. The
result $|{-}{-}\rangle$ is the paradoxical joint outcome $(\ok,\ok)$, with Born
probability
\begin{equation}
p_{\ok\ok}(a)\;=\;\frac{a}{4}.
\label{eq:pokok}
\end{equation}
At the canonical preparation, the inferences 
\begin{align*}
&\Biggl((\bar w=\ok)\Rightarrow \left(z=+\frac{1}{2}\right)\Biggr),\\
&\Biggl(\left( z=+\frac{1}{2}\right)\Rightarrow (r=\text{tails})\Biggr),\\
\text{and}\quad&\Biggl((r=\text{tails})\Rightarrow (w=\fail)\Biggr)
\end{align*}
hold with certainty. Chained by assumption (C),
\begin{equation}
(\bar w=\ok)\Rightarrow \left(z=+\frac{1}{2}\right)\Rightarrow (r=\text{tails})\Rightarrow (w=\fail),
\label{eq:logical_chain}
\end{equation}
they imply that $(\ok,\ok)$ is impossible, which contradicts \hyperref[eq:pokok]{Eq.~(\ref*{eq:pokok})}.

\begin{figure}[tp]
\centering
\begin{tikzpicture}[font=\footnotesize]
\draw[-{Stealth[length=2mm]},thick] (0,0) -- (6.3,0) node[above left]{probability};
\foreach \x/\l in {0/0,5.6/1} \draw (\x,0.12)--(\x,-0.12) node[below]{$\l$};
\draw[thick] (1.4,0.18) -- (1.4,-0.18);
\node[above,align=center] at (0,0.3) {chained inference\\ $q_{\mathrm{chain}}=0$};
\node[anchor=south west,align=left] at (1.5,0.3) {quantum theory\\ $q_{\mathrm{Born}}=\frac{a}{4}$};
\draw[-{Stealth[length=2mm]}] (0.3,-1.05) -- (0.3,-0.25);
\node[anchor=north east,align=right] at (0.55,-1.1) {sells a ticket\\ for $S\varepsilon_1$};
\draw[-{Stealth[length=2mm]}] (1.35,-1.05) -- (1.35,-0.25);
\node[anchor=north west,align=left] at (1.1,-1.1) {buys a ticket\\ for $S\left(\frac{a}{4}-\varepsilon_2\right)$};
\node[draw,rounded corners,align=left,anchor=north,font=\scriptsize] at (2.45,-2.05)
 {outcome $(\mathsf{ok},\mathsf{ok})$: unit payouts cancel ($+S-S=0$)\\
  any other outcome: neither ticket pays out ($0$)\\
  net return in every case: $-S\bigl({\frac{a}{4}-\varepsilon_1-\varepsilon_2}\bigr)$};
\end{tikzpicture}
\caption{A Dutch book against an agent who chains the Frauchiger--Renner
inference. The agent holds two probabilities for the paradoxical outcome,
$q_{\mathrm{chain}}=0$ from the chain and $q_{\mathrm{Born}}=\frac{a}{4}$ from quantum
theory, and accepts one transaction at each. The payouts of the two tickets
cancel, so the net return is the difference of the premiums, which is negative
for every outcome. The probability axis is schematic, with
$q_{\mathrm{Born}}=\frac{a}{4}\leqslant\frac{1}{4}$ placed within its first quarter.}
\label{fig:book}
\end{figure}
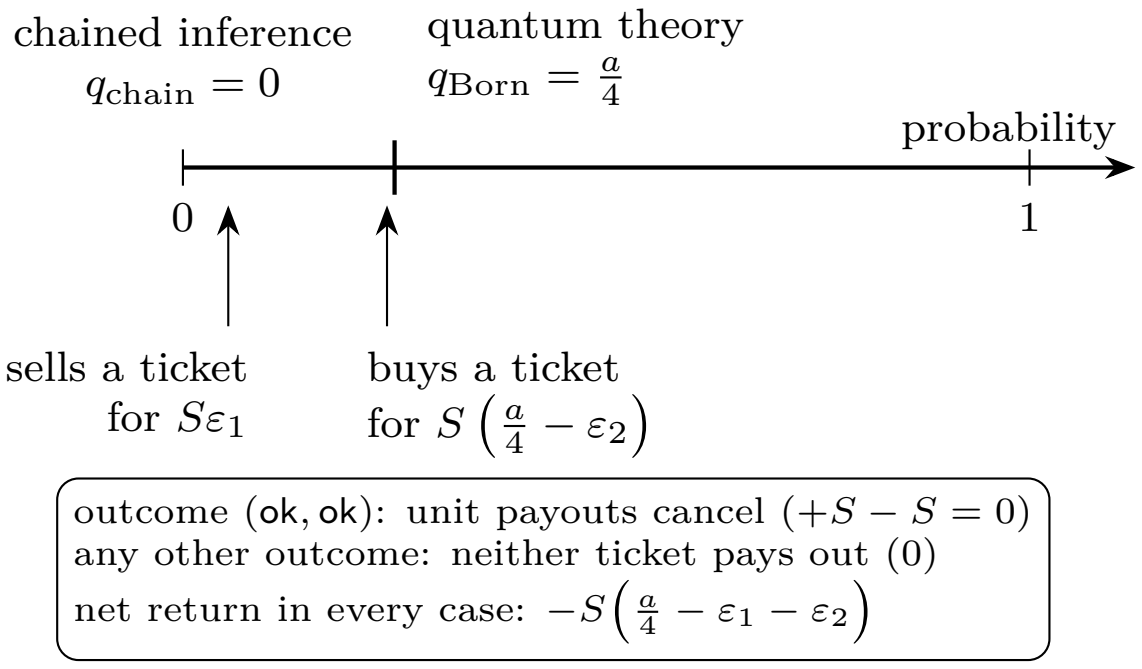

Operationally, the contradiction is a sure-loss game. Following Ramsey and de
Finetti \cite{deFinetti1937}, the probability that an agent assigns to an event
is the fair price of a ticket that pays one unit if the event occurs. A Dutch
book is a portfolio of such tickets, each fair at the agent's own prices, that
loses money under every measurement outcome, whatever the agent's luck. A price assignment avoids Dutch books if and
only if it obeys the axioms of probability \cite{deFinetti1937,Kemeny1955}.
Coherence across all measurements on a Hilbert space, together with Gleason's
theorem, makes these prices Born probabilities \cite{Caves2002,Pitowsky2003}. An agent who chains (C) assigns
$q_{\mathrm{chain}}(\ok,\ok)=0$, whereas (Q) gives $q_{\mathrm{Born}}(\ok,\ok)=\frac{a}{4}>0$, and the same event receives two
incompatible prices. For a stake $S>0$ and margins
$\varepsilon_1,\varepsilon_2>0$ with $\varepsilon_1+\varepsilon_2<\frac{a}{4}$, the agent sells a
ticket on $(\ok,\ok)$ for $S\varepsilon_1$ and buys one for $S\bigl({\frac{a}{4}-\varepsilon_2}\bigr)$.
The two transactions return $-S\bigl({\frac{a}{4}-\varepsilon_1-\varepsilon_2}\bigr)$
whatever the outcome (\hyperref[fig:book]{Fig.~\ref*{fig:book}}). Cost, here and below, means this
decision-theoretic rate of sure loss per unit stake under fair-betting commitments, as
distinct from a thermodynamic or energetic expenditure. Assumption (Q) makes an agent's own
Born assignment authoritative
\cite{Frauchiger2018}, which means that importing certainty through (C) forces the agent to hold both prices (\SN{sn:game}). The two prices may also be held at
different times: a policy announced before the run, to adopt $w=\fail$ whenever $\bar w=\ok$
occurs, loses at the same rate (\hyperref[thm:soundcomplete]{Theorem~\ref*{thm:soundcomplete}}).

In the repeated game, each round runs the protocol once, the agent posts prices, and an
adversarial bookmaker or a strictly proper scoring rule settles the account. Keeping the
coin bias $a\in(0,1)$ free turns the single paradox at $a=\frac{1}{3}$ into a continuous
family of games, whose sure-loss rate $\frac{a}{4}$, scoring penalties and certainty gap
vary smoothly (Supplementary Notes~\ref{S-sn:protocol} and~\ref{S-sn:game}). Proper scoring
rules penalise an agent who reports only $q_{\mathrm{chain}}=0$. The report raises the
expected quadratic penalty by $p_{\ok\ok}^{2}$ per round, and its logarithmic penalty,
infinite in expectation, is realised at the first occurrence of $(\ok,\ok)$, after
$\frac{1}{p_{\ok\ok}}$ rounds on average (\SN{sn:scoring}). Two sure-loss rates recur in
what follows. The rate $\frac{a}{4}$, or $\frac{1}{12}$ canonically, belongs to the terminal
outcome $(\ok,\ok)$, and $\frac{1}{2}$ is the loss of a single transfer across a perfect
complementary readout. The factor $\frac{1}{6}$ between them is the probability of the
trigger $\bar w=\ok$ (\hyperref[sec:fr]{Section~\ref*{sec:fr}}).

\subsection{The certainty-transfer criterion and the channel-modelling hierarchy}
\label{sec:criterion}
The game prices the chained inference as a whole. Finding where along the chain the
certainty is lost requires a price for each step, attached to the channel that acts on a
record between its creation and its use.

Suppose that agent $B$ performs a measurement and stores the outcome in a
memory register. The outcome makes a projector $\Pi_B$ true, which is either the
stored value itself or a prediction that the outcome makes certain about another
system. It is called the record in both cases. Call a state
$\rho_B$ \emph{$\Pi_B$-certain} when $\Tr[\rho_B\Pi_B]=1$, equivalently
$\operatorname{supp}\rho_B\leqslant\Pi_B$ (Lemma~\ref{S-lem:support}). The state assignment
$\rho_B$ of $B$ at the time of recording is $\Pi_B$-certain, and every event $\Pi_E$
that the record excludes, $\Pi_E\Pi_B=0$, has probability zero in $B$'s
description.

Between this recording and an inference by a second agent $A$, the joint system
evolves under a CPTP map $\Lambda$ \cite{Nielsen2010}, the \emph{intervening channel}. It
comprises all operations by $A$, including $A$'s own measurement, all operations
by third parties and all decoherence in the causal past of the inference. Its adjoint $\Lambda^{\dagger}$, defined by
$\Tr\bigl[\Lambda(\rho)X\bigr]=\Tr\bigl[\rho\,\Lambda^{\dagger}(X)\bigr]$, describes the same evolution in the
Heisenberg picture. Under this propagation model, $A$'s reference state is
$\rho_A=\Lambda(\rho_B)$. If $A$ imports $B$'s certainty, $A$ adopts the prices
$q_{\mathrm{import}}(\Pi_B)=1$ and $q_{\mathrm{import}}(\Pi_E)=0$, while $\rho_A$ assigns the
Born prices $\Tr[\rho_A\Pi_B]$ and $\Tr[\rho_A\Pi_E]$.

\begin{criterion}[Certainty transfer]
\label{crit:cp}
A channel $\Lambda$ acting on $\rho_B$ is allowed if and only if the import admits no
Dutch book against the Born prices of $\rho_A$. The bets considered are those on
$\Pi_B$ and on every excluded event. Equivalently, the channel is allowed if and only if the
\emph{leakage} vanishes,
\begin{equation}
L(\rho_B)\;\coloneqq\;1-\Tr\bigl[\Lambda(\rho_B)\,\Pi_B\bigr]=0 .
\label{eq:criterion}
\end{equation}
If $B$ holds the record only with probability $\Tr[\rho_B\Pi_B]=1-\varepsilon_B$, every
proposition $\Pi\geqslant\Pi_B$ retains a post-channel Born probability of at least
$\qlow\coloneqq1-D_{\Pi_B}(\rho_B;\Lambda)$, so purchasing a ticket on $\Pi$ at a price
$p\leqslant\qlow$ never exceeds its post-channel Born value. Here
$D_{\Pi_B}(\rho_B;\Lambda)=1-\Tr\bigl[\Lambda(\rho_B)\Pi_B\bigr]=\varepsilon_B+\Delta(\rho_B)$ is the
total deficit, and $\Delta(\rho_B)=\Tr\Bigl[{\rho_B\bigl(\Pi_B-\Lambda^{\dagger}(\Pi_B)\bigr)}\Bigr]$ is the
signed decrement across the channel.
\end{criterion}
\proofref{Proof in \SN{sn:criterion}, Theorem~\ref{S-thm:sc}.}

When the record or the channel must be
named, the leakage is written $L_{\Pi_B}(\rho_B;\Lambda)$. It equals the largest sure-loss rate over excluded events (\hyperref[thm:soundcomplete]{Theorem~\ref*{thm:soundcomplete}}).
The criterion tests consistency relative to the specified model $\rho_A=\Lambda(\rho_B)$, and observers with different state
assignments can each apply it. An agent who holds side
information, or who conditions on a further outcome, specifies the corresponding conditional
state and channel (Proposition~\ref{S-prop:selective}).

Throughout, $\Pi_B$ is an operationally fixed proposition with a prescribed readout. The
leakage measures the loss of certainty in this proposition, as distinct from an irreversible
loss of information: an arbitrary decoding may still recover from the output what the
prescribed readout no longer returns. This distinction raises a natural objection. If the
intervening channel is a known unitary $U$, $A$ could track the record covariantly and
replace $\Pi_B$ by $U\Pi_BU^{\dagger}$. A coherent measurement, however, is a unitary
followed by a readout, whose non-selective form is the dephasing channel
$\Zd(\sigma)=\sum_z|z\rangle\langle z|\sigma|z\rangle\langle z|$. Since
$\Zd^{\dagger}(\Pi_B)=\Pi_B$ for a computational-basis record,
$L(\rho_B;\Zd\circ U)=L(\rho_B;U)$. After a bit flip $U=X$, the relabelled
projector $|0\rangle\langle0|$ remains certain, but after a Hadamard gate the readout leaves $\Zd\bigl(H|1\rangle\langle1|H\bigr)=\frac{\mathbb{I}}{2}$, under which no non-trivial
projector is certain (Proposition~\ref{S-prop:dephasing}). Relabelling thus rescues a
permutation of the record values and fails for a rotation into a complementary
basis.

The propagation model may itself be uncertain. If several cut-labelled channels
$\{\Lambda^{(x)}\}_x$ could describe the process between recording and inference,
as with the setting-labelled Heisenberg cuts of Ref.~\cite{Vilasini2026}, the
relevant quantity is the cut leakage
\begin{equation*}
L_{\mathrm{cut}}(\rho_B)\;\coloneqq\;\max_x L_{\Pi_B}\bigl(\rho_B;\Lambda^{(x)}\bigr).
\end{equation*}
The import avoids a Dutch book for every candidate cut if and only if
$L_{\mathrm{cut}}(\rho_B)=0$, and $L_{\mathrm{cut}}(\rho_B)$ is the largest sure-loss rate
from ignoring the cut dependence (Proposition~\ref{S-prop:cutrobust}).
Each leakage is one Born expectation value, which a laboratory with access to
the realised channel measures directly, and the dephased readout returns the same
value for a computational-basis record (Proposition~\ref{S-prop:dephasing}). Measuring it audits whether the realised dynamics preserved the record and turns the
dependence on the cut into a quantitative, experimentally testable cost.

$B$'s apparatus and reasoning enter only through $\Pi_B$, which leaves the channel as
all that $A$ must model or probe. Two stricter criteria serve agents who lack a model of the channel and
the state and cannot measure the leakage directly (\SN{sn:criterion}).

\begin{criterion}[Defect]
\label{crit:defect}
A channel $\Lambda$ is guaranteed to be allowed for every $\Pi_B$-certain state if its
defect vanishes,
\begin{equation}
\delta \;=\; \bigl\| \Lambda^{\dagger}(\Pi_B) - \Pi_B \bigr\|_{\infty}\;=\;0 .
\label{eq:defect}
\end{equation}
The record then lies in the fixed-point set $\Fix(\Lambda^{\dagger})$ of the
adjoint map.
\end{criterion}
\proofref{Proof in \SN{sn:criterion}, Lemma~\ref{S-lem:implications}.}

\begin{figure*}[tp]
\centering
\begin{tikzpicture}[font=\small,
  reg/.style={draw,minimum width=1.25cm,minimum height=0.62cm},
  op/.style={draw,fill=black!8,minimum width=0.9cm,minimum height=0.62cm},
  agent/.style={draw,rounded corners=2pt,minimum width=3.15cm,minimum height=0.95cm,align=center,font=\footnotesize},
  bad/.style={dashed,thick,-{Stealth[length=2mm]}},
  again/.style={densely dotted,thick,black!60,-{Stealth[length=2mm]}}]
\node[anchor=west,font=\bfseries] at (-0.25,3.05) {a};
\node[reg] (s1) at (0.9,2.2) {system};
\node[reg] (m1) at (0.9,1.4) {memory};
\node[op]  (o1) at (3.3,2.2) {$U$};
\draw (s1) -- (o1) -- (5.3,2.2);
\draw (m1) -- (5.3,1.4);
\node[anchor=west,align=left] at (5.5,1.8) {record undisturbed: $\delta=\eta=0$, $L=0$,\\ no Dutch book, import licensed};
\node[reg] (s2) at (0.9,0.35) {system};
\node[reg] (m2) at (0.9,-0.45) {memory};
\node[op]  (o2) at (3.3,-0.45) {$H$};
\draw (s2) -- (5.3,0.35);
\draw (m2) -- (o2) -- (5.3,-0.45);
\node[anchor=west,align=left] at (5.5,-0.05) {record rotated: $\delta=\frac{1}{\sqrt{2}}$, $L=\eta=\frac{1}{2}$,\\ Dutch book exists, import refused};
\draw[decorate,decoration={brace,amplitude=4pt,mirror}] (2.3,-0.95) -- (4.3,-0.95)
  node[midway,below=4pt,align=center]{channel $\Lambda$ in the causal\\ past of $A$'s inference};
\node[align=center] at (1.85,3.05) {agent $B$ records $\Pi_B$};
\node[align=center] at (4.9,3.05) {agent $A$ infers};
\begin{scope}[yshift=-7.70cm]
\node[anchor=west,font=\bfseries] at (-0.25,5.3) {b};
\node[anchor=west] at (0.15,5.3) {\textbf{Sets of licensed channels}, nested as $S_3\subsetneq S_2\subsetneq S_\eta\subsetneq S_1$};
\node[anchor=west,font=\footnotesize] at (0.15,4.8) {Criterion~\ref{crit:support} $\Rightarrow$ Criterion~\ref{crit:defect} $\Rightarrow$ $\eta=0$ $\Rightarrow$ Criterion~\ref{crit:cp}: each condition implies the next one outward};
\draw[thick,rounded corners=9pt] (0,-0.39) rectangle (12.6,4.42);
\node[anchor=north west,align=left,font=\footnotesize] at (0.1,4.39)
  {State-specific: no Dutch book for the given state, $L(\rho_B)=0$\\ (channel and state, or one measured expectation value)};
\node[anchor=north east,font=\footnotesize\bfseries] at (12.5,4.39) {$S_1$, Criterion~\ref{crit:cp}};
\draw[thick,dashed,rounded corners=8pt] (0.4,-0.26) rectangle (12.2,3.4);
\node[anchor=north west,align=left,font=\footnotesize] at (0.5,3.37)
  {Sharp subspace preservation, $\eta=0$: no Dutch book for any $\Pi_B$-certain\\ state (channel model; worst-case leakage)};
\node[anchor=north east,font=\footnotesize\bfseries] at (12.1,3.37) {$S_\eta$};
\draw[thick,rounded corners=7pt,fill=black!6] (0.8,-0.13) rectangle (11.8,2.38);
\node[anchor=north west,align=left,font=\footnotesize] at (0.9,2.35)
  {Two-sided QND preservation: $\delta=0$, so $\Pi_B\in\Fix(\Lambda^{\dagger})$,\\ equivalently $\eta_{\Pi_B}=\eta_{\mathbb{I}-\Pi_B}=0$; for finite-dimensional\\ unitary channels it coincides with $\eta=0$, since $\eta=\delta^{2}$};
\node[anchor=north east,font=\footnotesize\bfseries] at (11.7,2.35) {$S_2$, Criterion~\ref{crit:defect}};
\draw[thick,rounded corners=5pt,fill=black!14] (1.2,0.0) rectangle (11.4,0.98);
\node[anchor=north west,align=left,font=\footnotesize] at (1.3,0.95)
  {Disjoint support: no operation acts on the register of $\Pi_B$,\\ so $[K_i,\Pi_B]=0$ (list of registers)};
\node[anchor=south east,font=\footnotesize\bfseries] at (11.3,0.03) {$S_3$, Criterion~\ref{crit:support}};
\draw[{Stealth[length=2.2mm]}-{Stealth[length=2.2mm]},thick] (13.05,-0.39) -- (13.05,4.42);
\node[anchor=north west,align=left,font=\footnotesize] at (13.3,4.47)
  {\textbf{outward}\\ weaker condition\\ more channels licensed\\ more information needed\\ (state and channel,\\ or a measurement)};
\node[anchor=south west,align=left,font=\footnotesize] at (13.3,-0.44)
  {\textbf{inward}\\ stricter condition\\ fewer channels licensed\\ less information needed\\ (register list only)};
\end{scope}
\begin{scope}[yshift=-9.85cm]
\node[anchor=west,font=\bfseries] at (-0.25,1.3) {c};
\node[agent] (fb) at (1.6,0) {$\bar F$ reads a coin,\\ records $r$};
\node[agent] (f)  at (6.05,0) {$F$ measures a spin,\\ records $z$};
\node[agent,fill=black!8] (wb) at (10.5,0) {$\bar W$ measures\\ $\bar F$'s whole laboratory};
\node[agent,fill=black!8] (w)  at (14.95,0) {$W$ measures\\ $F$'s whole laboratory};
\draw[bad] (fb) -- node[above,font=\scriptsize]{$w=\mathsf{fail}$} node[below,font=\scriptsize,align=center]{$L=\frac{1}{2}$\\ refused} (f);
\foreach \a/\b in {f/wb,wb/w}
  \draw[thick,-{Stealth[length=2mm]}] (\a) -- node[above,font=\scriptsize]{$w=\mathsf{fail}$} node[below,font=\scriptsize]{$\Delta=0$} (\b);
\draw[again] (fb.north) to[out=14,in=166] node[above,font=\scriptsize]{reading $r$ again after $\bar W$'s measurement: $L=\frac{1}{2}$} (wb.north);
\draw[again] (f.south) to[out=-14,in=-166] node[below,font=\scriptsize]{reading $z$ again after $W$'s measurement: $L=\frac{1}{2}$} (w.south);
\path (0,-1.85) -- (16.5,-1.85); 
\end{scope}
\end{tikzpicture}
\caption{The hierarchy of criteria and its verdict on the protocol. \textbf{a}, Agent $B$
stores an outcome before the channel $\Lambda$ acts. If $U$ does not act on the memory,
the leakage vanishes and the import is licensed. A Hadamard gate $H$ on a
rank-one record gives $L=\eta=\delta^{2}=\frac{1}{2}$, which admits a Dutch book.
\textbf{b}, Sets of licensed channels, nested as $S_3\subsetneq S_2\subsetneq S_\eta\subsetneq S_1$
and defined by disjoint support (\hyperref[crit:support]{Criterion~\ref*{crit:support}}), two-sided preservation
(\hyperref[crit:defect]{Criterion~\ref*{crit:defect}}), sharp subspace preservation ($\eta=0$) for every
$\Pi_B$-certain state, and \hyperref[crit:cp]{Criterion~\ref*{crit:cp}} for the given state. Outer sets license
more channels and need more information, up to a model of the channel and the
state or a measured leakage, whereas the innermost needs only a list of
registers. For finite-dimensional unitary channels, $\eta=\delta^{2}$, so $S_2$ and
$S_\eta$ coincide. \textbf{c}, The transfers of the protocol (\hyperref[sec:fr]{Section~\ref*{sec:fr}}).
Straight arrows pass $\bar F$'s prediction $w=\fail$ along the chain. The
contradiction rests on the first, dashed transfer, which crosses $F$'s own
measurement and which \hyperref[crit:cp]{Criterion~\ref*{crit:cp}} refuses. The solid transfers satisfy
\hyperref[crit:support]{Criterion~\ref*{crit:support}} and leave the prediction unchanged. Dotted arcs mark later readings of the records $r$ and $z$, outside the chain, which leak
one half once the outside observers have measured.}
\label{fig:rule}
\end{figure*}
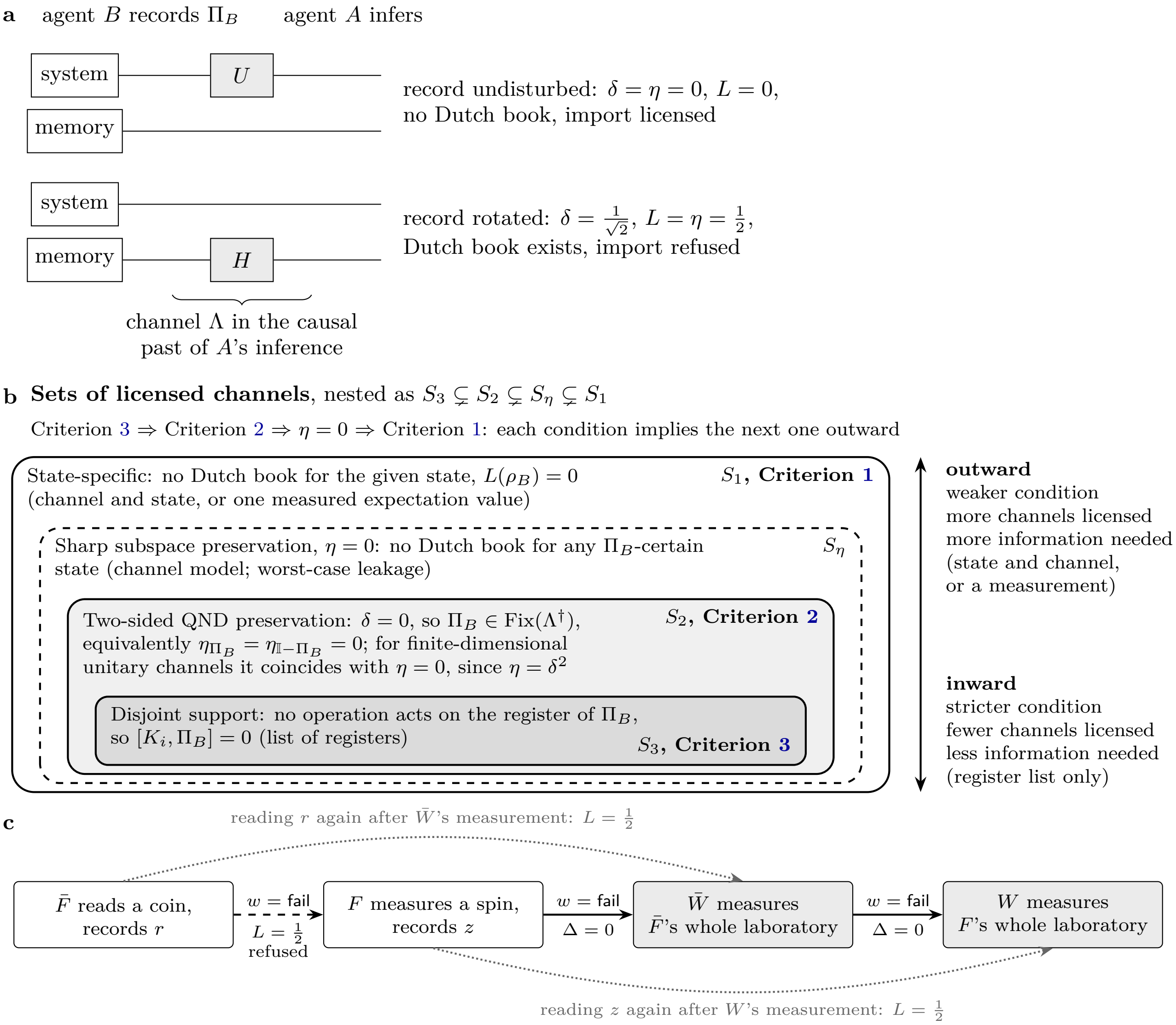

\hyperref[crit:defect]{Criterion~\ref*{crit:defect}} requires only a model of the channel, which then acts as a
quantum non-demolition channel for the record \cite{Braginsky1980}. The sharp
state-independent quantity is the worst-case leakage
\begin{equation*}
\eta\;=\;\Bigl\|\Pi_B\bigl(\mathbb{I}-\Lambda^{\dagger}(\Pi_B)\bigr)\Pi_B\Bigr\|_{\infty}.
\end{equation*}
Every $\Pi_B$-certain state satisfies $0\leqslant L(\rho_B)\leqslant\eta\leqslant\delta$, and $\eta$ is the
supremum of the leakage over such states (Proposition~\ref{S-prop:eta}). The
condition $\eta=0$ preserves the recorded value for every $\Pi_B$-certain state,
which is a one-sided property. The condition $\delta=0$ is equivalent to $\eta=0$ for
both $\Pi_B$ and $\mathbb{I}-\Pi_B$, so it preserves every value of the record
(Proposition~\ref{S-prop:twosided}). The reset channel
$\Lambda(\rho)=\Tr[\rho]\,|0\rangle\langle0|$ with $\Pi_B=|0\rangle\langle0|$ has $\eta=0$ and
$\delta=1$. For a unitary channel on a finite-dimensional space, the two quantities obey the
identity
\begin{equation}
\eta(U)\;=\;\bigl\|(\mathbb{I}-\Pi_B)\,U\,\Pi_B\bigr\|_{\infty}^{2}\;=\;\delta(U)^{2},
\label{eq:etadelta}
\end{equation}
so every $\Pi_B$-certain state has $L(\rho_B)\leqslant\delta^{2}$, and \hyperref[crit:defect]{Criterion~\ref*{crit:defect}}
coincides with $\eta=0$ (Proposition~\ref{S-prop:unitary}). The identity follows from
the two-projection norm formula $\delta^{2}=\max\bigl\{\eta(U),\eta(U^{\dagger})\bigr\}$, and the
two quantities separate only when both $\Pi_B$ and $\mathbb{I}-\Pi_B$ have infinite
rank. If the record is rank
one, $\Pi_B=|b\rangle\langle b|\otimes\mathbb{I}$, and $U=U_R\otimes V$, then
$L(\rho_B)=\eta=\delta^{2}=1-\bigl|\langle b|U_R|b\rangle\bigr|^{2}$, and a non-zero defect
guarantees a Dutch book.

\begin{criterion}[Support]
\label{crit:support}
A channel $\Lambda$ is guaranteed to be allowed if every operation of the channel acts
on registers disjoint from that of the record, or in regions space-like
separated from it.
\end{criterion}
\proofref{Proof in \SN{sn:criterion}, Lemma~\ref{S-lem:implications}.}

\hyperref[crit:support]{Criterion~\ref*{crit:support}} requires only an inventory of the registers on which
each operation acts, and it licenses everyday inferences without quantitative
channel models. Every Kraus operator then commutes with $\Pi_B$, so
\hyperref[crit:support]{Criterion~\ref*{crit:support}} implies \hyperref[crit:defect]{Criterion~\ref*{crit:defect}}, which implies
$\eta=0$ and \hyperref[crit:cp]{Criterion~\ref*{crit:cp}} for every $\Pi_B$-certain state. None of the implications
reverses (Remark~\ref{S-rem:strict}), and \hyperref[fig:rule]{Fig.~\ref*{fig:rule}} shows the hierarchy.
Only \hyperref[crit:cp]{Criterion~\ref*{crit:cp}} refuses a transfer. \hyperref[crit:defect]{Criteria~\ref*{crit:defect}}
and~\hyperref[crit:support]{\ref*{crit:support}} are one-way shortcuts that approve safe channels
with less information; failing them never disqualifies a channel. The
controlled-Hadamard gate of the protocol fails \hyperref[crit:support]{Criterion~\ref*{crit:support}} yet passes
\hyperref[crit:defect]{Criterion~\ref*{crit:defect}} (\hyperref[sec:fr]{Section~\ref*{sec:fr}}), and a qutrit channel with $\delta=\eta=1$ can
still have $L(\rho_B)=0$ (Proposition~\ref{S-prop:incomplete}).

\subsection{Operational soundness, completeness and consistency}
\label{sec:soundcomplete}

A criterion phrased in bets is useful only if its verdicts are tight and the statements that
it licenses never contradict one another. Tightness comes first. \hyperref[crit:cp]{Criterion~\ref*{crit:cp}}
neither licenses an import that permits a Dutch book nor refuses a safe one, and the leakage
bounds the loss on every excluded proposition.

\begin{theorem}[Operational soundness and completeness]
\label{thm:soundcomplete}
Let $\Tr[\rho_B\Pi_B]=1$, and let $\Pi_E$ be excluded by $B$'s record. Importing $B$'s
certainty assigns $q_{\mathrm{import}}(\Pi_E)=0$, whereas $\rho_A=\Lambda(\rho_B)$ assigns
$p_E=\Tr[\rho_A\Pi_E]$. Whenever $p_E>0$, these prices admit a Dutch book whose
certain loss per unit stake approaches $p_E$, and
\begin{equation}
\begin{aligned}
p_E&\;\leqslant\;\max_{\Pi_{E'}:\,\Pi_{E'}\Pi_B=0}\Tr\bigl[\rho_A\Pi_{E'}\bigr]\;=\;L(\rho_B)\\
&\;\leqslant\;\eta\;\leqslant\;\delta,\\
p_E&\;\leqslant\;\bigl\|\Lambda^{\dagger}(\Pi_E)-\Pi_E\bigr\|_{\infty},
\end{aligned}
\label{eq:dutchbound}
\end{equation}
with $\eta=\delta^{2}$ for unitary channels on finite-dimensional spaces. The import
therefore admits no Dutch book on $\Pi_B$ or its excluded events if and only if
$L(\rho_B)=0$, and none for any $\Pi_B$-certain state if and only if $\eta=0$.

The same holds over time. Let $A$ hold only Born prices and announce a policy
before the run, to adopt $\Pi_B$ with certainty upon an outcome $y$ of probability
$p_y$ that leaves $A$ in the state $\rho_{A\mid y}$. The policy admits a
Dutch book whose certain loss approaches $p_y\ell_y$ if the conditional deficit
$\ell_y=1-\Tr[\rho_{A\mid y}\Pi_B]$ is positive, and none if it vanishes. This deficit equals the
selective leakage $L_{\mathrm{sel}}$ of \hyperref[sec:fr]{Section~\ref*{sec:fr}} if the state before the run
makes $\Pi_B$ certain, and the leakage $L_{\mathrm{chain}}$ of \hyperref[thm:budget]{Theorem~\ref*{thm:budget}} if $y$ triggers a chain.
\end{theorem}
\proofref{Proof in \SN{sn:criterion}, Theorems~\ref{S-thm:sc} and~\ref{S-thm:db} and
Proposition~\ref{S-prop:policy}.}

Positivity of $\rho_A$ and $\Pi_E\leqslant\mathbb{I}-\Pi_B$ give $p_E\leqslant L(\rho_B)$, and the
complementary projector attains the bound. Since $L(\rho_B)\leqslant\eta\leqslant\delta$,
\hyperref[crit:defect]{Criterion~\ref*{crit:defect}} is sound, though not necessary
(Proposition~\ref{S-prop:incomplete}).

For the policy, $A$ buys a ticket on ``$y$, and then not $\Pi_B$'' before the run, at
its fair price $p_y\ell_y$. If
$y$ occurs, the policy prices ``not $\Pi_B$'' at zero, so $A$ sells the same ticket at
price zero and the payouts cancel. If $y$ does not occur, the ticket is worthless. Either way, $A$ has
lost the price of the ticket. Books over time go back to Lewis
and Teller \cite{Teller1973,FuchsSchack2012}. Unrestricted (C) is therefore
incoherent as a policy if and only if the deficit is non-zero.

The state $\rho_A=\Lambda(\rho_B)$ already fixes every Born probability after the channel.
The criterion adds a way to check an imported certainty with one expectation value and no
tomography, and to price a policy of adoption before the run. It also separates the
tractable test of one state from the intractable certificate for a channel
(\hyperref[thm:complexity]{Theorem~\ref*{thm:complexity}}).

\begin{theorem}[Consistency within a recipient state]
\label{thm:filter}
Let $\rho_A$ be $A$'s state assignment at the moment of inference. Every sharp
proposition that $A$ holds under \hyperref[crit:cp]{Criterion~\ref*{crit:cp}}, by direct measurement or by an
allowed import, belongs to
$\Fcert(\rho_A)=\bigl\{{\Pi:\Tr[\rho_A\Pi]=1}\bigr\}=\{\Pi:\operatorname{supp}\rho_A\leqslant\Pi\}$. This set is a
proper filter on the lattice of projectors, closed under meets and with least
element $\operatorname{supp}\rho_A$. Since $\Tr\bigl[{\rho_A(\Pi+\Pi')}\bigr]\leqslant1$ for orthogonal projectors,
it contains no two of them, and no contradiction of the Frauchiger--Renner form
can be derived.
\end{theorem}
\proofref{Proof in \SN{sn:consistency}, Theorem~\ref{S-thm:filter}.}

\begin{figure*}[tp]
\centering
\begin{minipage}[t]{0.40\textwidth}
\textbf{a}\par
\centering
\begin{tikzpicture}[font=\small,pt/.style={circle,fill=black,inner sep=1.4pt}]
\draw[thick,rounded corners=9pt,fill=black!8]
  (-2.05,0.95) -- (-2.05,2.9) -- (-0.45,4.6) -- (0.4,4.6) -- (0.4,2.3)
  -- (-1.35,0.95) -- cycle;
\node[pt,label=below:$0$] (z) at (0,0) {};
\node[pt,label={[label distance=0.42cm]left:{$\operatorname{supp}\rho_A$}}] (a) at (-1.7,1.3) {};
\node[pt] (b) at (0,1.3) {};
\node[pt] (c) at (1.7,1.3) {};
\node[pt] (ab) at (-1.7,2.6) {};
\node[pt] (ac) at (0,2.6) {};
\node[pt] (bc) at (1.7,2.6) {};
\node[pt,label=above:$\mathbb{I}$] (one) at (0,3.9) {};
\foreach \x/\y in {z/a,z/b,z/c,a/ab,a/ac,b/ab,b/bc,c/ac,c/bc,ab/one,ac/one,bc/one}
  \draw (\x)--(\y);
\end{tikzpicture}
\end{minipage}\hfill
\begin{minipage}[t]{0.52\textwidth}
\textbf{b}\par
\centering
\begin{tikzpicture}
\begin{axis}[width=7.9cm,height=6.2cm,xmin=0,xmax=0.24,ymin=0,ymax=1.1,
  xlabel={probability $p_1$ of the trigger},ylabel={leakage of the chain, $L_{\mathrm{chain}}$},
  xtick={0,0.0833333,0.1111111,0.1666667},xticklabels={$0$,$\frac{1}{12}$,$\frac{1}{9}$,$\frac{1}{6}$},
  ytick={0,0.5,1},yticklabels={$0$,$\frac{1}{2}$,$1$},clip=false,
  tick label style={font=\footnotesize},label style={font=\small}]
\addplot[fill=black!10,draw=none] coordinates {(0,0) (0.1666667,0) (0.1666667,0.5) (0,0.5)} \closedcycle;
\addplot[thin,domain=0.0757576:0.24,samples=80] {1/(12*x)};
\addplot[thin,dashed,domain=0.1010101:0.24,samples=80] {1/(9*x)};
\addplot[very thick,black!55] coordinates {(0.00000,1.00000) (0.00001,0.99726) (0.00012,0.98907) (0.00060,0.97553) (0.00186,0.95677) (0.00447,0.93301) (0.00903,0.90451) (0.01619,0.87157) (0.02650,0.83457) (0.04032,0.79389) (0.05769,0.75000) (0.07821,0.70337) (0.10095,0.65451) (0.12451,0.60396) (0.14708,0.55226) (0.16667,0.50000)};
\addplot[only marks,mark=*,mark size=2.4pt] coordinates {(0.16667,0.50000)};
\addplot[only marks,mark=x,mark size=3.4pt,very thick] coordinates {(0.00447,0.93301)};
\addplot[only marks,mark=diamond*,mark size=3.2pt] coordinates {(0.11111,1.00000)};
\draw[line width=1.8pt] (axis cs:0,0) -- (axis cs:0.24,0);
\node[anchor=south west,font=\footnotesize] at (axis cs:0.002,0.015) {licensed: $L_{\mathrm{chain}}=0$};
\node[font=\footnotesize] at (axis cs:0.083,0.27) {price $\frac{1}{6}\cdot\frac{1}{2}=\frac{1}{12}$};
\node[anchor=west,font=\footnotesize,align=left] at (axis cs:0.171,0.27) {canonical\\ chain};
\node[anchor=west,font=\footnotesize] at (axis cs:0.115,1.03) {five-cycle, price $\frac{1}{9}$};
\node[anchor=west,font=\footnotesize,align=left] at (axis cs:0.009,0.985) {tilted\\ Hardy, $15^{\circ}$};
\end{axis}
\end{tikzpicture}
\end{minipage}
\caption{Consistency and the cost of a contradiction. \textbf{a}, The Boolean
sublattice of projectors generated by an orthonormal basis of $\mathbb{C}^{3}$. The
propositions that a state $\rho_A$ makes certain form the shaded filter
$\Fcert(\rho_A)$ above $\operatorname{supp}\rho_A$, which contains no two orthogonal
projectors (\hyperref[thm:filter]{Theorem~\ref*{thm:filter}}). \textbf{b}, The price $p_1L_{\mathrm{chain}}$ of a
chain [\hyperref[eq:chainprice]{Eq.~(\ref*{eq:chainprice})}] is the area of the rectangle below and to the left of a
point, shaded for the canonical Frauchiger--Renner chain. Thin curves join
points of equal price, the Born probability of the contradiction in that
protocol (solid) and in the five-cycle argument of \SN{sn:ewfs} (dashed). The
thick grey curve follows the tilted-Hardy family of
\hyperref[prop:postselect]{Proposition~\ref*{prop:postselect}} from the canonical chain at $45^{\circ}$ towards $0^{\circ}$. The
price falls along it because the trigger becomes rare, although the leakage
rises towards one. \hyperref[crit:cp]{Criterion~\ref*{crit:cp}} licenses only chains on the horizontal axis. All
values are computed in closed form.}
\label{fig:consistency}
\end{figure*}
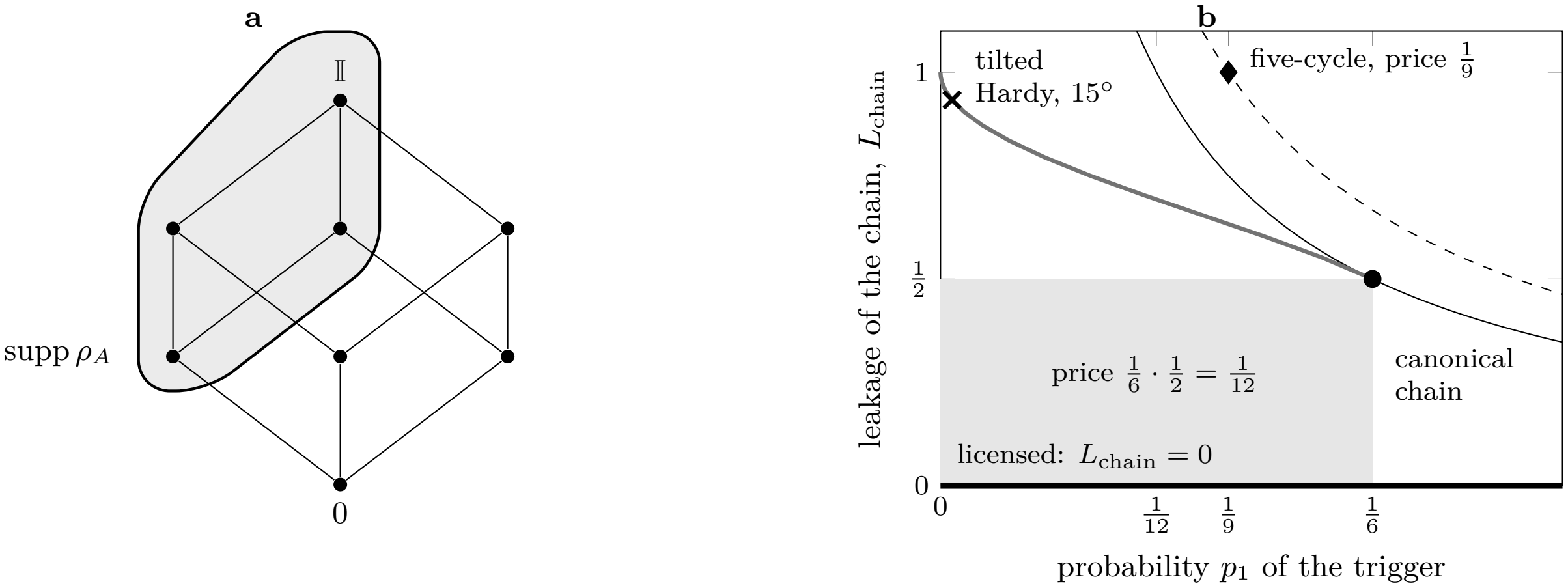

The theorem rules out orthogonal certainties within a fixed recipient state $\rho_A$.
Propositions held in distinct conditioned branches call for the selective analysis of
\hyperref[sec:fr]{Section~\ref*{sec:fr}}. The argument uses only
the order structure of projectors \cite{Birkhoff1936}
(\hyperref[fig:consistency]{Fig.~\ref*{fig:consistency}}a, \SN{sn:consistency}), and therefore applies to every CPTP
channel and to mixed or rank-deficient states. Sharp outcomes are projectors, which the inclusion of their ranges orders into a
lattice with meets and joins. Unsharp outcomes are effects
$0\leqslant E\leqslant\mathbb{I}$, and two effects need not have a greatest lower bound. A
Naimark dilation realises an unsharp measurement as a sharp one on the system and an auxiliary register,
which places all outcomes in one lattice.
Several unsharp measurements are then compared within one filter through a
common dilation.
Consistency cannot rest on the fixed-point set $\Fix(\Lambda^{\dagger})$, which is
closed under multiplication only when a faithful invariant state exists
\cite{Kribs2003,BlumeKohout2008} (Proposition~\ref{S-prop:notalgebra}).

The filter argument also covers relativistic settings. The algebras of local
regions in relativistic quantum field theory are of type III, which admit no
normal semifinite trace and hence no density operators \cite{Takesaki2002,Haag1996}.
The proof uses only normal states and their support projectors, so consistency holds there too (Corollary~\ref{S-cor:vn}).

\begin{theorem}[Cost of a contradiction]
\label{thm:budget}
Let $\Pi$ and $\Pi'$ be orthogonal projectors.
(i) Let $\Pi$ be transferred from a state $\rho_1$ that makes it certain, through channels
$\Lambda_1,\dots,\Lambda_k$ with $\rho_{i+1}=\Lambda_i(\rho_i)$, to a state $\rho_{k+1}$ in which
$\Pi'$ is certain. The signed decrements $\Delta_i=\Tr[\rho_i\Pi]-\Tr[\rho_{i+1}\Pi]$ and the
defects $\delta_i=\bigl\|{\Lambda_i^{\dagger}(\Pi)-\Pi}\bigr\|_{\infty}$ then satisfy
$\sum_i\Delta_i=1\leqslant\sum_i\delta_i$.
(ii) If $\Pi$ and $\Pi'$ are imported into one state assignment
$\sigma=\Lambda(\rho)=\Lambda'(\rho')$ from states $\rho$ and $\rho'$ that make them certain, then
\begin{equation}
\begin{aligned}
1&\;\leqslant\;L_{\Pi}(\rho;\Lambda)+L_{\Pi'}(\rho';\Lambda')\\
&\;\leqslant\;\eta_{\Pi}(\Lambda)+\eta_{\Pi'}(\Lambda')\\
&\;\leqslant\;\delta_{\Pi}(\Lambda)+\delta_{\Pi'}(\Lambda').
\end{aligned}
\label{eq:budget}
\end{equation}
Here $\eta_{\Pi}$ and $\delta_{\Pi}$ denote the worst-case leakage and the defect for the
record $\Pi$, and
$\eta_{\Pi}(\Lambda)+\eta_{\Pi'}(\Lambda')=\delta_{\Pi}(\Lambda)^{2}+\delta_{\Pi'}(\Lambda')^{2}$ for unitary
channels on finite-dimensional spaces. All bounds are attained.
(iii) Let every inference of a chain $P_1\Rightarrow P_2\Rightarrow\dots\Rightarrow P_n\Rightarrow\Pi$ of
projectors hold with certainty in a state $\rho$, so that $P_{i+1}P_i\rho=P_i\rho$ and
$\Pi P_n\rho=P_n\rho$, where neighbouring projectors commute, $\Pi$ commutes with
$P_1$, and $p_1=\Tr[P_1\rho]>0$. Transfer $\Pi$ from the state of the sender who
holds $P_n$ through the selective L\"uders maps of $P_{n-1},\dots,P_1$. Its
decrements then sum to its leakage $L_{\mathrm{chain}}$ given $P_1$, and
\begin{equation}
p_1\,L_{\mathrm{chain}}\;=\;\Tr\bigl[\rho\,P_1(\mathbb{I}-\Pi)\bigr].
\label{eq:chainprice}
\end{equation}
\end{theorem}
\proofref{Proof in \SN{sn:budget}, Theorem~\ref{S-thm:budget}.}

The proof extends part (ii) to several commuting records that entail $\Pi$
through an operator inequality, for which a weaker condition on supports does
not suffice (Remark~\ref{S-rem:twoattain}, Proposition~\ref{S-prop:entailcounter}). In
part (i), a sum of worst-case leakages cannot replace the defect bound
(Remark~\ref{S-rem:serialeta}).

Part (iii) prices a post-selected chain such as \hyperref[eq:logical_chain]{Eq.~(\ref*{eq:logical_chain})} by a telescoping
sum. Weighted by the probability of the trigger, the losses of $\Pi$ in the branch states of
successive recipients add up to one Born probability, that of a run in which the trigger
$P_1$ occurs and the conclusion fails. The maps follow the inferences from the sender of the
conclusion back to the trigger, which is also the order in time of the Frauchiger--Renner
measurements. In the five-cycle argument of \SN{sn:ewfs}, they run against the laboratory
order, so the price there belongs to the measurement contexts alone. If every selective decrement is at most $\epsilon$, the conclusion fails with
probability at most $(n-1)\epsilon$ once the trigger has occurred, which
gives a tolerance on each branch an operational meaning. The identity is stable against imperfect
inferences (Remark~\ref{S-rem:chainstable}) and extends to von Neumann algebras
(Supplementary Note~\ref{S-sn:consistency:vn}).

\subsection{Information--leakage tradeoff}
\label{sec:tradeoff}

A price alone does not explain why an observer's measurement must disturb a record at all. A
classical bit flip has the maximal leakage $L=1$ and yet extracts no information about the
superpositions $|{\pm}\rangle$ of the record basis. What separates quantum complementarity
from classical relabelling is therefore the information gained about the complementary
basis. Just as which-way information reduces fringe visibility, it lowers the contrast of
the remaining record.

Let the values $b=1,\dots,d$ of a record correspond to orthogonal projectors $\Pi_b$
on a memory $R$ of any dimension, with a unit vector $|b\rangle$ in the range of each.
An observer couples $R$ to a probe $E$ through an isometry
$V:\mathcal{H}_R\to\mathcal{H}_R\otimes\mathcal{H}_E$, which induces the memory channel
$\Lambda=\Tr_E[V\cdot V^{\dagger}]$ and the probe channel $\Lambda_E=\Tr_R[V\cdot V^{\dagger}]$. The
leakage $L_b=1-\Tr\bigl[\Lambda(|b\rangle\langle b|)\Pi_b\bigr]$ of value $b$ has the mean
$\bar L=\frac{1}{d}\sum_bL_b$. For another orthonormal basis $\{|x_k\rangle\}$ of the span of
the $|b\rangle$, let $c=\max_{b,k}\bigl|\langle b|x_k\rangle\bigr|^{2}$, and let $p_{\mathrm g}$ be the optimal
probability of guessing a uniformly random $k$ from the probe state
$\Lambda_E(|x_k\rangle\langle x_k|)$.

\begin{theorem}[Information--leakage tradeoff]
\label{thm:tradeoff}
Every isometry $V$ satisfies
\begin{equation}
\frac{p_{\mathrm g}}{c}\;\leqslant\;\Bigl(\sqrt{1-\bar L}+\sqrt{(d-1)\bar L}\,\Bigr)^{2}
\label{eq:tradeoffd}
\end{equation}
for $\bar L\leqslant1-\frac{1}{d}$, and for every $\bar L$ if $\sum_b\Pi_b=\mathbb{I}$. For a qubit memory
with the values $0$ and $1$ and the complementary states $|{\pm}\rangle$, which the probe
distinguishes with bias $\Vis=2p_{\mathrm g}-1$, it takes the sharper form
\begin{equation}
\begin{aligned}
\Vis&\;\leqslant\;\sqrt{(1-L_0)L_1}+\sqrt{L_0(1-L_1)}\\
&\;\leqslant\;2\sqrt{\bar L(1-\bar L)},\\
\text{equivalently}\quad&\Vis^{2}+(1-2\bar L)^{2}\leqslant1 .
\end{aligned}
\label{eq:tradeoff}
\end{equation}
The readouts $V|x_k\rangle=|x_k\rangle|e_k\rangle$ with equal overlaps
$\langle e_j|e_k\rangle=s\in[0,1]$ attain equality for mutually unbiased bases,
$c=\frac{1}{d}$, in every dimension. For $d=2$, they are the weak complementary readouts
$V_\gamma|{\pm}\rangle=|{\pm}\rangle\bigl(\cos\gamma\,|0\rangle\pm\sin\gamma\,|1\rangle\bigr)$ with
$\gamma\in\bigl[0,\frac{\pi}{4}\bigr]$, $L_0=L_1=\sin^{2}\gamma$ and $\Vis=\sin2\gamma$.
\end{theorem}
\proofref{Proof in \SN{sn:tradeoff}, Theorem~\ref{S-thm:tradeoff}.}

\begin{figure}[tp]
\centering
\begin{tikzpicture}
\begin{axis}[width=\columnwidth,height=6.3cm,xmin=0,xmax=1.02,ymin=-0.04,ymax=1.08,
    xlabel={mean leakage of the record, $\bar L$},ylabel={bias $\Vis$ (curve), contrast $\hat v_{\pm}$ (markers)},
  tick label style={font=\footnotesize},label style={font=\small},
  legend style={font=\scriptsize,at={(0.08,0.03)},anchor=south west,inner sep=1.5pt,row sep=-1pt},legend cell align=left]
\addplot[name path=bound,thick,domain=0:1,samples=201] {2*sqrt(max(0,x*(1-x)))};
\addlegendentry{bound \hyperref[eq:tradeoff]{Eq.~(\ref*{eq:tradeoff})}}
\path[name path=top] (axis cs:0,1.08) -- (axis cs:1.02,1.08);
\addplot[black!10] fill between[of=bound and top];
\addlegendentry{forbidden}
\addplot[only marks,mark=o,mark size=2.2pt] coordinates {(0.00000,0.00000) (0.00616,0.15643) (0.02447,0.30902) (0.05450,0.45399) (0.09549,0.58779) (0.14645,0.70711) (0.20611,0.80902) (0.27300,0.89101) (0.34549,0.95106) (0.42178,0.98769) (0.50000,1.00000)};
\addlegendentry{ideal $V_\gamma$}
\addplot[only marks,mark=square*,mark size=1.4pt,error bars/.cd,x dir=both,x explicit,y dir=both,y explicit] coordinates {(0.00286,-0.00303) +- (0.00012,0.00224) (0.00894,0.15768) +- (0.00021,0.00221) (0.02773,0.30887) +- (0.00037,0.00213) (0.05704,0.45217) +- (0.00052,0.00199) (0.09773,0.58418) +- (0.00066,0.00181) (0.14809,0.70622) +- (0.00079,0.00158) (0.20905,0.80693) +- (0.00091,0.00132) (0.27407,0.88572) +- (0.00100,0.00104) (0.34659,0.94597) +- (0.00106,0.00073) (0.42203,0.98222) +- (0.00110,0.00042) (0.50028,0.99426) +- (0.00112,0.00024)};
\addlegendentry{emulation, trapped-ion set}
\addplot[only marks,mark=triangle*,mark size=1.8pt,black!60,error bars/.cd,x dir=both,x explicit,y dir=both,y explicit] coordinates {(0.02193,0.00235) +- (0.00033,0.00224) (0.02690,0.15296) +- (0.00036,0.00221) (0.04474,0.29519) +- (0.00046,0.00214) (0.07373,0.43199) +- (0.00058,0.00202) (0.11191,0.56033) +- (0.00070,0.00185) (0.16032,0.67975) +- (0.00082,0.00164) (0.21983,0.77636) +- (0.00093,0.00141) (0.28210,0.85137) +- (0.00101,0.00117) (0.35118,0.91117) +- (0.00107,0.00092) (0.42541,0.94569) +- (0.00111,0.00073) (0.50161,0.95674) +- (0.00112,0.00065)};
\addlegendentry{emulation, superconducting set}
\addplot[only marks,mark=diamond*,mark size=2.6pt] coordinates {(1,0)};
\node[anchor=south east,font=\footnotesize,align=right] at (axis cs:0.99,0.04) {bit flip\\ $X$};
\node[anchor=south,font=\footnotesize,align=center] at (axis cs:0.5,0.62) {Hadamard readout\\ of the protocol, $\bigl(\frac{1}{2},1\bigr)$};
\draw[-{Stealth[length=1.5mm]}] (axis cs:0.5,0.80) -- (axis cs:0.5,0.95);
\end{axis}
\end{tikzpicture}
\caption{Information--leakage tradeoff for complementary observer readouts.
The curve is the bound $\Vis=2\sqrt{\bar L(1-\bar L)}$ of \hyperref[thm:tradeoff]{Theorem~\ref*{thm:tradeoff}}, and the
shaded region is forbidden. Open circles mark the ideal readouts $V_\gamma$ for
$\gamma=0,\frac{\pi}{40},\dots,\frac{\pi}{4}$, which lie on the bound, and the diamond
marks a classical bit flip. Filled markers show the gate-level emulation of the
same circuits for two noise sets, each point estimated from $10^{5}$ shots per
circuit. The curve and the open circles plot the trace-distance bias $\Vis$.
The filled markers plot the signed contrast
$\hat v_{\pm}=\frac{1}{2}\bigl({\widehat{\langle X_E\rangle}_{+}-\widehat{\langle X_E\rangle}_{-}}\bigr)$, whose
expectation is $(1-e_1)(1-2e_m)\,\Vis(\Lambda_E^{\mathrm{noisy}})$ for the gate and readout
errors $e_1$ and $e_m$ of the Methods. For this depolarising model, $X_E$ remains
the Helstrom-optimal observable. The density-matrix evaluation computes the
noisy Helstrom bias $\Vis(\Lambda_E^{\mathrm{noisy}})$ directly on the noisy probe states and
confirms $\Vis(\Lambda_E^{\mathrm{noisy}})^{2}+(1-2\bar L)^{2}\leqslant1$ for every $\gamma$
(\SN{sn:emulation}). The contrast equals $\Vis$ for the noiseless family and
fluctuates about zero at $\gamma=0$. The error bars are binomial standard errors of at most
$0.0023$, mostly smaller than the markers.}
\label{fig:tradeoff}
\end{figure}
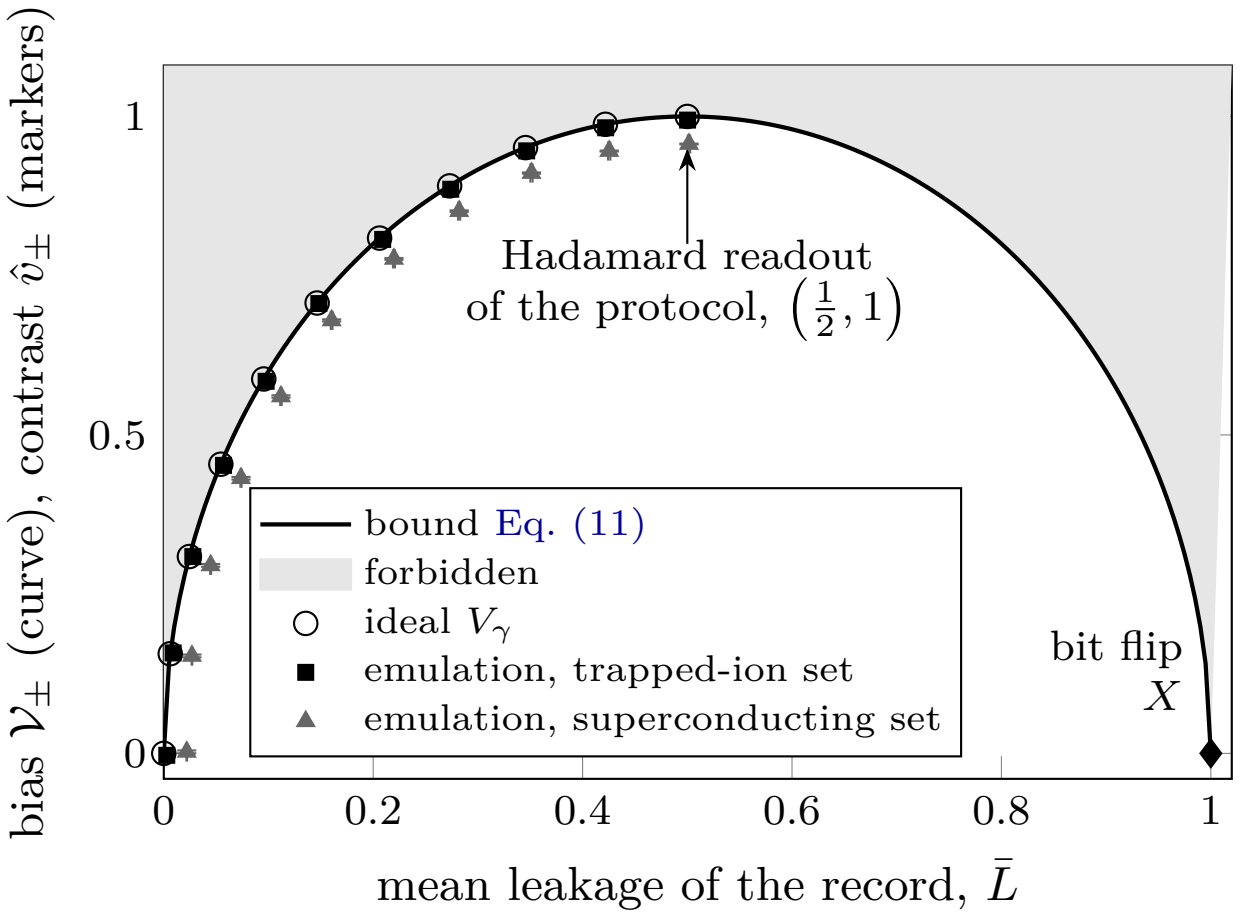

The bound applies the entropic uncertainty relation for min- and max-entropies
\cite{TomamichelRenner2011}, from which wave--particle duality relations also
follow \cite{Coles2014}. For $d=2$, it has the form of the duality between
which-way information and fringe visibility \cite{Englert1996}, with the record
contrast $1-2\bar L$ as the visibility, and it belongs to the
information--disturbance relations \cite{FuchsPeres1996}. The departure here lies in reading this tradeoff as a price, the least leakage that
complementary information forces on a transferred certainty. The restriction on $\bar L$ excludes a reset of the
memory to a separate ready state, for which $\bar L=p_{\mathrm g}=1$. An observer who learns the
value of an unbiased basis perfectly, $p_{\mathrm g}=1$, leaks at least $1-\frac{1}{d}$ of the
record on average, whatever the probe (Corollary~\ref{S-cor:tradeoff}). For a
binary record, the bound is one half. The measurements of the Frauchiger--Renner protocol are of
this kind (\hyperref[sec:fr]{Section~\ref*{sec:fr}}). A gate-level emulation of
$V_\gamma$ under realistic noise stays inside the allowed region
(\hyperref[fig:tradeoff]{Fig.~\ref*{fig:tradeoff}}, Methods).

\subsection{Certainty transfer in the Frauchiger--Renner and Local Friendliness scenarios}
\label{sec:fr}

With a criterion, a price and a mechanism at hand, the paradox can be examined one transfer
at a time. Assumption (C) enters the chain \hyperref[eq:logical_chain]{Eq.~(\ref*{eq:logical_chain})} three times, each time
applied to the same statement. The outcome $r=\text{tails}$ makes $\bar F$
certain that $w=\fail$, and this certainty passes to $F$, then to $\bar W$ and
finally to $W$ (\hyperref[fig:rule]{Fig.~\ref*{fig:rule}}c). The first transfer crosses $F$'s own measurement, which reads $q_1$ in the computational
basis, complementary to the basis $\{|\fail\rangle,|\ok\rangle\}$ of the prediction. The other two transfers
satisfy \hyperref[crit:support]{Criterion~\ref*{crit:support}}, since $\bar W$ measures the other laboratory and $W$
receives the statement before measuring $q_1$.

The coin record $r$ itself remains open to $F$. The controlled-Hadamard gate with which
$\bar F$ prepares the spin is the protocol's built-in quantum non-demolition channel for
this record. It fails \hyperref[crit:support]{Criterion~\ref*{crit:support}}, since it acts on $q_0$ as its control, yet
it passes \hyperref[crit:defect]{Criterion~\ref*{crit:defect}}, since it is diagonal in the computational basis of
$q_0$ and commutes with $\bar F$'s record, which gives $\delta=L(\rho_B)=0$. $F$'s spin
measurement acts on a register disjoint from the record and so satisfies
\hyperref[crit:support]{Criterion~\ref*{crit:support}}.

Each agent of the argument reasons from the specific outcome that it obtained. A selective
L\"uders operation describes this step, projecting onto the subspace of the observed outcome
and renormalising, $\rho\mapsto\frac{P\rho P}{\Tr[P\rho]}$. More
generally, for an instrument $\{\mathcal{I}_y\}$ with non-selective channel $\Lambda=\sum_y\mathcal{I}_y$
and a $\Pi_B$-certain input $\rho_B$, a branch of record-conditioned probability
$p_y=p_y(\rho_B)=\Tr\bigl[\mathcal{I}_y(\rho_B)\bigr]>0$ leaves the recipient in the conditional state
$\rho_{A\mid y}=\frac{\mathcal{I}_y(\rho_B)}{p_y}$. Its selective leakage
$L_{\Pi_B}(\rho_B;\mathcal{I}_y)={1-\Tr[\rho_{A\mid y}\Pi_B]}$, written $L_{\mathrm{sel}}$
when the record and the branch are clear, obeys
\begin{equation}
L_{\Pi_B}(\rho_B;\Lambda)\;=\;\sum_{y:\,p_y>0}p_y\,L_{\Pi_B}(\rho_B;\mathcal{I}_y).
\label{eq:selective}
\end{equation}
A vanishing non-selective leakage therefore licenses every branch. Otherwise each branch
is judged by its own leakage (Proposition~\ref{S-prop:selective}).

The outcome $r=\text{tails}$ leaves $q_1$ in the state $|\fail\rangle$, and $F$'s
outcome $z=+\frac{1}{2}$ projects it onto $|1\rangle$. The statement $w=\fail$ then has the
leakage
\begin{equation}
L_{\mathrm{sel}}\;=\;1-\bigl|\langle\fail|1\rangle\bigr|^{2}\;=\;\frac{1}{2},
\label{eq:Lpred}
\end{equation}
and the branch $z=-\frac{1}{2}$ gives the same value. Every device that reads $z$
perfectly distinguishes the two states complementary to $\{|\fail\rangle,|\ok\rangle\}$
with bias $\Vis=1$, so \hyperref[thm:tradeoff]{Theorem~\ref*{thm:tradeoff}} forces a mean leakage of one half
over the two values of $w$.

The whole price of the chain arises in this transfer. Let $P_1$, $P_2$, $P_3$ and
$\Pi$ in \hyperref[thm:budget]{Theorem~\ref*{thm:budget}}(iii) stand for $\bar w=\ok$, $z=+\frac{1}{2}$, $r=\text{tails}$ and
$w=\fail$. The decrements of $\Pi$ at $F$'s and $\bar W$'s measurements are
$\frac{1}{2}$ and $0$, so
\begin{equation}
P_\psi(\bar w=\ok)\,L_{\mathrm{chain}}\;=\;\frac{1}{6}\cdot\frac{1}{2}\;=\;\frac{1}{12}\;=\;p_{\ok\ok}.
\label{eq:FRprice}
\end{equation}
\hyperref[crit:cp]{Criterion~\ref*{crit:cp}} therefore refuses $F$'s import of $w=\fail$ and licenses every
other transfer that the chain uses. Narasimhachar's rule blocks the same import
\cite{Narasimhachar2020}, and \hyperref[eq:FRprice]{Eq.~(\ref*{eq:FRprice})} adds what the import would cost. Without it, neither $\bar W$ nor $W$ obtains the statement $w=\fail$, and $(\ok,\ok)$ occurs
with its Born probability and without contradiction. The criterion thus acts on assumption
(C) alone, where it replaces unrestricted transfer by a channel-relative admissibility rule.

Whether this transfer leaks depends on where the Heisenberg cut is placed: in $\bar F$'s
unitary description of $F$'s laboratory, $w=\fail$ stays certain, while $F$ conditions on a
definite outcome $z$. By contrast, the right-hand side of \hyperref[eq:FRprice]{Eq.~(\ref*{eq:FRprice})} is a
cut-independent Born probability in the fully unitary description, leaving the choice of cut
open.

The friends' records themselves are lost later, when $\bar W$ measures the register that
holds $r$ and $W$ the one that holds $z$. Both measurements apply a Hadamard gate to a
record that is rank one on its register. If the outcome is recorded again in the register, a second
reading of $r$ or $z$ has the defect $\delta=\frac{1}{\sqrt{2}}$ and, in every
$\Pi_B$-certain state, the leakage $L(\rho_B)=\eta=\delta^{2}=\frac{1}{2}$
(Proposition~\ref{S-prop:frimports}). If the friend's recording is undone and the
outcome is kept elsewhere, the memory returns to its ready state and the record
leaks completely. The chain uses neither reading, although an agent who imported $r$ or $z$ across these
measurements would be exposed to the Dutch book of \hyperref[thm:soundcomplete]{Theorem~\ref*{thm:soundcomplete}}.

\begin{corollary}[Price of the canonical chain]
\label{cor:minimal}
At the canonical preparation, the transfer of $w=\fail$ from $\bar F$ to $F$ has
$L_{\mathrm{sel}}=\frac{1}{2}$ in both branches and $L=\eta=\delta=\frac{1}{2}$ for the
non-selective measurement. The later transfers of $w=\fail$ have zero decrement,
and the price of the chain is $\frac{1}{12}$. A second reading of $r$ after $\bar W$'s
measurement, or of $z$ after $W$'s, has $L=\eta=\frac{1}{2}$ and $\delta=\frac{1}{\sqrt{2}}$.
\end{corollary}
\proofref{Proof in \SN{sn:budget}, Corollary~\ref{S-cor:minimal}.}

The price refers to the coherent probabilities $P_\psi$ of the global state. A run in
which all four measurements collapse the state in turn loses the interference
between $|0_{\bar L}0_L\rangle$ and $|1_{\bar L}0_L\rangle$, and the probability of $(\ok,\ok)$ rises
to $\frac{1}{4}$
(Proposition~\ref{S-prop:frbranches}, Table~\ref{S-tab:frbranches}).

A tilted version of the protocol shows that a small average leakage can hide a
large loss in a rare branch. Tilting replaces the $45^{\circ}$ Hadamard readout
by a shallow rotation $U_\theta$ and re-weights the three amplitudes of the Hardy
state, so that all three inferences of \hyperref[eq:logical_chain]{Eq.~(\ref*{eq:logical_chain})} hold with
certainty for every $\theta\in\bigl(0,\frac{\pi}{4}\bigr]$.

\begin{proposition}[Post-selected chains]
\label{prop:postselect}
Conditioning on an outcome of probability $p_k$ multiplies the deficit of an
imported record by up to $\frac{1}{p_k}$. In the tilted-Hardy family of
\SN{sn:budget}, measured with
$U_\theta=\begin{psmallmatrix}\cos\theta&\sin\theta\\ \sin\theta&-\cos\theta\end{psmallmatrix}$ for
$\theta\in\bigl(0,\frac{\pi}{4}\bigr]$, the three inferences of \hyperref[eq:logical_chain]{Eq.~(\ref*{eq:logical_chain})} hold with
certainty. The transfer of $w=\fail$ from $\bar F$ to $F$ leaks $\cos^{2}\theta$ in the
branch $z=+\frac{1}{2}$ that the chain uses, $\sin^{2}\theta$ in the other branch and
$2\sin^{2}\theta\cos^{2}\theta$ on average. The paradoxical outcome has probability
$p_{\ok\ok}(\theta)=\frac{\sin^{2}\theta\cos^{4}\theta}{\cot^{2}\theta\cos^{2}\theta+1}$, and
$P(w=\ok\,|\,\bar w=\ok)=L_{\mathrm{chain}}=\cos^{2}\theta$.
\end{proposition}
\proofref{Proof in \SN{sn:budget}, Propositions~\ref{S-prop:postselect} and~\ref{S-prop:hardy}.}

At $\theta=15^{\circ}$, $p_{\ok\ok}=0.00417$, and the average leakage of the
transfer is only $0.125$. In the branch that the chain uses, the leakage is
$0.933$, and this branch has probability $0.067$ in $\bar F$'s state. As $\theta\to0$, the
average vanishes as $2\theta^{2}$ while the loss in the used branch tends to one
(\hyperref[fig:consistency]{Fig.~\ref*{fig:consistency}}b). The state $|\fail\rangle=\cos\theta\,|0\rangle+\sin\theta\,|1\rangle$ of $\bar F$'s
prediction then tilts almost onto $|0\rangle$, so the outcome $z=+\frac{1}{2}$ is a rare projection
onto a nearly orthogonal state, in which the prediction almost always fails. A tolerance on the average leakage
would therefore admit a chain whose conclusion $w=\fail$ is false with
probability $93.3\%$ in the rounds selected by $\bar w=\ok$. A tolerance on each
branch refuses it, and \hyperref[crit:cp]{Criterion~\ref*{crit:cp}}, applied branch by branch, refuses the
transfer for every $\theta$. Walleghem et al.\ construct a GHZ--Mermin version of the
Frauchiger--Renner paradox that requires neither post-selection nor reasoning
by quantum-modelled observers \cite{Walleghem2026GHZ}. The parallel bound of
\hyperref[thm:budget]{Theorem~\ref*{thm:budget}}(ii) applies there, and the three friends' records must together leak at
least one unit (Proposition~\ref{S-prop:ghz}).

Leakage plays two distinct roles across the rest of the analysis. The Frauchiger--Renner
chain turns on \emph{prediction-transfer leakage}, which arises whenever a forecast about a
future outcome, here $w=\fail$, crosses a complementary measurement such as $F$'s.
Absoluteness of observed events, Local Friendliness violations and the reversibility of
Darwinian observers turn instead on \emph{memory-record leakage}, where stored records such
as $r$ and $z$ are read again after a coherent laboratory measurement.

The loss of the records $r$ and $z$ has an ontological counterpart in the absoluteness of
observed events, the assumption that the outcomes of all agents admit one joint distribution
that matches the observed statistics \cite{Bong2020}. For a unitary
channel followed by a projective measurement, \hyperref[crit:defect]{Criterion~\ref*{crit:defect}} holds if and only
if a later reading returns the recorded value for every state. The record and
its later reading are then jointly measurable (Theorem~\ref{S-thm:aoe}). The
converse fails, since a channel that swaps the two values of a record preserves
joint measurability with $\delta=1$.

Local Friendliness inequalities test the failure of absoluteness
\cite{DelSantoGisin2026}. With two
settings per party, or with a third setting for one party only, the Local
Friendliness polytope coincides with the Bell polytope \cite{Walleghem2024}. The
two-setting value $S=1+4\alpha\beta$ of the state family therefore certifies only
Bell nonlocality. With three settings per party, the polytope has $96$ extremal behaviours.
The Collins--Gisin inequality $I_{3322}$ \cite{Collins2004}, the standard
three-setting Bell inequality beyond the CHSH inequality, is a facet of both
polytopes, so its violation does not probe a boundary unique to the Local Friendliness polytope. The
test below therefore uses a genuine facet, checked against all $96$ vertices (Methods). Bong et al.\ classified the facets of this $(3,3,2,2)$ scenario,
including genuine facets that are not facets of the Bell polytope
\cite{Bong2020}. One of these genuine facets, in terms of $\pm1$ correlators, is
\begin{equation}
\begin{aligned}
\GLF={}&-\langle A_1\rangle-\langle A_2\rangle-\langle B_1\rangle-\langle B_2\rangle\\
&-\langle A_1B_1\rangle-2\langle A_1B_2\rangle-2\langle A_2B_1\rangle+2\langle A_2B_2\rangle\\
&-\langle A_2B_3\rangle-\langle A_3B_2\rangle-\langle A_3B_3\rangle-6\;\leqslant\;0 .
\end{aligned}
\label{eq:glf}
\end{equation}
Enumeration confirms that \hyperref[eq:glf]{Eq.~(\ref*{eq:glf})} is tight on $17$ vertices of affine
dimension $14$ and is therefore a facet. On the Bell polytope, it is tight only
on a face of dimension $11$ (Proposition~\ref{S-prop:glf}). The Frauchiger--Renner state family violates this known facet,
including at the canonical point, even with the friend readouts held fixed at
$A_1=-Z$ and $B_1=+Z$. With only the coherent settings optimised, the canonical
state reaches $\GLF=0.762707$, and the best value over the family is
$\GLF=0.825729$ at $a=0.474033$. At these fixed settings, the violations persist up
to per-register depolarising noise of $p^{*}=6.15\%$ and $6.62\%$ (\SN{sn:aoe}). The Collins--Gisin facet $I_{3322}\leqslant0$ reaches $0.130542$ at $a=0.54$ and
$0.110755$ at $a=\frac{1}{3}$. All four values are the best attained numerically
with projective qubit measurements. Polino et al.\ extend the Local Friendliness
assumptions beyond Bell structures to the instrumental scenario, a causal
network that allows communication between the parties \cite{Polino2026}. The
resulting Causal Friendliness polytope has $36$ vertices and $48$ facets, and a
photonic experiment violates it.

If every superobserver measurement satisfied \hyperref[crit:defect]{Criterion~\ref*{crit:defect}} for the friends'
records, quantum theory would satisfy all Local Friendliness inequalities
(Proposition~\ref{S-prop:location}). The violation therefore shows that a
framework that keeps local agency must abandon the absoluteness of the
coherent-readout records with $\delta>0$. For these rank-one unitary readouts,
$\delta>0$ implies $L(\rho_B)=\delta^{2}>0$, so \hyperref[crit:cp]{Criterion~\ref*{crit:cp}} refuses to
transfer the same records across these readouts. The channel lies in the causal past of each inference, which keeps the refusal free of
retrocausal or superluminal dependence on settings. The significance of Local Friendliness
violations remains debated \cite{Walleghem2024,Okon2025,Adlam2026,Walleghem2026Free}.

\subsection{Self-imports, networks of agents, complexity and contextuality}
\label{sec:networks}
The four agents of the protocol each reason once, from a single outcome. Agents in a network
reason over time, receive conflicting reports and depend on long chains of channels, and the
criterion extends to all three settings. An agent who reasons over time forms a network of
successive selves, and a retained statement is licensed under \hyperref[crit:cp]{Criterion~\ref*{crit:cp}} if and
only if the updated state assignment makes it certain. It then lies in the same filter as any new statement, and \hyperref[thm:filter]{Theorem~\ref*{thm:filter}}
applies across time (Proposition~\ref{S-prop:time}). The
criterion is evaluated on the memory register that holds the record. An
outcome stored in a memory disjoint from the measured system stays licensed
under later operations on the system (\hyperref[crit:support]{Criterion~\ref*{crit:support}}). An outcome kept
only in the system and rotated by a Hadamard gate is no longer certain, and its
import is declined. When sources
disagree, every imported claim must lie in the filter $\Fcert(\rho_A)$ of the
recipient's state, so external inconsistencies cannot enter $A$'s reasoning
(Proposition~\ref{S-prop:sources}).

The decrements of a chain add up. For $\rho_1=\rho$ and $\rho_{i+1}=\Lambda_i(\rho_i)$,
\begin{equation}
\begin{aligned}
\sum_{i=1}^{N}\Delta_i&\;=\;\Tr[\rho_1\Pi_B]-\Tr[\rho_{N+1}\Pi_B],\\
\Delta_i&\;=\;\Tr[\rho_i\Pi_B]-\Tr[\rho_{i+1}\Pi_B],
\end{aligned}
\label{eq:additive}
\end{equation}
which equals the total leakage when $\rho_1$ is $\Pi_B$-certain
(Theorem~\ref{S-thm:additive}). A decrement can be negative when its channel
restores weight to the record (Proposition~\ref{S-prop:deficit}), and it equals
the leakage of the channel when the entering state is $\Pi_B$-certain. The identity separates three estimation
tasks. The end-to-end deficit $1-\Tr[\rho_{N+1}\Pi_B]$ of a chain that
starts from a $\Pi_B$-certain state needs only a reading of $\Pi_B$ at the
terminal output. Through all $N$ channels, $O\bigl(\frac{1}{\epsilon^{2}}\log\frac{2}{\eta_{\mathrm f}}\bigr)$ shots
give it to precision $\epsilon$ with failure probability $\eta_{\mathrm f}$. Testing
every channel under \hyperref[crit:cp]{Criterion~\ref*{crit:cp}} to precision $\epsilon$ simultaneously requires the
$N$ intermediate expectation values, and a union bound gives
$O\bigl(\frac{1}{\epsilon^{2}}\log\frac{2N}{\eta_{\mathrm f}}\bigr)$ shots per channel. Estimating the sum
of the $N$ decrements to precision $\epsilon$ from separate intermediate readouts
uses $M=O\bigl(\frac{N^{2}}{\epsilon^{2}}\log\frac{2}{\eta_{\mathrm f}}\bigr)$ shots under equal
allocation (\SN{sn:networks}). For a triggered chain, $O\bigl(\frac{1}{\epsilon^{2}}\log\frac{n-1}{\eta_{\mathrm f}}\bigr)$
readouts in each branch state certify all $n-1$ selective decrements at level
$\epsilon$ with joint confidence $1-\eta_{\mathrm f}$. For a chain
compiled into $N$ gates of constant arity, the classical bookkeeping costs
$O(N4^{w})$ arithmetic operations when the back-propagated record stays
supported on at most $w$ qubits after every gate. It avoids the exponential memory cost
of simulating the other agents \cite{delRio2024}. Under per-register depolarising noise of
strength $p$, a rank-one record has the defect $\frac{p}{2}$, and a chain of
$N_{\mathrm{safe}}=\bigl\lceil\frac{2}{p}\bigr\rceil-1$ re-encoded imports cannot produce an
unconditional contradiction (Corollary~\ref{S-cor:budget}).

The state-dependent leakage and the worst-case quantities differ in
computational cost.

\begin{theorem}[Complexity of certification]
\label{thm:complexity}
Let the record and the channel be given by polynomial-size quantum circuits.
(i) For an efficiently preparable state that makes the record certain,
deciding whether $L(\rho_B)\geqslant b$ or $L(\rho_B)\leqslant a$, with
$b-a\geqslant\frac{1}{\mathrm{poly}}$, is $\mathrm{BQP}$-complete.
(ii) Deciding whether $\eta\geqslant1-\epsilon$ or $\eta\leqslant2\epsilon$, and whether
$\delta\geqslant\sqrt{1-\epsilon}$ or $\delta\leqslant\sqrt{2\epsilon}$, with $\epsilon=\frac{1}{10}$, is
$\mathrm{QMA}$-complete, both for unitary channels and for general CPTP channels.
(iii) Let the gates have algebraic amplitudes and include the Hadamard and Toffoli
gates. For the states of (i), deciding whether $L(\rho_B)=0$ is
$\mathrm{coNQP}$-complete, and hence hard for the polynomial hierarchy under randomised
reductions \cite{Fenner1999}.
\end{theorem}
\proofref{Proof in \SN{sn:networks}, Theorem~\ref{S-thm:complexity}.}

The membership proofs use explicit verifiers, one of which measures a sign
qubit first so that entangled witnesses offer no advantage. The hardness proof
embeds the acceptance probability of a $\mathrm{QMA}$ verifier in the leakage of a
self-inverse channel. Since $\eta$ is the worst-case
sure-loss rate (\hyperref[thm:soundcomplete]{Theorem~\ref*{thm:soundcomplete}}), the price of an import itself defines the
$\mathrm{QMA}$-complete problem. In part (iii), the class $\mathrm{coNQP}$ is the complement of
$\mathrm{NQP}$, the class of problems decided by a non-zero acceptance probability of a
quantum circuit. An efficient test of \emph{exact admissibility}, $L(\rho_B)=0$, would therefore place the
polynomial hierarchy in $\mathrm{BQP}$, and no finite number of shots can certify it.
Practical tests certify \emph{operational $\epsilon$-admissibility},
$L(\rho_B)\leqslant\epsilon$, which is decidable in $\mathrm{BQP}$ up to a gap and
certifiable from finitely many shots by Hoeffding bounds (Methods). When every selective
decrement of a triggered chain meets this tolerance, the conclusion fails at a rate of at
most $(n-1)\epsilon$ (\hyperref[thm:budget]{Theorem~\ref*{thm:budget}}(iii)). Janzing, Wocjan and Beth proved two related problems
$\mathrm{QMA}$-complete \cite{Janzing2005}. Non-identity check asks whether a
circuit acts as a multiple of the identity, and non-equivalence check asks
whether two circuits coincide up to a phase on a promised common invariant
subspace. Certifying $\eta$ or $\delta$ tests instead whether a single unitary leaves
$\operatorname{ran}\Pi_B$ invariant in the first place,
through the off-diagonal block $\bigl\|{(\mathbb{I}-\Pi_B)\,U\,\Pi_B}\bigr\|_{\infty}$.

In the test case of del Rio and Renner \cite{delRio2024}, Alice learns a
prediction from Bob and later verifies it, while Wigner chooses when to measure
Bob's laboratory. With the record in Bob's memory register, $\delta=0$ when Wigner
abstains and when Wigner measures after Alice's verification, and
$\delta=\frac{1}{\sqrt{2}}$ only when Wigner measures before Bob's prediction
(\SN{sn:ewfs}). In this test case, the criterion agrees with the restriction
on past measurements that those authors endorse. As they note, that restriction
does not block the Frauchiger--Renner argument. The present channel also includes the recipient's
own measurement, which is what refuses the transfer from $\bar F$ to $F$. In the extended Wigner's friend arguments built from the five-cycle
and Peres--Mermin contextuality proofs \cite{Walleghem2024}, the required
transfers cross a reversal of the friend's measurement. The reversal erases the
record and gives $L=1$. Reading the record without reversal satisfies
\hyperref[crit:support]{Criterion~\ref*{crit:support}}, so the criterion separates admissible from
inadmissible inferences here as well (\SN{sn:ewfs}).

Chaining inferences across agents thus resembles a quantum game of telephone,
with one essential departure from the classical version: distortion need not
stem from noisy transmission, because any observer reading a complementary
property is forced to leak the whispered record
(\hyperref[thm:tradeoff]{Theorem~\ref*{thm:tradeoff}}). Along a chain of channels these decrements accumulate
additively [\hyperref[eq:additive]{Eq.~(\ref*{eq:additive})}], whereas copying an outcome redundantly
across many memory fragments turns a fragile whisper into a broadcast that
resists local erasure and expands the safe inference budget exponentially
(\hyperref[sec:darwin]{Section~\ref*{sec:darwin}}).

\subsection{Darwinian observers and gate-level emulation}
\label{sec:darwin}

Such a broadcast is how macroscopic observers store what they see. In quantum Darwinism
\cite{Zurek2009}, an outcome copied redundantly into many fragments can be read from any
single copy, and this redundancy makes the outcome objective in practice. A minimal model of
such an observer copies the friend's outcome with controlled-NOT gates into $n$ memory
registers $M_1,\dots,M_n$ (\SN{sn:encapsulated}). If a superobserver's operation leaves even one copy
undisturbed, \hyperref[crit:support]{Criterion~\ref*{crit:support}} holds for the record read from that copy, so
$\delta=L(\rho)=0$ for every $n$ (Proposition~\ref{S-prop:encap}). The redundancy that
quantum Darwinism associates with objectivity is also what keeps an import
licensed. By \hyperref[thm:filter]{Theorem~\ref*{thm:filter}}, a state that makes every copy certain also makes
certain the consensus, majority and existential records formed from them. On
such a state, Hadamard gates on all $n$ copies leave the existential record with
leakage $2^{-n}$, although its defect approaches one. The defect is a worst case, attained by fragile
boundary states in which only some copies hold the outcome. For the majority
record, a single flip changes the majority of such a state, so its defect grows
with $n$ while its leakage in the consensus state shrinks exponentially
(\SN{sn:encapsulated}). Agents who read records by
majority vote and re-encode them form chains whose inference budget under
per-register depolarising noise $p$ is at least
$\Bigl\lceil\exp\bigl(\frac{n(1-p)^{2}}{2}\bigr)\Bigr\rceil-1$ (Corollary~\ref{S-cor:darwinbudget}). The
budget grows exponentially with $n$, compared with $\bigl\lceil\frac{2}{p}\bigr\rceil-1$ for a
single copy.

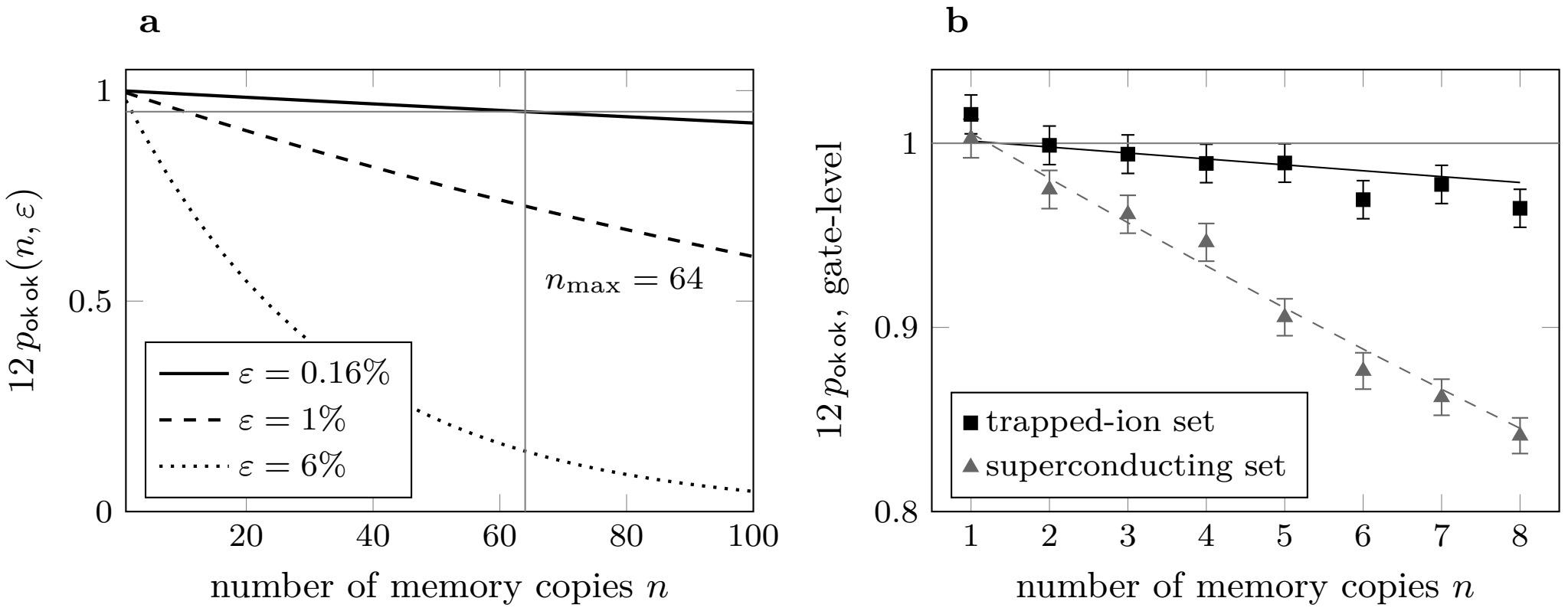
\begin{figure*}[tp]
\centering
\begin{tikzpicture}
\begin{axis}[width=7.0cm,height=5.4cm,xmin=1,xmax=100,ymin=0,ymax=1.05,
  xlabel={number of memory copies $n$},ylabel={$12\,p_{\mathsf{ok}\,\mathsf{ok}}(n,\varepsilon)$},
  title={\textbf{a}},title style={at={(0,1)},anchor=south west,font=\small},
  legend style={font=\footnotesize,at={(0.03,0.03)},anchor=south west},legend cell align=left,
  tick label style={font=\footnotesize},label style={font=\small}]
\addplot[thick] coordinates {(1.00000,0.99921) (4.00000,0.99681) (8.00000,0.99362) (12.00000,0.99045) (16.00000,0.98728) (20.00000,0.98413) (24.00000,0.98098) (28.00000,0.97785) (32.00000,0.97472) (36.00000,0.97160) (40.00000,0.96850) (44.00000,0.96540) (48.00000,0.96232) (52.00000,0.95924) (56.00000,0.95618) (60.00000,0.95312) (64.00000,0.95007) (68.00000,0.94704) (72.00000,0.94401) (76.00000,0.94099) (80.00000,0.93799) (84.00000,0.93499) (88.00000,0.93200) (92.00000,0.92902) (96.00000,0.92605) (100.00000,0.92309)};
\addlegendentry{$\varepsilon=0.16\%$}
\addplot[thick,dashed] coordinates {(1.00000,0.99520) (4.00000,0.98035) (8.00000,0.96089) (12.00000,0.94181) (16.00000,0.92312) (20.00000,0.90479) (24.00000,0.88683) (28.00000,0.86923) (32.00000,0.85197) (36.00000,0.83506) (40.00000,0.81848) (44.00000,0.80224) (48.00000,0.78631) (52.00000,0.77070) (56.00000,0.75540) (60.00000,0.74041) (64.00000,0.72571) (68.00000,0.71131) (72.00000,0.69719) (76.00000,0.68335) (80.00000,0.66978) (84.00000,0.65649) (88.00000,0.64345) (92.00000,0.63068) (96.00000,0.61816) (100.00000,0.60589)};
\addlegendentry{$\varepsilon=1\%$}
\addplot[thick,dotted] coordinates {(1.00000,0.97698) (4.00000,0.89167) (8.00000,0.78939) (12.00000,0.69884) (16.00000,0.61868) (20.00000,0.54771) (24.00000,0.48488) (28.00000,0.42926) (32.00000,0.38002) (36.00000,0.33643) (40.00000,0.29784) (44.00000,0.26368) (48.00000,0.23343) (52.00000,0.20665) (56.00000,0.18295) (60.00000,0.16196) (64.00000,0.14339) (68.00000,0.12694) (72.00000,0.11238) (76.00000,0.09949) (80.00000,0.08808) (84.00000,0.07797) (88.00000,0.06903) (92.00000,0.06111) (96.00000,0.05410) (100.00000,0.04789)};
\addlegendentry{$\varepsilon=6\%$}
\addplot[gray,domain=1:100] {0.95};
\draw[gray] (axis cs:64,0) -- (axis cs:64,1.05);
\node[font=\footnotesize,anchor=west] at (axis cs:65,0.55) {$n_{\max}=64$};
\end{axis}
\end{tikzpicture}\hspace{0.1cm}%
\begin{tikzpicture}
\begin{axis}[width=7.0cm,height=5.4cm,xmin=0.5,xmax=8.5,ymin=0.8,ymax=1.04,
  xlabel={number of memory copies $n$},ylabel={$12\,p_{\mathsf{ok}\,\mathsf{ok}}$, gate-level},
  title={\textbf{b}},title style={at={(0,1)},anchor=south west,font=\small},
  legend style={font=\footnotesize,at={(0.03,0.03)},anchor=south west},legend cell align=left,
  xtick={1,2,3,4,5,6,7,8},
  tick label style={font=\footnotesize},label style={font=\small},
  yticklabel style={/pgf/number format/fixed}]
\addplot[only marks,mark=square*,mark size=1.6pt,error bars/.cd,y dir=both,y explicit] coordinates {(1.00000,1.01568) +- (0.00000,0.01056) (2.00000,0.99888) +- (0.00000,0.01048) (3.00000,0.99408) +- (0.00000,0.01046) (4.00000,0.98904) +- (0.00000,0.01044) (5.00000,0.98928) +- (0.00000,0.01044) (6.00000,0.96936) +- (0.00000,0.01034) (7.00000,0.97764) +- (0.00000,0.01038) (8.00000,0.96468) +- (0.00000,0.01032)};
\addlegendentry{trapped-ion set}
\addplot[only marks,mark=triangle*,mark size=2pt,black!60,error bars/.cd,y dir=both,y explicit] coordinates {(1.00000,1.00260) +- (0.00000,0.01050) (2.00000,0.97488) +- (0.00000,0.01037) (3.00000,0.96144) +- (0.00000,0.01030) (4.00000,0.94620) +- (0.00000,0.01023) (5.00000,0.90552) +- (0.00000,0.01002) (6.00000,0.87636) +- (0.00000,0.00987) (7.00000,0.86208) +- (0.00000,0.00980) (8.00000,0.84120) +- (0.00000,0.00969)};
\addlegendentry{superconducting set}
\addplot[thin,forget plot] coordinates {(1.00000,1.00118) (2.00000,0.99794) (3.00000,0.99471) (4.00000,0.99148) (5.00000,0.98827) (6.00000,0.98506) (7.00000,0.98187) (8.00000,0.97869)};
\addplot[thin,dashed,black!60,forget plot] coordinates {(1.00000,1.00546) (2.00000,0.98090) (3.00000,0.95686) (4.00000,0.93341) (5.00000,0.91053) (6.00000,0.88821) (7.00000,0.86644) (8.00000,0.84520)};
\addplot[gray,domain=0.5:8.5,forget plot] {1};
\end{axis}
\end{tikzpicture}
\caption{Degradation of the paradoxical signature for a Darwinian observer.
\textbf{a}, The probability of $(\mathsf{ok},\mathsf{ok})$ with every memory copy returned
to $|0\rangle$, relative to its ideal value, against the number $n$ of copies. The
control errors $\varepsilon=0.16\%$, $1\%$ and $6\%$ act after the decoding. The curves are evaluated in closed form. The horizontal
line marks the tolerance $\tau=5\%$, and the vertical line the largest observer,
$n_{\max}=64$, at $\varepsilon=0.16\%$. \textbf{b}, Gate-level emulation of the ladder of
controlled-NOT gates that encodes and uncomputes the copies, with noise after
every gate, for the trapped-ion and superconducting parameter sets of the
Methods. Each marker is estimated from $10^{5}$ shots, with its binomial
standard error as error bar. The lines join the values computed from the
density matrix, whose least-squares slopes are $0.32\%$ and $2.3\%$ per copy.}
\label{fig:darwin}
\end{figure*}

Producing the contradiction requires coherent reversal of all $n$ copies. The
signature is then the joint probability of $(\ok,\ok)$ with every uncomputed
memory register returned to $|0\rangle$, the event that implements the coherent
projector onto the laboratory state $\ok$. With per-register depolarising control
error $\varepsilon$ after the decoding, it equals
$p_{\ok\ok}(n,\varepsilon)=\frac{1}{12}\bigl({1-\frac{\varepsilon}{2}}\bigr)^{n}(1+2\varepsilon^{2})$ at the canonical
preparation (Proposition~\ref{S-prop:encapsig}). The factor $1+2\varepsilon^{2}$ raises the
probability slightly, because depolarising noise on the two readout registers
mixes the joint outcome towards the uniform value $\frac{1}{4}$, which exceeds
$\frac{1}{12}$. Verifying all $n$ uncomputed copies contributes the factor
$\bigl({1-\frac{\varepsilon}{2}}\bigr)^{n}$, which dominates at realistic
error rates, and for $n\geqslant2$ at every error rate, and drives the exponential decay. Keeping it within a tolerance of
$5\%$ limits a reversible observer to $n_{\max}=64$ copies at $\varepsilon=0.16\%$ and
to a single copy at $\varepsilon=6\%$ (Corollary~\ref{S-cor:nmax},
\hyperref[fig:darwin]{Fig.~\ref*{fig:darwin}}a). Zhang, Bernales and Aspuru-Guzik find
the same exponential dependence for a friend realised as a reversibly compiled
language model \cite{Zhang2026}. Under independent relaxation, its interference
visibility decays exponentially with the number of record registers that
differ between the two branches, each of which must be under coherent control, as the $n$
copies must be here.

A gate-level emulation complements these analytical models with noise during
every gate (Methods, \SN{sn:emulation}). In the ladder of controlled-NOT gates
that encodes and uncomputes the copies, a least-squares fit over $n=1,\dots,8$
gives a decline of the density-matrix signature by $0.32\%$ per copy at
trapped-ion error rates. At superconducting error rates, the decline is
$2.3\%$ per copy, and the shot estimates are consistent with both slopes
(\hyperref[fig:darwin]{Fig.~\ref*{fig:darwin}}b). Noise of the same mixing kind lifts the
gate-level signature slightly above one for a single copy. The encoded four-qubit protocol at $a=\frac{1}{3}$ violates the
genuine facet \hyperref[eq:glf]{Eq.~(\ref*{eq:glf})} with $\GLF=0.710\pm0.010$ and $0.201\pm0.010$ for
the two noise sets. Its coin record leaks with probability $0.002$ and $0.015$
across the safe channels, and with probability $0.500$ and $0.501$ across the logical Hadamard
gate that emulates the later reading of $r$ (dotted arc in
\hyperref[fig:rule]{Fig.~\ref*{fig:rule}}c). The refused transfer itself leaks $w=\fail$ with
probability $0.503\pm0.002$ and $0.498\pm0.002$ in the branch $z=+\frac{1}{2}$. The emulated
price of the chain is $0.0836\pm0.0008$ and $0.0905\pm0.0008$, against the ideal
$\frac{1}{12}\approx0.0833$ (Table~\ref{S-tab:emulation}).

Laux and Cavalcanti run agent-like friends, from a reflex agent to a
Born-rule betting agent, inside Local Friendliness circuits on the IBM
processor \texttt{ibm\_marrakesh} \cite{Laux2026}. All four agents exceed the
Local Friendliness bound by more than three standard errors, with values from
$0.465\pm0.009$ for the reflex agent to $0.306\pm0.012$ for the betting agent,
the deepest circuit. The leakage of each transfer between such agents is one
expectation value, so the bounds of Methods and
\hyperref[thm:budget]{Theorem~\ref*{thm:budget}}(iii) give an end-to-end audit of these devices.

\section{Discussion}
\label{sec:discussion}

Borrowing certainty across a quantum channel has a price, the leakage. A rule of inference that
charges this price meets the desiderata that del Rio and Renner set for
modified rules of inference \cite{delRio2024,Polychronakos2024}, as \hyperref[tab:desiderata]{Table~\ref*{tab:desiderata}}
summarises. It replaces qualitative predicates such as ``destructive'' by an
operator equation, so that slightly rotated measurements degrade certainty
continuously. An agent who cannot verify any criterion receives no licence, which keeps the criterion
sound in every information state. 

\begin{table*}[tp]
\caption{The criterion assessed against the desiderata proposed for modified
rules of inference \cite{delRio2024}.}
\label{tab:desiderata}
\begin{ruledtabular}
\begin{tabular}{lp{13.4cm}}
Desideratum & Manner of satisfaction \\
\hline
Clear & An operator equation with a continuous leakage and defect, with no boundary drawn by hand between admissible and inadmissible measurements. \\
Usable & Sound under any information state; \hyperref[crit:defect]{Criteria~\ref*{crit:defect}} and~\hyperref[crit:support]{\ref*{crit:support}} require only a channel model or a list of affected registers; completeness for a single channel requires evaluating its leakage, channel-by-channel auditing of a chain of $N$ channels evaluates the $N$ intermediate expectations, and the cumulative end-to-end deficit requires only the terminal expectation; a tolerance $\epsilon$ on each of $m$ branch transfers bounds the failure probability of a triggered chain by $m\epsilon$. \\
Falsifiable & Keeps standard quantum dynamics throughout; every admissibility test reduces to a Born-rule expectation value $\Tr\bigl[\Lambda(\rho_B)\Pi_B\bigr]$ subject to direct statistical refutation. \\
Consistent & Guaranteed by \hyperref[thm:filter]{Theorem~\ref*{thm:filter}} without restriction on the dimension, the class of maps or the form of the measurement, with unsharp measurements compared within one filter through a common Naimark dilation. \\
Physical & The channel is supported in the causal past of the inference, with no conditioning on future events and no implied signalling. \\
\end{tabular}
\end{ruledtabular}
\end{table*}

What sets the criterion apart from existing approaches is its granularity
(\hyperref[tab:positioning]{Table~\ref*{tab:positioning}}). Its quantitative measures attach to one record and one
specified channel, whether as the leakage $L(\rho_B)$ of a given state or as the worst cases
$\eta_{\Pi_B}(\Lambda)$ and $\delta_{\Pi_B}(\Lambda)$. Points of contact remain. The
restoration of agreement by classical recording in the theorem of Garc\'{\i}a D\'{\i}az,
Brandenburger and Scarpa \cite{GarciaDiaz2026} parallels the role of dephasing in
\hyperref[sec:criterion]{Section~\ref*{sec:criterion}}, and the cut leakage extends the criterion to the uncertain cuts
of Vilasini and Woods \cite{Vilasini2026} (Proposition~\ref{S-prop:cutrobust}).

\begin{table*}[tp]
\caption{Comparison with recent frameworks for reasoning between quantum
observers. ``Not addressed'' marks an item outside the scope of a work.}
\label{tab:positioning}
\footnotesize
\begin{ruledtabular}
\begin{tabular}{>{\raggedright\arraybackslash}p{2.45cm}>{\raggedright\arraybackslash}p{2.95cm}>{\raggedright\arraybackslash}p{2.45cm}>{\raggedright\arraybackslash}p{3.4cm}>{\raggedright\arraybackslash}p{2.55cm}>{\raggedright\arraybackslash}p{2.75cm}}
Work & Object of analysis & Dynamic CPTP channel & Quantitative cost & Complexity & Tomography-free single-channel test \\
\hline
Vilasini and Woods \cite{Vilasini2026} & Extended Wigner's friend protocols as augmented circuits, with Heisenberg cuts as settings & Setting-labelled channels for the choices of cut & Not addressed (logical and causal consistency of setting-conditioned predictions) & Not addressed & Not addressed \\
Garc\'{\i}a D\'{\i}az, Brandenburger and Scarpa \cite{GarciaDiaz2026}; Leifer and Duarte \cite{LeiferDuarte2026} & Common certainty and conditioning on a fixed shared state & No channel on a memory; one classical recording step & Agreement theorems; disagreement at most $2\varepsilon$ under common $(1-\varepsilon)$-certainty for commuting measurements \cite{GarciaDiaz2026} & Not addressed & Not addressed \\
Del Santo, Manzano and Brukner \cite{DelSantoManzanoBrukner2025} & State assignments across information bubbles & Conditioning on all information available in principle & Not addressed (conditions for adopting and verifying predictions) & Not addressed & Not addressed \\
This work & Record projector $\Pi_B$ and channel $\Lambda$, or a family $\{\Lambda^{(x)}\}$ of candidate cuts & Any CPTP map, including selective branches & Sure-loss rate $L(\rho_B)$; worst cases $\eta$ and $\delta$; chain price $p_1L_{\mathrm{chain}}$; information--leakage bound & \mbox{$\mathrm{BQP}$-complete} (gapped~$L$); \mbox{$\mathrm{coNQP}$-complete} (exact~$L=0$); \mbox{$\mathrm{QMA}$-complete} ($\eta$,~$\delta$) & One expectation value, with Hoeffding bounds \\
\end{tabular}
\end{ruledtabular}
\end{table*}

For an experiment, the quantity that matters is the state-specific leakage, a single
expectation value obtained by preparing the record, applying the channel and reading the
register. It is within reach of current hardware, since agent-like friends already run on
quantum processors \cite{Laux2026}. A guarantee for every $\Pi_B$-certain state asks for more. The worst-case leakage and the defect supply
it, but they are $\mathrm{QMA}$-complete to certify (\hyperref[thm:complexity]{Theorem~\ref*{thm:complexity}}), unless the support
criterion applies, for which a list of registers suffices. The same quantity settles what a
disagreement costs. In a network without post-selection, the decrements add up and must
reach one before two orthogonal certainty claims can meet, while a post-selected chain costs
the Born probability of its contradiction [\hyperref[eq:chainprice]{Eq.~(\ref*{eq:chainprice})}].

All of these results rest on one modelling assumption, that the process between a record and
its inference is a CPTP map, as standard quantum theory describes it. The verdict is
relative to this propagation model, in which post-selection has to appear explicitly, as
\hyperref[prop:postselect]{Proposition~\ref*{prop:postselect}} shows. The macroscopic observers of \hyperref[sec:darwin]{Section~\ref*{sec:darwin}}
are redundantly encoded pointers, and the emulated circuits are a numerical model of noisy
hardware that awaits comparison with experiment.

\subsection{Outlook}
\label{sec:outlook}

The additivity of the decrements [\hyperref[eq:additive]{Eq.~(\ref*{eq:additive})}] and the filter property
(\hyperref[thm:filter]{Theorem~\ref*{thm:filter}}) suggest a dynamic epistemic logic for directed acyclic networks of
quantum agents, in which each edge incurs the leakage of its channel and the licensed
statements form a filter at each node. Such a logic could certify agents in distributed quantum
computation and quantum error correction. The violation of Causal Friendliness
in the instrumental scenario \cite{Polino2026} shows that constraints of the
Local Friendliness type reach networks with communication, in which the
leakage of every edge can be audited.

The largest reversible observer $n_{\max}(\varepsilon)$ of \hyperref[sec:darwin]{Section~\ref*{sec:darwin}} marks the
transition from reversible quantum memories to records that outside agents cannot reverse in
practice, and measuring it against experimental control errors would locate that boundary on
real devices. The ancilla count of a
reversibly compiled language model \cite{Zhang2026} gives an estimate of the
boundary for a friend that reasons.

The extension of the filter to type III algebras (Corollary~\ref{S-cor:vn})
opens the way to certainty transfer between observers in different
causal diamonds of relativistic quantum field theory. It would cover
accelerated observers and observers outside horizons once the channels between
local algebras are specified, in the spirit of recent analyses that follow
Wigner's friend to black holes \cite{Walleghem2026Thesis}.

Finally, \hyperref[thm:tradeoff]{Theorem~\ref*{thm:tradeoff}} settles the tradeoff between leakage and
complementary information for sharp records of any dimension and mutually
unbiased bases. The optimal bounds for biased bases and for unsharp records remain
open. They would show how far information gain
forces leakage in general, and with it the least price of a borrowed certainty. They would also extend
the information--disturbance relations of quantum measurement
\cite{FuchsPeres1996,Banaszek2001} to every record that exists before the channel.

\section{Methods}
\label{sec:methods}

\textit{Local Friendliness polytope.} The $96$ extremal behaviours of the
three-setting scenario were enumerated in the $15$ correlator coordinates. Each
combines the deterministic record readouts of both parties with one of the $16$
deterministic assignments or $8$ Popescu--Rohrlich boxes of the coherent settings
\cite{Barrett2005}. For each inequality, the vertices that saturate it were
collected, and the affine dimension of their span was computed as the rank of
their differences.

\textit{Optimisation.} The coherent settings were optimised with the Nelder--Mead
simplex method \cite{Nelder1965}, as implemented in SciPy \cite{Virtanen2020},
from uniformly random starting points to an absolute tolerance of $10^{-11}$. The
first setting of each party was fixed to the readout of the friend's record
(\SN{sn:aoe}). Optimal settings lie in the $X$--$Z$ plane, so each can be
implemented by a single rotation about the $y$ axis followed by a computational
measurement. The value of $a$ was refined by golden-section search, and the
noise thresholds were obtained by root finding with the settings held fixed.

\textit{Gate-level emulation and statistics.} Every circuit was compiled into
controlled-NOT gates and single-qubit rotations. Every gate on a set $S$ of
qubits was followed by the depolarising channel
$\rho\mapsto(1-e)\rho+e\,\frac{\mathbb{I}_S}{2^{|S|}}\otimes\Tr_S\rho$, with $e=e_1$ for single-qubit
and $e=e_2$ for two-qubit gates. Each measured bit was flipped with
probability $e_m$. The trapped-ion set
$(e_1,e_2,e_m)=(1.5\times10^{-4},\allowbreak1.5\times10^{-3},\allowbreak10^{-3})$ and the
superconducting set $(10^{-3},10^{-2},10^{-2})$ are of the order reported for
current processors \cite{Moses2023,AbuGhanem2025}. Output distributions were
computed from the density matrix, and $10^{5}$ shots per circuit were drawn from
them with a fixed seed. Uncertainties are binomial standard errors, propagated
linearly for $\GLF$, and a bootstrap of the shots reproduces them to within
$3\%$ (\SN{sn:emulation}).

\textit{Finite-sample certification.} Exact admissibility, $L(\rho_B)=0$, is $\mathrm{coNQP}$-complete to decide
(\hyperref[thm:complexity]{Theorem~\ref*{thm:complexity}}(iii)) and lies beyond certification by any finite number of
shots. Operational $\epsilon$-admissibility, $L(\rho_B)\leqslant\epsilon$, can be certified.
If every selective decrement of a triggered chain meets this tolerance, the conclusion fails
with probability at most $(n-1)\epsilon$ (\hyperref[thm:budget]{Theorem~\ref*{thm:budget}}(iii)). Let $X_j\in\{0,1\}$ indicate
whether the $j$th post-channel readout falls outside $\operatorname{ran}\Pi_B$, and let
$\widehat L=\frac{1}{m}\sum_{j=1}^{m}X_j$. By the one-sided Hoeffding inequality
\cite{Hoeffding1963},
\begin{equation*}
L(\rho_B)\;\leqslant\;\widehat L+\sqrt{\frac{\ln(1/\eta_{\mathrm f})}{2m}}
\end{equation*}
holds with confidence at least $1-\eta_{\mathrm f}$, which certifies the tolerance
$L(\rho_B)\leqslant\epsilon$ whenever the right-hand side is at most $\epsilon$. For the
promise problem $L(\rho_B)\leqslant a$ against $L(\rho_B)\geqslant b$ with gap $d=b-a>0$,
thresholding $\widehat L$ at $\frac{a+b}{2}$ bounds the error probability in either
promise case by $\eta_{\mathrm f}$ whenever $m\geqslant\frac{2}{d^{2}}\ln\frac{1}{\eta_{\mathrm f}}$. The choice
$m\geqslant\frac{2}{d^{2}}\ln\frac{2}{\eta_{\mathrm f}}$ bounds both error probabilities by
$\frac{\eta_{\mathrm f}}{2}$, which is the statistical counterpart of
\hyperref[thm:complexity]{Theorem~\ref*{thm:complexity}}(i) (\SN{sn:networks}).

\subsection*{Code availability}

The numerical analysis and circuit emulation code is available from the corresponding author
upon request and will be made publicly available upon completion of peer review. Analytical
proofs of all general theorems are given in the Supplemental Material.

\subsection*{Data availability}

All numerical data supporting the findings of this article are generated by the accompanying
numerical code, which is available from the corresponding author upon request and will be
made publicly available upon completion of peer review. No experimental data were used.

\begin{acknowledgments}
The authors thank R.~Renner and I.~Ford for helpful discussions. M.M.\ is
funded through the UKRI DLA scholarship.
\end{acknowledgments}

\subsection*{Author contributions}

M.M.\ conceived the project, derived the theoretical results, performed the
numerical analyses and wrote the manuscript with input and supervision from
I.A. Both authors reviewed and approved the final text.

\subsection*{Competing interests}

The authors declare no competing interests.

\subsection*{Statement on the use of generative AI}

The original scientific ideas, conceptual framing, and discussions in this work are those of
the authors. During the preparation of this manuscript, the authors used the large language
models Claude Opus 5.5 and Claude Opus 5.6 (Anthropic) to draft and refine the text for
clarity and style, and to assist with deriving and checking selected proof steps, developing
and running parts of the numerical analysis and gate-level emulation code, and retrieving
some bibliographic records. All AI-assisted outputs were verified by the authors. The
authors take full responsibility for the content of this paper.

\clearpage
\onecolumngrid
\begin{center}
{\large\bfseries Supplemental Material:\\[0.3em]
What It Costs Quantum Observers to Disagree}\\[0.5em]
{\normalsize Marcel Mordarski and Ismail Akhalwaya}
\end{center}
\vspace{0.8em}
\setcounter{section}{0}
\setcounter{equation}{0}
\setcounter{figure}{0}
\setcounter{table}{0}
\renewcommand{\thesection}{S\arabic{section}}
\renewcommand{\theHsection}{S\arabic{section}}
\renewcommand{\thesubsection}{S\arabic{section}.\arabic{subsection}}
\renewcommand{\theHsubsection}{S\arabic{section}.\arabic{subsection}}
\makeatletter
\renewcommand{\p@subsection}{}
\renewcommand{\p@subsubsection}{}
\makeatother
\renewcommand{\theequation}{S\arabic{equation}}
\renewcommand{\theHequation}{S\arabic{equation}}
\renewcommand{\thefigure}{S\arabic{figure}}
\renewcommand{\theHfigure}{S\arabic{figure}}
\renewcommand{\thetable}{S\arabic{table}}
\renewcommand{\theHtable}{S\arabic{table}}

\section{Notation and correspondence with the main text}
\label{S-sn:notation}

Unless stated otherwise (Supplementary Note~\ref{S-sn:consistency:vn} treats
infinite-dimensional algebras), $\mathcal{H}$ denotes a finite-dimensional Hilbert space and $\B$ the
algebra of operators on it. A state is a density operator $\rho$, a positive
operator of unit trace. A projector satisfies $\Pi=\Pi^{\dagger}=\Pi^{2}$, and
$\mathbb{I}$ denotes the identity. For self-adjoint $X$ and $Y$, the relation
$X\leqslant Y$ means that $Y-X$ is positive. The operator norm
$\|X\|_{\infty}$ is the largest singular value of $X$, and the trace norm
$\|X\|_{1}$ is the sum of its singular values.

A quantum process is a completely positive trace-preserving (CPTP) map
$\Lambda$ with Kraus representation $\Lambda(\rho)=\sum_iK_i\rho K_i^{\dagger}$,
where $\sum_iK_i^{\dagger}K_i=\mathbb{I}$ \cite{Nielsen2010}. Its adjoint
$\Lambda^{\dagger}$ is defined by $\Tr\bigl[\Lambda(\rho)X\bigr]=\Tr\bigl[\rho\,\Lambda^{\dagger}(X)\bigr]$
and equals $\Lambda^{\dagger}(X)=\sum_iK_i^{\dagger}XK_i$. The adjoint describes the
same process in the Heisenberg picture, in which states are fixed and
observables evolve \cite{Watrous2018}. The \emph{fixed-point set} of the
adjoint is
\begin{equation}
\Fix(\Lambda^{\dagger})=\bigl\{X\in\B:\Lambda^{\dagger}(X)=X\bigr\}.
\label{S-eq:fixset}
\end{equation}
It contains the observables whose statistics the process leaves unchanged for
every input state.

Two terms have operational definitions. A \emph{record} is a projector
$\Pi_B$ whose truth is guaranteed by the outcome of an agent $B$. It is either the
value stored in $B$'s memory register or a prediction that the outcome makes
certain about another system, such as the statement $w=\fail$. The
\emph{intervening channel} is the physical process between the recording of
an outcome and its use in an inference, either by another agent or by the same
agent later. It includes the measurement of the agent who draws the inference
and is represented by a CPTP map $\Lambda$ on the joint system. The
state at the time of recording is $\rho_B$, and the reference state of the
agent $A$ who draws the inference is $\rho_A=\Lambda(\rho_B)$. A channel is
\emph{projective} if $\Lambda$ is a unitary conjugation and the inference uses
projective measurements. A record is \emph{rank one on its register} if
$\Pi_B=|b\rangle\!\langle b|\otimes\mathbb{I}$, where $|b\rangle$ is a unit vector
of the register to which the record refers and the identity acts on all other systems. An event
$\Pi_E$ is \emph{excluded} by the record if $\Pi_E\Pi_B=0$, and a proposition
$\Pi$ is \emph{entailed} by it if $\Pi_B\leqslant\Pi$.

Five quantities describe what a channel does to a record. The \emph{leakage}
$L(\rho_B)=1-\Tr\bigl[\Lambda(\rho_B)\Pi_B\bigr]$ applies to states that make the record
certain. For a record held with probability $1-\varepsilon_B$, the
\emph{signed decrement}
$\Delta(\rho_B)=\Tr\Bigl[{\rho_B\bigl(\Pi_B-\Lambda^{\dagger}(\Pi_B)\bigr)}\Bigr]$ and the \emph{total
deficit} $D(\rho_B)=1-\Tr\bigl[\Lambda(\rho_B)\Pi_B\bigr]=\varepsilon_B+\Delta(\rho_B)$ take
its place. The \emph{worst-case leakage}
$\eta=\Bigl\|{\Pi_B\bigl(\mathbb{I}-\Lambda^{\dagger}(\Pi_B)\bigr)\Pi_B}\Bigr\|_{\infty}$ and the
\emph{defect} $\delta=\bigl\|{\Lambda^{\dagger}(\Pi_B)-\Pi_B}\bigr\|_{\infty}$ depend on the
channel alone. Subscripts such as $L_{\Pi_B}(\rho_B;\Lambda)$ or
$\eta_{\Pi_B}(\Lambda)$ are written whenever the record or the channel is not clear
from the context. The \emph{certainty filter} of a state is
$\Fcert(\rho_A)=\bigl\{{\Pi:\Tr[\rho_A\Pi]=1}\bigr\}$, a set of projectors distinct from the
fixed-point set \hyperref[S-eq:fixset]{Eq.~(\ref*{S-eq:fixset})}. \hyperref[S-tab:correspondence]{Table~\ref*{S-tab:correspondence}} lists the objects
that appear in both documents.

\begin{table*}[htbp]
\centering
\caption{Objects that appear in both the main text and the Supplemental
Material.}
\label{S-tab:correspondence}
\small
\begin{ruledtabular}
\begin{tabular}{>{\raggedright\arraybackslash}p{4.9cm}>{\raggedright\arraybackslash}p{5.0cm}>{\raggedright\arraybackslash}p{5.0cm}}
Object & Main text & Supplemental Material \\
\hline
Protocol state and its encoding & Eq.~\eqref{eq:psi} & \hyperref[S-eq:psi]{Eq.~(\ref*{S-eq:psi})}, \hyperref[S-prop:encoding]{Proposition~\ref*{S-prop:encoding}} \\
Paradoxical probability & Eq.~\eqref{eq:pokok} & \hyperref[S-eq:pokok]{Eq.~(\ref*{S-eq:pokok})} \\
Dutch book on the paradoxical outcome & Figure~\ref{fig:book} & \hyperref[S-prop:book]{Proposition~\ref*{S-prop:book}} \\
Certainty-transfer criterion and deficits & Criterion~\ref{crit:cp}, Eq.~\eqref{eq:criterion} & \hyperref[S-sn:crit]{Criterion~\ref*{S-sn:crit}}, \hyperref[S-prop:deficit]{Proposition~\ref*{S-prop:deficit}} \\
Dephased readout and relabelling & Section~\ref{sec:criterion} & \hyperref[S-prop:dephasing]{Proposition~\ref*{S-prop:dephasing}} \\
Cut-robust certainty transfer & Section~\ref{sec:criterion} & \hyperref[S-prop:cutrobust]{Proposition~\ref*{S-prop:cutrobust}} \\
Worst-case leakage and defect criterion & Criterion~\ref{crit:defect}, Eq.~\eqref{eq:defect} & \hyperref[S-def:eta]{Definition~\ref*{S-def:eta}}, \hyperref[S-prop:eta]{Propositions~\ref*{S-prop:eta}} and~\hyperref[S-prop:twosided]{\ref*{S-prop:twosided}}, and~\hyperref[S-crit:defect]{Criterion~\ref*{S-crit:defect}} \\
Support criterion & Criterion~\ref{crit:support} & \hyperref[S-crit:support]{Criterion~\ref*{S-crit:support}} \\
Nesting of the criteria & Figure~\ref{fig:rule}, Eq.~\eqref{eq:etadelta} & \hyperref[S-lem:implications]{Lemma~\ref*{S-lem:implications}}, \hyperref[S-rem:strict]{Remarks~\ref*{S-rem:strict}} and~\hyperref[S-rem:shift]{\ref*{S-rem:shift}}, and~\hyperref[S-prop:unitary]{Proposition~\ref*{S-prop:unitary}} \\
Soundness and completeness & Theorem~\ref{thm:soundcomplete}, Eq.~\eqref{eq:dutchbound} & \hyperref[S-thm:sc]{Theorems~\ref*{S-thm:sc}} and~\hyperref[S-thm:db]{\ref*{S-thm:db}}, \hyperref[S-prop:policy]{Proposition~\ref*{S-prop:policy}} \\
Consistency & Theorem~\ref{thm:filter}, Figure~\ref{fig:consistency}a & \hyperref[S-thm:filter]{Theorem~\ref*{S-thm:filter}}, \hyperref[S-cor:vn]{Corollary~\ref*{S-cor:vn}}, and~\hyperref[S-prop:notalgebra]{Proposition~\ref*{S-prop:notalgebra}} \\
Cost of a contradiction & Theorem~\ref{thm:budget}, Eq.~\eqref{eq:chainprice}, Figure~\ref{fig:consistency}b & \hyperref[S-thm:budget]{Theorem~\ref*{S-thm:budget}}, \hyperref[S-rem:twoattain]{Remarks~\ref*{S-rem:twoattain}}, \hyperref[S-rem:serialeta]{\ref*{S-rem:serialeta}} and~\hyperref[S-rem:chainstable]{\ref*{S-rem:chainstable}}, and~\hyperref[S-prop:entailcounter]{Propositions~\ref*{S-prop:entailcounter}} and~\hyperref[S-prop:ghz]{\ref*{S-prop:ghz}} \\
Information--leakage tradeoff & Theorem~\ref{thm:tradeoff}, Figure~\ref{fig:tradeoff} & \hyperref[S-thm:tradeoff]{Theorem~\ref*{S-thm:tradeoff}} and~\hyperref[S-cor:tradeoff]{Corollary~\ref*{S-cor:tradeoff}} \\
Refused transfer, later readings and post-selection & Eqs.~\eqref{eq:Lpred} and~\eqref{eq:FRprice}, Corollary~\ref{cor:minimal}, Proposition~\ref{prop:postselect} & \hyperref[S-prop:frimports]{Propositions~\ref*{S-prop:frimports}}, \hyperref[S-prop:postselect]{\ref*{S-prop:postselect}} and~\hyperref[S-prop:hardy]{\ref*{S-prop:hardy}} and~\hyperref[S-cor:minimal]{Corollary~\ref*{S-cor:minimal}} \\
Selective branches of the protocol, coherent and record-conditioned probabilities & Eq.~\eqref{eq:selective} & \hyperref[S-prop:selective]{Propositions~\ref*{S-prop:selective}} and~\hyperref[S-prop:frbranches]{\ref*{S-prop:frbranches}}, \hyperref[S-tab:frbranches]{Table~\ref*{S-tab:frbranches}} \\
Absoluteness and Local Friendliness & Section~\ref{sec:fr}, Eq.~\eqref{eq:glf} & \hyperref[S-thm:aoe]{Theorem~\ref*{S-thm:aoe}} and~\hyperref[S-prop:lfvertices]{Propositions~\ref*{S-prop:lfvertices}} to~\hyperref[S-prop:location]{\ref*{S-prop:location}} \\
Networks, complexity and budgets & Section~\ref{sec:networks}, Eq.~\eqref{eq:additive}, Theorem~\ref{thm:complexity} & \hyperref[S-prop:time]{Propositions~\ref*{S-prop:time}} and~\hyperref[S-prop:sources]{\ref*{S-prop:sources}}, \hyperref[S-thm:complexity]{Theorems~\ref*{S-thm:complexity}} and~\hyperref[S-thm:additive]{\ref*{S-thm:additive}}, and~\hyperref[S-cor:budget]{Corollary~\ref*{S-cor:budget}} \\
Darwinian observers & Section~\ref{sec:darwin}, Figure~\ref{fig:darwin} & \hyperref[S-prop:encap]{Propositions~\ref*{S-prop:encap}} and~\hyperref[S-prop:encapsig]{\ref*{S-prop:encapsig}} and~\hyperref[S-cor:darwinbudget]{Corollaries~\ref*{S-cor:darwinbudget}} and~\hyperref[S-cor:nmax]{\ref*{S-cor:nmax}} \\
Gate-level emulation & Figures~\ref{fig:tradeoff} and~\ref{fig:darwin}, Methods & Supplementary Note~\ref{S-sn:emulation}, \hyperref[S-tab:emulation]{Table~\ref*{S-tab:emulation}} \\
\end{tabular}
\end{ruledtabular}
\end{table*}

\section{The Frauchiger--Renner protocol, its encoding and its statistics}
\label{S-sn:protocol}

The two laboratories of the Frauchiger--Renner protocol can be encoded on two qubits, on
which its statistics follow in closed form. These statistics are the benchmark against which
every criterion is evaluated, and they show that the chain of certainties holds without
error only at the canonical preparation.

\subsection{The four agents and the encoding of their laboratories}
\label{S-sn:protocol:encoding}

The argument of Frauchiger and Renner \cite{Frauchiger2018} involves four
agents. Friend $\bar F$ in laboratory $\bar L$ holds a biased quantum coin $C$,
and friend $F$ in laboratory $L$ receives a spin $S$. $\bar F$ tosses the coin,
records the result $r$ in a memory register and prepares the spin
conditionally on it. $F$ measures the spin and records the result $z$. The outside observers $\bar W$ and $W$ then measure the closed laboratories $\bar L$
and $L$. To do so, they treat each friend, together with the friend's memory,
as part of a quantum system.

A friend's measurement correlates a memory register with the measured system,
so each laboratory occupies the two-dimensional subspace spanned by its two
possible records. The isometries
\begin{equation}
\begin{aligned}
J_{\bar L}&:\;|0\rangle\mapsto|\mathrm{heads}\rangle_{C}|m_{\mathrm h}\rangle_{\bar F},\qquad
|1\rangle\mapsto|\mathrm{tails}\rangle_{C}|m_{\mathrm t}\rangle_{\bar F},\\
J_{L}&:\;|0\rangle\mapsto|{\downarrow}\rangle_{S}|m_{-}\rangle_{F},\qquad\;\;\;\;\,
|1\rangle\mapsto|{\uparrow}\rangle_{S}|m_{+}\rangle_{F},
\end{aligned}
\label{S-eq:encoding}
\end{equation}
with orthonormal memory states, map a logical qubit onto each laboratory. The
logical qubits are the registers $q_0$ (coin laboratory) and $q_1$ (spin
laboratory) of the main text.

\begin{sproposition}[Isometric encoding]
\label{S-prop:encoding}
Let each recording be the controlled operation that maps the ready state of
the memory to the record state of \hyperref[S-eq:encoding]{Eq.~(\ref*{S-eq:encoding})} that matches the measured
value. After both recordings, the four registers are in the state
$(J_{\bar L}\otimes J_L)\bigl|\psi(a)\bigr\rangle$, with $\bigl|\psi(a)\bigr\rangle$ given in
\hyperref[S-eq:psi]{Eq.~(\ref*{S-eq:psi})}. A measurement of a laboratory in any logical basis is
implemented by undoing the friend's recording, rotating and reading the
measured system, which returns the memory to its ready state. Every statistic
of the protocol therefore equals the corresponding statistic of the two-qubit
state $\bigl|\psi(a)\bigr\rangle$.
\end{sproposition}

\begin{proof}
The coin is prepared in $\sqrt a\,|\mathrm{heads}\rangle+\sqrt{1-a}\,|\mathrm{tails}\rangle$,
and $\bar F$'s recording yields $\sqrt a\,J_{\bar L}|0\rangle+\sqrt{1-a}\,J_{\bar L}|1\rangle$.
$\bar F$ prepares $|{\downarrow}\rangle$ after heads and
$|{\rightarrow}\rangle=\frac{1}{\sqrt2}\bigl({|{\downarrow}\rangle+|{\uparrow}\rangle}\bigr)$ after
tails, and $F$'s recording maps $|{\downarrow}\rangle$ and $|{\uparrow}\rangle$ to
$J_L|0\rangle$ and $J_L|1\rangle$. The result is
$\sqrt a\,J_{\bar L}|0\rangle J_L|0\rangle+\sqrt{\frac{1-a}{2}}\,J_{\bar L}|1\rangle\bigl({J_L|0\rangle+J_L|1\rangle}\bigr)
=(J_{\bar L}\otimes J_L)\bigl|\psi(a)\bigr\rangle$. A logical observable $O$ of $\bar L$
acts as $J_{\bar L}OJ_{\bar L}^{\dagger}$ on the range of $J_{\bar L}$. Undoing the
recording maps $J_{\bar L}|j\rangle$ to $|j\rangle_C$ with the memory in its ready
state, after which a rotation and a readout of $C$ measure $O$. The same holds
for $L$, so the outcome probabilities are the expectation values of logical
observables in $\bigl|\psi(a)\bigr\rangle$.
\end{proof}

Registers that never interact with the laboratories remain in a product state
with them, and they are covered by the following lemma. The friends' memories
are entangled with the measured systems, and \hyperref[S-prop:encoding]{Proposition~\ref*{S-prop:encoding}} covers them.

\begin{slemma}[Spectator registers]
\label{S-lem:adjoined}
Let the laboratory registers be prepared in $\rho_{L}$ and further registers
in $\rho_{E}$, and let the joint evolution be $\Lambda_{L}\otimes\Lambda_{E}$,
where $\Lambda_{E}$ acts on the further registers alone. Every statistic of a
measurement on the laboratory registers then coincides with that of
$\Lambda_{L}(\rho_{L})$.
\end{slemma}
\begin{proof}
For any measurement operator $M$ on the laboratory registers,
\begin{equation*}
\Tr\bigl[(\Lambda_{L}\otimes\Lambda_{E})(\rho_{L}\otimes\rho_{E})(M\otimes\mathbb{I})\bigr]
=\Tr\bigl[\Lambda_{L}(\rho_{L})M\bigr]\,\Tr\bigl[\Lambda_{E}(\rho_{E})\bigr]=\Tr\bigl[\Lambda_{L}(\rho_{L})M\bigr],
\end{equation*}
because $\Lambda_{E}$ preserves the trace.
\end{proof}

The gate-level emulation of Supplementary Note~\ref{S-sn:emulation} realises \hyperref[S-prop:encoding]{Proposition~\ref*{S-prop:encoding}}
with qubit memories, taking $|m_{\mathrm h}\rangle=|m_{-}\rangle=|0\rangle$ and
$|m_{\mathrm t}\rangle=|m_{+}\rangle=|1\rangle$, and with controlled-NOT gates as
recordings.

\subsection{Preparation}

With amplitude $\alpha$, the coin lands heads and the spin is prepared in
$|{\downarrow}\rangle$. With amplitude $\sqrt2\,\beta$, the coin lands tails and the
spin is prepared in $|{\rightarrow}\rangle$. Encoding $|{\downarrow}\rangle$
($z=-\frac12$) and $|{\uparrow}\rangle$ ($z=+\frac12$) as $|0\rangle$ and $|1\rangle$
gives the joint state
\begin{equation}
\bigl|\psi(a)\bigr\rangle \;=\; \alpha\,|00\rangle \;+\; \beta\bigl(|10\rangle + |11\rangle\bigr),
\qquad
\alpha=\sqrt{a},\quad \beta=\sqrt{\frac{1-a}{2}} .
\label{S-eq:psi}
\end{equation}
The first label refers to $q_0$, and $a$ is the probability of heads. The
state is normalised, since $\alpha^{2}+2\beta^{2}=1$. A rotation
$R_y\bigl(2\arccos\sqrt a\bigr)$ of $q_0$, followed by a Hadamard gate on $q_1$
controlled by $q_0$, prepares it. Frauchiger and Renner's canonical choice
$a=\frac{1}{3}$ gives $\alpha=\beta=\frac{1}{\sqrt{3}}$.

\subsection{The paradoxical probability}

The outside observers measure in the basis
$|{\pm}\rangle=\frac{1}{\sqrt2}\bigl({|0\rangle\pm|1\rangle}\bigr)$, and the outcome $\ok$
corresponds to $|{-}\rangle$. Since $\langle-|0\rangle=\frac{1}{\sqrt{2}}$ and
$\langle-|1\rangle=-\frac{1}{\sqrt{2}}$, the amplitude for both observers to find
$\ok$ is
\begin{equation}
\bigl\langle -\,-\big|\psi(a)\bigr\rangle
= \alpha\,\frac{1}{\sqrt{2}}\frac{1}{\sqrt{2}}
+ \beta\,\left(-\frac{1}{\sqrt{2}}\right)\frac{1}{\sqrt{2}}
+ \beta\,\left(-\frac{1}{\sqrt{2}}\right)\left(-\frac{1}{\sqrt{2}}\right)
= \frac{\alpha}{2}.
\label{S-eq:amp}
\end{equation}
The two terms proportional to $\beta$ cancel, and this interference drives the
paradox. The probability of the paradoxical outcome is therefore
\begin{equation}
p_{\ok\ok}(a) \;=\; \left|\frac{\alpha}{2}\right|^{2} \;=\; \frac{a}{4},
\label{S-eq:pokok}
\end{equation}
which equals $\frac{1}{12}$ at the canonical preparation.

\subsection{The chain of certainties and its gap}
\label{S-sn:protocol:chain}

The paradox chains three inferences. An observation of tails
guarantees to $\bar F$ that the spin was prepared in $|{\rightarrow}\rangle$, and
since $\langle\ok|{\rightarrow}\rangle=0$, $\bar F$ concludes that $W$ will obtain
$\fail$. Next, $F$, on observing $z=+\frac12$, concludes that the coin showed
tails, because heads prepares $|{\downarrow}\rangle$. Finally, after observing $\ok$,
$\bar W$ concludes that $F$ obtained $z=+\frac12$, chains the three conclusions
under assumption (C) and infers that $W$ must obtain $\fail$. The chain declares
the joint outcome $(\ok,\ok)$ impossible, which contradicts the Born
probability \hyperref[S-eq:pokok]{Eq.~(\ref*{S-eq:pokok})}, and Supplementary Note~\ref{S-sn:budget:fr} identifies the
transfer on which it rests. The inference of $\bar W$ holds without
error only at the canonical preparation.

\begin{sproposition}[Certainty gap]
\label{S-prop:gap}
The probability that $\bar W$ registers $\ok$ while $F$ registers $z=-\frac12$ is
\begin{equation}
P\left(\bar w=\ok,\;z=-\frac12\right)=\frac{(\alpha-\beta)^{2}}{2}.
\label{S-eq:gap}
\end{equation}
It vanishes if and only if $\alpha=\beta$, which holds only for $a=\frac{1}{3}$.
\end{sproposition}

\begin{proof}
The event corresponds to the projector
$|{-}\rangle\!\langle{-}|\otimes|0\rangle\!\langle0|$. The $q_1=|0\rangle$ part of
\hyperref[S-eq:psi]{Eq.~(\ref*{S-eq:psi})} is $\bigl({\alpha|0\rangle+\beta|1\rangle}\bigr)|0\rangle$, whose overlap with
$|{-}\rangle|0\rangle$ is $\frac{\alpha-\beta}{\sqrt{2}}$. Squaring gives
\hyperref[S-eq:gap]{Eq.~(\ref*{S-eq:gap})}, which vanishes for $\alpha=\beta$. Substituting $\alpha^{2}=a$ and
$\beta^{2}=\frac{1-a}{2}$ gives $a=\frac{1-a}{2}$, that is, $a=\frac{1}{3}$.
\end{proof}

For any preparation other than $a=\frac{1}{3}$, the inference of $\bar W$ fails with
the probability \hyperref[S-eq:gap]{Eq.~(\ref*{S-eq:gap})}. Treating $a$ as a parameter turns the paradox
into a continuous family of states along which the degradation of the
argument can be followed.

\subsection{Local marginals}

\begin{sproposition}[Single-register probabilities]
\label{S-prop:marginals}
The probabilities that each outside observer obtains $\ok$ are
\begin{equation}
P(\bar w = \ok) = \frac{1-2\alpha\beta}{2},
\qquad
P(w = \ok) = \frac{a}{2}.
\label{S-eq:marginals}
\end{equation}
The marginal of $W$ determines $a$, whereas the marginal of $\bar W$ is
symmetric under $a\leftrightarrow1-a$.
\end{sproposition}

\begin{proof}
For $\bar W$, the $q_1=|0\rangle$ part of \hyperref[S-eq:psi]{Eq.~(\ref*{S-eq:psi})} projects onto $|{-}\rangle$
with amplitude $\frac{\alpha-\beta}{\sqrt{2}}$, and the part $\beta|1\rangle|1\rangle$
with amplitude $-\frac{\beta}{\sqrt{2}}$. The sum of their squares is
$\frac{(\alpha-\beta)^{2}+\beta^{2}}{2}=\frac{1-2\alpha\beta}{2}$. For $W$, the part
$\alpha|0\rangle|0\rangle$ projects onto $|{-}\rangle$ with amplitude
$\frac{\alpha}{\sqrt{2}}$, while the part $\beta|1\rangle\bigl({|0\rangle+|1\rangle}\bigr)$ gives
$\beta\bigl({\frac{1}{\sqrt{2}}-\frac{1}{\sqrt{2}}}\bigr)=0$, so the probability is
$\frac{a}{2}$. The product $\alpha\beta=\sqrt{\frac{a(1-a)}{2}}$ has the
stated symmetry.
\end{proof}

\section{The paradox as a game: sure loss and scoring rules}
\label{S-sn:game}

Chaining the paradoxical inference exposes an agent to a
sure loss, a Dutch book, and to unbounded penalties under strictly proper
scoring rules. These costs make an illicit import quantifiable, as a usable
criterion requires, and observable, as a testable one requires.

\subsection{Probabilities as fair prices}
\label{S-sn:dutchbook}

In the operational vocabulary of Ramsey and de Finetti \cite{deFinetti1937}, the probability
of an event is the
fair price of a ticket that pays one unit if the event occurs. \hyperref[S-tab:dictionary]{Table~\ref*{S-tab:dictionary}}
translates this vocabulary into physical terms. Caves, Fuchs and Schack
\cite{Caves2002}, and Pitowsky \cite{Pitowsky2003}, extended the framework to
quantum probabilities, which allows a logical inconsistency to be measured in
units of an applied stake.

\begin{table*}[htbp]
\centering
\caption{Operational probability terminology and its physical translation.}
\label{S-tab:dictionary}
\begin{ruledtabular}
\begin{tabular}{p{3.6cm}p{10.4cm}}
Term & Physical meaning \\
\hline
event $E$ & a measurement outcome, represented by a projector $\Pi_E$ \\
ticket on $E$ & a contract paying one unit if $E$ occurs, with expected value $\Tr[\rho\,\Pi_E]$ in the state $\rho$ \\
price $q$ of a ticket & the agent's probability for $E$, at which trading is neutral for the agent \\
buying at price $q$ & paying $q$ to receive one unit if $E$ occurs, with net return $\mathbf{1}_E-q$, where $\mathbf{1}_E$ indicates $E$ \\
selling at price $q$ & receiving $q$ and paying one unit if $E$ occurs, with net return $q-\mathbf{1}_E$ \\
stake $S$ & a factor that scales all transactions \\
sure loss (Dutch book) & a finite set of transactions, each acceptable at the agent's prices, with a negative total return for every outcome \\
\end{tabular}
\end{ruledtabular}
\end{table*}

\begin{stheorem}[Coherence \cite{deFinetti1937,Kemeny1955}]
\label{S-thm:coherence}
Consider a finite Boolean algebra of events, equivalently the unions of the
cells of a finite measurement partition. A price assignment avoids a Dutch book
over the associated indicator gambles if and only if it defines a normalised,
additive probability measure. In particular, two different prices for the
same event admit a sure loss.
\end{stheorem}

Physically, a coherent set of prices consists of the expectation values of
projectors in a single density operator. Two different prices for one event
would evaluate a single observable in two conflicting states at once.

Three notions are kept apart below. The leakage of
\hyperref[S-sn:crit]{Criterion~\ref*{S-sn:crit}} is a Born probability, determined by the state and the channel.
The Dutch book is a consequence for an agent who accepts bets at
imported prices and at Born prices, either at the same time or in succession
(\hyperref[S-prop:policy]{Proposition~\ref*{S-prop:policy}}). The estimation
of the leakage from repeated runs is an experimental task, treated in
Supplementary Note~\ref{S-sn:networks:additive}.

\subsection{Two prices for the paradoxical outcome}
\label{S-sn:twoprices}

An agent who chains the inferences of Supplementary Note~\ref{S-sn:protocol:chain} across the channels
of Supplementary Note~\ref{S-sn:budget:fr} concludes that $(\ok,\ok)$ is impossible and assigns it
the price
\begin{equation}
q_{\mathrm{chain}}\bigl((\ok,\ok)\bigr)=0 .
\label{S-eq:qchain}
\end{equation}
Quantum theory applied to the preparation, as assumption (Q) permits, gives
the Born price
\begin{equation}
q_{\mathrm{Born}}\bigl((\ok,\ok)\bigr)=p_{\ok\ok}(a)=\frac{a}{4}>0 .
\label{S-eq:qborn}
\end{equation}

\begin{sproposition}[Sure loss]
\label{S-prop:book}
Let an agent hold both prices \hyperref[S-eq:qchain]{Eqs.~(\ref*{S-eq:qchain})} and~\hyperref[S-eq:qborn]{(\ref*{S-eq:qborn})}. Take any stake $S>0$ and margins $\varepsilon_1,\varepsilon_2>0$ with
$\varepsilon_1+\varepsilon_2<p_{\ok\ok}$. The agent agrees to sell a ticket on $(\ok,\ok)$
for $S\varepsilon_1$, which exceeds the chained price $0$. The agent also agrees to
buy one for $S(p_{\ok\ok}-\varepsilon_2)$, which is below the Born price. The two
transactions return
\begin{equation}
-S\bigl(p_{\ok\ok}-\varepsilon_1-\varepsilon_2\bigr)<0
\label{S-eq:netloss}
\end{equation}
for every outcome.
\end{sproposition}

\begin{proof}
By \hyperref[S-tab:dictionary]{Table~\ref*{S-tab:dictionary}}, the sale returns $S(\varepsilon_1-\mathbf{1}_E)$ and the
purchase returns $S(\mathbf{1}_E-p_{\ok\ok}+\varepsilon_2)$. The indicator cancels in
the sum, which gives \hyperref[S-eq:netloss]{Eq.~(\ref*{S-eq:netloss})}, and the condition on the margins makes
it negative.
\end{proof}

Figure~\ref{fig:book} of the main text shows this mechanism. At the canonical
preparation, the guaranteed loss per unit stake approaches $\frac{1}{12}$, the
Born probability of $(\ok,\ok)$. It is the rate of one half that $F$ incurs by
importing the statement $w=\fail$, multiplied by the probability $\frac{1}{6}$ of
the trigger $\bar w=\ok$ (\hyperref[S-prop:frimports]{Proposition~\ref*{S-prop:frimports}}). An agent restricted by
\hyperref[S-sn:crit]{Criterion~\ref*{S-sn:crit}} refuses the transfer that produces \hyperref[S-eq:qchain]{Eq.~(\ref*{S-eq:qchain})}, so it holds
a single coherent price and avoids the sure loss.

\subsection{Eliciting probabilities with scoring rules}
\label{S-sn:scoring}

\hyperref[S-prop:book]{Proposition~\ref*{S-prop:book}} assumes that the agent transacts at its stated prices.
Strictly proper scoring rules \cite{Brier1950,Good1952,Gneiting2007} enforce
this behaviour, because they penalise inaccurate reports, so that truthful
reporting minimises the expected penalty.

\begin{sproposition}[Penalty for the chained report]
\label{S-prop:score}
Under the quadratic rule, with penalty $(q-\mathbf{1}_E)^{2}$, the report $q=0$
raises the expected penalty per round by $p_{\ok\ok}^{2}$ above that of the
report $q=p_{\ok\ok}$. Under the logarithmic rule, with penalty $-\ln q$ if $E$
occurs and $-\ln(1-q)$ otherwise, the report $q=0$ has an infinite expected
penalty in a single round. The infinite penalty is realised at the first
occurrence of $E$, whose waiting time is geometric with mean
$\frac{1}{p_{\ok\ok}}$ rounds.
\end{sproposition}

\begin{proof}
The expected quadratic penalty is $f(q)=q^{2}(1-p)+(1-q)^{2}p$, whose derivative
$f'(q)=2(q-p)$ places the minimum $p(1-p)$ at $q=p$. Since $f(0)=p$, the excess
is $p^{2}$. Under the logarithmic rule, the report $q=0$ incurs the penalty
$-\ln 0=\infty$ with probability $p>0$ in each round, so its expectation is
infinite. The rounds are independent, so the first occurrence of $E$ has a
geometric waiting time with mean $\frac{1}{p}$ \cite{Billingsley1995}.
\end{proof}

At the canonical preparation, the quadratic excess is $\frac{1}{144}$ per round,
and the logarithmic penalty is realised after twelve rounds on average.

Game-based treatments of Wigner's friend scenarios address related questions.
Del Santo, Manzano and Brukner consider a bubble-switching game, in which
observers change information perspectives and determine when another
observer's state assignment can be adopted and verified
\cite{DelSantoManzanoBrukner2025}. Garc\'{\i}a D\'{\i}az, Brandenburger and Scarpa
prove a quantum agreement theorem for agents who share common certainty about
a fixed state \cite{GarciaDiaz2026}. Commuting measurements force agreement,
non-commuting ones permit disagreement, extreme disagreement of the 0--1 kind
is excluded, and classical recording restores agreement. Their analysis
concerns static common certainty on one state. Arguments against probabilistic
forms of assumption (C) also exist for classical agents who are duplicated or
lose their memory \cite{JonesMueller2026,Walleghem2024Beauty}. They concern an
agent's uncertainty about its own place in the protocol. The present game makes the
inconsistency between an imported certainty and the recipient's Born
assignment operational across a specified intervening channel $\Lambda$. The
sure-loss rate is the probability that this process displaces from the
recorded proposition. \hyperref[S-prop:book]{Proposition~\ref*{S-prop:book}} gives the loss for the paradoxical
outcome, and \hyperref[S-thm:sc]{Theorem~\ref*{S-thm:sc}} extends the construction to arbitrary records and
to all the events they exclude.

\section{The certainty-transfer criterion: hierarchy, soundness and completeness}
\label{S-sn:criterion}

A channel is allowed when importing a record across it admits no sure loss. The largest
sure-loss rate over all excluded events turns out to be the leakage, and three sufficient
conditions, ordered by the information they require, guarantee that the leakage vanishes.
Assumption (C), restricted in this way, decides every proposed transfer and states the
information that the decision requires.

\subsection{Statement}
\label{S-sn:criterion:statement}

Agent $B$'s recording makes the projector $\Pi_B$ true, which is the stored value or
a prediction about another system. A state $\rho_B$ is called
\emph{$\Pi_B$-certain} when $\Tr[\rho_B\Pi_B]=1$, and $B$'s state assignment at the
time of recording is $\Pi_B$-certain. Every event $\Pi_E$ excluded by the record
then has probability zero. An agent $A$
who imports $B$'s certainty adopts the prices $q_{\mathrm{import}}(\Pi_B)=1$ and
$q_{\mathrm{import}}(\Pi_E)=0$.

The channel between $B$'s recording and $A$'s inference is a CPTP map $\Lambda$. It
comprises $A$'s operations, including $A$'s own measurement, interventions by third
parties and decoherence in the causal past of the inference. Under this propagation model, $A$'s reference
state is $\rho_A=\Lambda(\rho_B)$, which assigns the Born prices $\Tr[\rho_A\Pi_B]$
and $\Tr[\rho_A\Pi_E]$. The criterion below is a conditional test of operational
consistency relative to the specified model $\rho_A=\Lambda(\rho_B)$. An agent who
holds further side information, or who conditions on an additional event, must
specify the corresponding conditional input state and channel.
\hyperref[S-prop:selective]{Proposition~\ref*{S-prop:selective}} treats the branches of an instrument, and
\hyperref[S-prop:postselect]{Proposition~\ref*{S-prop:postselect}} treats post-selection on an outcome. Observers with different state assignments can each apply the framework.

\begin{scriterion}[Criterion~\ref{crit:cp} of the main text]
\label{S-sn:crit}
A channel $\Lambda$ acting on $\rho_B$ is \emph{allowed} to transfer $B$'s certainty to
$A$ if and only if the imported prices admit no sure loss against the Born
prices of $\rho_A$. The bets considered are those on $\Pi_B$ and on every excluded
event.
Equivalently, the channel is allowed if and only if the \emph{leakage} vanishes,
\begin{equation}
L(\rho_B)\;=\;1-\Tr\bigl[\Lambda(\rho_B)\,\Pi_B\bigr]=0.
\label{S-eq:leak}
\end{equation}
If $B$ holds the record only with probability $\Tr[\rho_B\Pi_B]=1-\varepsilon_B$, every
proposition $\Pi\geqslant\Pi_B$ retains a post-channel Born probability of at least
$\qlow\coloneqq1-D_{\Pi_B}(\rho_B;\Lambda)$, so purchasing a ticket on $\Pi$ at a price
$p\leqslant\qlow$ never exceeds its post-channel Born value. Here
$D_{\Pi_B}(\rho_B;\Lambda)=1-\Tr\bigl[\Lambda(\rho_B)\Pi_B\bigr]$ is the total post-channel deficit.
\end{scriterion}

\begin{sproposition}[Decrement and deficit]
\label{S-prop:deficit}
Let $\Tr[\rho_B\Pi_B]=1-\varepsilon_B$, and define the signed decrement
$\Delta(\rho_B)=\Tr\Bigl[{\rho_B\bigl(\Pi_B-\Lambda^{\dagger}(\Pi_B)\bigr)}\Bigr]$ and the total deficit
$D(\rho_B)=1-\Tr\bigl[\Lambda(\rho_B)\Pi_B\bigr]$.
\begin{enumerate}
\item[(i)] $D(\rho_B)=\varepsilon_B+\Delta(\rho_B)$, which reduces to the leakage when $\varepsilon_B=0$.
\item[(ii)] $\max_{\Pi_E:\,\Pi_E\Pi_B=0}\Tr\bigl[\Lambda(\rho_B)\Pi_E\bigr]=D(\rho_B)$, and the maximum is attained by $\Pi_E=\mathbb{I}-\Pi_B$.
\item[(iii)] Every proposition $\Pi\geqslant\Pi_B$ satisfies $\Tr\bigl[\Lambda(\rho_B)\Pi\bigr]\geqslant\qlow=1-\varepsilon_B-\Delta(\rho_B)=1-D(\rho_B)$.
\item[(iv)] The decrement $\Delta(\rho_B)$ can be negative.
\end{enumerate}
\end{sproposition}

\begin{proof}
(i) By the definition of the adjoint,
$\Tr\bigl[\Lambda(\rho_B)\Pi_B\bigr]=\Tr\bigl[\rho_B\Lambda^{\dagger}(\Pi_B)\bigr]=1-\varepsilon_B-\Delta(\rho_B)$.
(ii) The condition $\Pi_E\Pi_B=0$ is equivalent to $\Pi_E\leqslant\mathbb{I}-\Pi_B$, and
positivity of $\Lambda(\rho_B)$ gives
$\Tr\bigl[\Lambda(\rho_B)\Pi_E\bigr]\leqslant\Tr\bigl[{\Lambda(\rho_B)(\mathbb{I}-\Pi_B)}\bigr]=D(\rho_B)$. The
projector $\mathbb{I}-\Pi_B$ is itself excluded. (iii) The relation $\Pi\geqslant\Pi_B$
and positivity give $\Tr\bigl[\Lambda(\rho_B)\Pi\bigr]\geqslant\Tr\bigl[\Lambda(\rho_B)\Pi_B\bigr]=1-D(\rho_B)$.
(iv) For $\Pi_B=|0\rangle\!\langle0|$, $\rho_B=(1-\varepsilon)|0\rangle\!\langle0|+\varepsilon|1\rangle\!\langle1|$
and the reset channel $\Lambda(\rho)=\Tr[\rho]\,|0\rangle\!\langle0|$, the adjoint gives
$\Lambda^{\dagger}(\Pi_B)=\mathbb{I}$, so $\Delta(\rho_B)=-\varepsilon$.
\end{proof}

The leakage is the probability that reading the record after the channel fails
to return the recorded value. The threshold $\qlow$ is a lower bound on
post-channel Born probabilities, and certainty transfers only when $\qlow=1$.
\hyperref[S-thm:sc]{Theorem~\ref*{S-thm:sc}} shows that purchases
at prices up to $\qlow$ cannot be combined with Born-priced transactions into a
sure loss.

Agent $A$ requires a description of the channel $\Lambda$ but no model of $B$'s
apparatus or reasoning, which enter only through $\Pi_B$. Settling a ticket on
$\Pi_B$ or on an excluded event requires a measurement of the corresponding
projector after the channel. When $A$'s inference rests on a coherent measurement,
implemented by a unitary rotation of the record register followed by a
computational-basis readout, the readout settles the bet in every run. When
$A$ instead performs an operation incompatible with reading $\Pi_B$ or $\Pi_E$
after $\Lambda$, the Dutch book of \hyperref[S-sn:crit]{Criterion~\ref*{S-sn:crit}} is evaluated in the
dispositional sense of de Finetti \cite{deFinetti1937,Caves2002,Pitowsky2003}.
The evaluation then refers to a verification run in which $\rho_A$ is probed by
$\{\Pi_E,\mathbb{I}-\Pi_E\}$.

\subsection{Certainty and support}
\label{S-sn:criterion:support}

\begin{slemma}[Certainty and support]
\label{S-lem:support}
For any state $\rho$ and projector $\Pi$, the conditions $\Tr[\rho\,\Pi]=1$,
$\rho=\Pi\rho\,\Pi$ and $\operatorname{supp}\rho\leqslant\Pi$ are equivalent.
\end{slemma}

\begin{proof}
Let $\Tr[\rho\,\Pi]=1$ and $\Pi^{\perp}=\mathbb{I}-\Pi$. The operator
$\Pi^{\perp}\rho\,\Pi^{\perp}$ is positive and has trace $\Tr[\rho\,\Pi^{\perp}]=0$, so it
vanishes. Writing it as $(\rho^{\frac{1}{2}}\Pi^{\perp})^{\dagger}(\rho^{\frac{1}{2}}\Pi^{\perp})$
shows that $\rho^{\frac{1}{2}}\Pi^{\perp}=0$, hence $\rho\,\Pi^{\perp}=\Pi^{\perp}\rho=0$
\cite{Bhatia1997}, and $\rho=(\Pi+\Pi^{\perp})\rho(\Pi+\Pi^{\perp})=\Pi\rho\,\Pi$. The
condition $\rho=\Pi\rho\,\Pi$ places the range of $\rho$ inside the range of $\Pi$.
Finally, $\operatorname{supp}\rho\leqslant\Pi$ gives
$\Tr[\rho\,\Pi]=\Tr[\rho\operatorname{supp}\rho]=1$.
\end{proof}

\subsection{Worst-case leakage and the sufficient criteria}
\label{S-sn:criterion:ladder}

An agent who lacks full knowledge of $\rho_B$ cannot evaluate \hyperref[S-eq:leak]{Eq.~(\ref*{S-eq:leak})}.
Two quantities of the channel alone then bound the leakage.

\begin{sdefinition}[Worst-case leakage and defect]
\label{S-def:eta}
For a record $\Pi_B$ and a channel $\Lambda$, the \emph{worst-case leakage} is
$\eta=\eta_{\Pi_B}(\Lambda)=\Bigl\|{\Pi_B\bigl(\mathbb{I}-\Lambda^{\dagger}(\Pi_B)\bigr)\Pi_B}\Bigr\|_{\infty}$,
and the \emph{defect} is
$\delta=\delta_{\Pi_B}(\Lambda)=\bigl\|{\Lambda^{\dagger}(\Pi_B)-\Pi_B}\bigr\|_{\infty}$.
\end{sdefinition}

\begin{sproposition}[Worst-case leakage]
\label{S-prop:eta}
Every state with $\Tr[\rho_B\Pi_B]=1$ satisfies
\begin{equation}
L(\rho_B)=\Tr\Bigl[\rho_B\,\Pi_B\bigl(\mathbb{I}-\Lambda^{\dagger}(\Pi_B)\bigr)\Pi_B\Bigr]\leqslant\eta,
\qquad
\sup_{\rho_B:\,\Tr[\rho_B\Pi_B]=1}L(\rho_B)=\eta\leqslant\delta .
\label{S-eq:etabound}
\end{equation}
Moreover, $\eta=0$ if and only if $\Pi_B\Lambda^{\dagger}(\Pi_B)\Pi_B=\Pi_B$, that is,
if and only if every state that makes the record certain keeps it certain
after the channel.
\end{sproposition}

\begin{proof}
By \hyperref[S-lem:support]{Lemma~\ref*{S-lem:support}}, $\rho_B=\Pi_B\rho_B\Pi_B$, so
$L(\rho_B)=\Tr\Bigl[{\rho_B\bigl(\mathbb{I}-\Lambda^{\dagger}(\Pi_B)\bigr)}\Bigr]=\Tr[\rho_BM]$ with
$M=\Pi_B\bigl({\mathbb{I}-\Lambda^{\dagger}(\Pi_B)}\bigr)\Pi_B$. The operator $M$ is positive,
because $0\leqslant\Lambda^{\dagger}(\Pi_B)\leqslant\mathbb{I}$, and it is supported in the
range of $\Pi_B$. Hence $L(\rho_B)\leqslant\|M\|_{\infty}=\eta$. Equality holds for the
pure state of an eigenvector of $M$ with the largest eigenvalue, which lies in
the range of $\Pi_B$, or for any $\Pi_B$-certain state if $M=0$. Since $\Pi_B\Pi_B\Pi_B=\Pi_B$,
the operator $M=\Pi_B\bigl({\Pi_B-\Lambda^{\dagger}(\Pi_B)}\bigr)\Pi_B$ is a compression of
$\Pi_B-\Lambda^{\dagger}(\Pi_B)$. Compression by a projector does not increase the
operator norm \cite{Bhatia1997}, so $\eta\leqslant\delta$. Finally, $M=0$ is
equivalent to $\Pi_B\Lambda^{\dagger}(\Pi_B)\Pi_B=\Pi_B$, and by the first part it
holds if and only if $L(\rho_B)=0$ for every $\Pi_B$-certain state.
\end{proof}

\begin{scriterion}[Criterion~\ref{crit:defect} of the main text]
\label{S-crit:defect}
A channel is guaranteed to be allowed for every state that makes the record
certain if its defect vanishes, $\delta=0$, so that $\Pi_B$ lies in the
fixed-point set \hyperref[S-eq:fixset]{Eq.~(\ref*{S-eq:fixset})}.
\end{scriterion}

\begin{scriterion}[Criterion~\ref{crit:support} of the main text]
\label{S-crit:support}
A channel is guaranteed to be allowed if every operation of the channel acts
non-trivially only on registers disjoint from the support of $\Pi_B$, or in
regions space-like separated from it.
\end{scriterion}

\begin{sproposition}[Two-sided preservation]
\label{S-prop:twosided}
The defect vanishes, $\delta_{\Pi_B}(\Lambda)=0$, if and only if
$\eta_{\Pi_B}(\Lambda)=\eta_{\mathbb{I}-\Pi_B}(\Lambda)=0$. More generally, for a projective
record $\{\Pi_b\}$ with $\sum_b\Pi_b=\mathbb{I}$, the relation $\Lambda^{\dagger}(\Pi_b)=\Pi_b$
holds for every $b$ if and only if $\eta_{\Pi_b}(\Lambda)=0$ for every $b$.
\end{sproposition}

\begin{proof}
If $\Lambda^{\dagger}(\Pi_B)=\Pi_B$, unitality gives $\Lambda^{\dagger}(\mathbb{I}-\Pi_B)=\mathbb{I}-\Pi_B$,
and both worst-case leakages vanish. For the converse, let $X_b=\Lambda^{\dagger}(\Pi_b)$,
so that $0\leqslant X_b\leqslant\mathbb{I}$ and $\sum_bX_b=\mathbb{I}$. If $\eta_{\Pi_b}=0$, every
unit vector $v$ in the range of $\Pi_b$ satisfies $\langle v|X_b|v\rangle=1$, and
$X_b\leqslant\mathbb{I}$ forces $X_bv=v$. The remaining terms then satisfy
$\sum_{b'\neq b}\langle v|X_{b'}|v\rangle=0$, and positivity forces $X_{b'}v=0$. The
ranges of the $\Pi_b$ span $\mathcal{H}$, so $X_b=\Pi_b$ for every $b$. The binary
case is the record $\{\Pi_B,\mathbb{I}-\Pi_B\}$.
\end{proof}

The defect criterion therefore certifies the preservation of every value of
the record, which is the quantum non-demolition property
\cite{Braginsky1980}. The worst-case leakage certifies only the value that was
recorded. The reset channel $\Lambda(\rho)=\Tr[\rho]\,|0\rangle\!\langle0|$ with
$\Pi_B=|0\rangle\!\langle0|$ has $\Lambda^{\dagger}(\Pi_B)=\mathbb{I}$, so $\eta=0$ while $\delta=1$,
because the channel preserves the record value $0$ for every state and destroys
the value $1$.

\begin{slemma}[Implications between the criteria]
\label{S-lem:implications}
Every state with $\Tr[\rho_B\Pi_B]=1$ satisfies $L(\rho_B)\leqslant\eta\leqslant\delta$, so
\hyperref[S-crit:defect]{Criterion~\ref*{S-crit:defect}} gives $L(\rho_B)=0$ for every such state. Every state $\rho$
satisfies $\bigl|\Delta(\rho)\bigr|\leqslant\delta$. If every Kraus operator of $\Lambda$ commutes
with $\Pi_B$, then $\delta=0$, and in particular \hyperref[S-crit:support]{Criterion~\ref*{S-crit:support}} implies
\hyperref[S-crit:defect]{Criterion~\ref*{S-crit:defect}}.
\end{slemma}

\begin{proof}
The first chain is \hyperref[S-prop:eta]{Proposition~\ref*{S-prop:eta}}. For any state, the H\"older inequality
$\bigl|\Tr[\rho X]\bigr|\leqslant\|\rho\|_{1}\|X\|_{\infty}$ with $X=\Pi_B-\Lambda^{\dagger}(\Pi_B)$ gives
$\bigl|\Delta(\rho)\bigr|\leqslant\delta$ \cite{Bhatia1997,Watrous2018}. If $K_i\Pi_B=\Pi_BK_i$
for every $i$, trace preservation gives
$\Lambda^{\dagger}(\Pi_B)=\Pi_B\sum_iK_i^{\dagger}K_i=\Pi_B$. Operations on disjoint
registers, or in space-like separated regions, commute with $\Pi_B$
\cite{Haag1996}.
\end{proof}

\hyperref[S-crit:defect]{Criterion~\ref*{S-crit:defect}} requires a model of the channel, which then acts as a
quantum non-demolition channel for the record \cite{Braginsky1980}.
\hyperref[S-crit:support]{Criterion~\ref*{S-crit:support}} requires only an inventory of the registers on which
each operation acts, and routine inferences succeed on this basis without a
quantitative channel model.

\begin{sproposition}[Incompleteness of the channel criteria]
\label{S-prop:incomplete}
A channel can have the largest possible defect and worst-case leakage,
$\delta=\eta=1$, while $L(\rho_B)=0$ for a particular state.
\end{sproposition}
\begin{proof}
On $\mathbb{C}^{3}$, let $\Pi=|0\rangle\!\langle0|+|1\rangle\!\langle1|$, and let $U$ fix $|0\rangle$
and map $|1\rangle\mapsto|2\rangle$ and $|2\rangle\mapsto-|1\rangle$. Then
$U^{\dagger}\Pi U=|0\rangle\!\langle0|+|2\rangle\!\langle2|$, so
$U^{\dagger}\Pi U-\Pi=|2\rangle\!\langle2|-|1\rangle\!\langle1|$ has norm $\delta=1$, and
$\Pi(\mathbb{I}-U^{\dagger}\Pi U)\Pi=|1\rangle\!\langle1|$ has norm $\eta=1$. For the state
$\rho=|0\rangle\!\langle0|$, both $\Tr[\rho\Pi]=1$ and $\Tr[U\rho U^{\dagger}\Pi]=1$ hold, so
$L(\rho)=0$.
\end{proof}

\begin{sremark}[Strict ordering]
\label{S-rem:strict}
The implications from \hyperref[S-crit:support]{Criterion~\ref*{S-crit:support}} to \hyperref[S-crit:defect]{Criterion~\ref*{S-crit:defect}}, from
\hyperref[S-crit:defect]{Criterion~\ref*{S-crit:defect}} to $\eta=0$, and from $\eta=0$ to $L(\rho_B)=0$ for every
$\Pi_B$-certain state do not reverse. A controlled-NOT gate that is controlled by the
record and targets another register fails \hyperref[S-crit:support]{Criterion~\ref*{S-crit:support}} but has
$\delta=0$. The reset channel has $\eta=0$ and $\delta=1$.
\hyperref[S-prop:incomplete]{Proposition~\ref*{S-prop:incomplete}} gives $L(\rho_B)=0$ with $\eta=\delta=1$.
\end{sremark}

\subsection{Unitary channels and the dephased readout}
\label{S-sn:criterion:unitary}

\begin{slemma}[Difference of rank-one projectors]
\label{S-lem:rankone}
For unit vectors $u$ and $v$, the operator
$X=|u\rangle\!\langle u|-|v\rangle\!\langle v|$ has the eigenvalues
$\pm\sqrt{1-\bigl|\langle u|v\rangle\bigr|^{2}}$ and $0$, so
$\|X\|_{\infty}=\sqrt{1-\bigl|\langle u|v\rangle\bigr|^{2}}$.
\end{slemma}

\begin{proof}
$X$ is self-adjoint and traceless, and it acts on the span of $u$ and $v$,
which has dimension at most two. Its non-zero eigenvalues $\pm\lambda$ therefore
satisfy $2\lambda^{2}=\Tr X^{2}=2-2\bigl|\langle u|v\rangle\bigr|^{2}$ \cite{Bhatia1997}.
\end{proof}

\begin{sproposition}[Unitary channels]
\label{S-prop:unitary}
For a unitary channel $\Lambda(\rho)=U\rho\,U^{\dagger}$ on a Hilbert space $\mathcal{H}$ of
any dimension, the worst-case leakage $\eta(U)$ is the largest leakage over the
$\Pi_B$-certain states, and
\begin{equation}
\begin{aligned}
\delta(U)^{2}\;&=\;\bigl\|U^{\dagger}\Pi_BU-\Pi_B\bigr\|_{\infty}^{2}\\
&=\;\max\Bigl\{\bigl\|(\mathbb{I}-\Pi_B)\,U\,\Pi_B\bigr\|_{\infty}^{2},\;\bigl\|(\mathbb{I}-\Pi_B)\,U^{\dagger}\,\Pi_B\bigr\|_{\infty}^{2}\Bigr\}\;=\;\max\bigl\{\eta(U),\,\eta(U^{\dagger})\bigr\}.
\end{aligned}
\label{S-eq:dsquared}
\end{equation}
If $\min\bigl\{{\operatorname{rank}\Pi_B,\operatorname{rank}(\mathbb{I}-\Pi_B)}\bigr\}<\infty$, in particular
whenever $\dim\mathcal{H}<\infty$, the two worst-case leakages coincide, and
\begin{equation}
\eta(U)\;=\;\Bigl\|\Pi_B\bigl(\mathbb{I}-U^{\dagger}\Pi_BU\bigr)\Pi_B\Bigr\|_{\infty}\;=\;\bigl\|(\mathbb{I}-\Pi_B)\,U\,\Pi_B\bigr\|_{\infty}^{2}\;=\;\bigl\|U^{\dagger}\Pi_BU-\Pi_B\bigr\|_{\infty}^{2}\;=\;\delta(U)^{2}.
\label{S-eq:etaeqdelta}
\end{equation}
Every $\Pi_B$-certain state therefore satisfies $L(\rho_B)\leqslant\eta(U)=\delta^{2}$. If
the record is rank one, $\Pi_B=|b\rangle\!\langle b|\otimes\mathbb{I}$, and $U=U_R\otimes V$, every
such state attains $L(\rho_B)=\eta=\delta^{2}=1-\bigl|\langle b|U_R|b\rangle\bigr|^{2}$.
Non-unitary channels can violate the quadratic bound.
\end{sproposition}

\begin{proof}
Let $P=\Pi_B$, $P^{\perp}=\mathbb{I}-P$ and $Q=U^{\dagger}PU$. The two-projection norm identity of Krein, Krasnoselskii and Milman
\cite{Bottcher2010} follows from $(P-Q)^{2}=P(\mathbb{I}-Q)P+P^{\perp}QP^{\perp}$, whose two
terms act on orthogonal subspaces, so $\delta^{2}$ is the larger of their norms. The first term equals
$PU^{\dagger}P^{\perp}UP=(P^{\perp}UP)^{\dagger}(P^{\perp}UP)$, whose norm is
$\|P^{\perp}UP\|_{\infty}^{2}$, the largest value of $1-\langle v|U^{\dagger}PU|v\rangle$
over unit vectors $v$ in the range of $P$, which is $\eta(U)$ by \hyperref[S-prop:eta]{Proposition~\ref*{S-prop:eta}}.
The second term equals $(P^{\perp}Q)(P^{\perp}Q)^{\dagger}$, and unitary invariance
gives its norm as $\|P^{\perp}U^{\dagger}P\|_{\infty}^{2}=\eta(U^{\dagger})$, which proves
\hyperref[S-eq:dsquared]{Eq.~(\ref*{S-eq:dsquared})}. Now let $k=\operatorname{rank}P<\infty$, and write
\begin{equation*}
U=\begin{pmatrix}A&B\\ C&D\end{pmatrix}
\end{equation*}
relative to $\operatorname{ran}P\oplus\operatorname{ran}P^{\perp}$, so that $A$ is a $k\times k$
matrix, $C=P^{\perp}UP$ and $B^{\dagger}=P^{\perp}U^{\dagger}P$. The relations
$U^{\dagger}U=\mathbb{I}$ and $UU^{\dagger}=\mathbb{I}$ give $A^{\dagger}A+C^{\dagger}C=\mathbb{I}_k$ and
$AA^{\dagger}+BB^{\dagger}=\mathbb{I}_k$. Hence
$\eta(U)=\|C\|_{\infty}^{2}=1-\sigma_{\min}(A)^{2}$ and
$\eta(U^{\dagger})=\|B\|_{\infty}^{2}=1-\sigma_{\min}(A^{\dagger})^{2}$. A square matrix
and its adjoint have the same singular values, so $\eta(U)=\eta(U^{\dagger})$, and
\hyperref[S-eq:dsquared]{Eq.~(\ref*{S-eq:dsquared})} reduces to \hyperref[S-eq:etaeqdelta]{Eq.~(\ref*{S-eq:etaeqdelta})}. If instead
$\operatorname{rank}P^{\perp}<\infty$, the same argument applies to the square block $D$
through $B^{\dagger}B+D^{\dagger}D=\mathbb{I}$ and $CC^{\dagger}+DD^{\dagger}=\mathbb{I}$. For a
rank-one record, \hyperref[S-lem:rankone]{Lemma~\ref*{S-lem:rankone}} gives $\delta^{2}=1-\bigl|\langle b|U_R|b\rangle\bigr|^{2}$, and by
\hyperref[S-lem:support]{Lemma~\ref*{S-lem:support}} every $\Pi_B$-certain state has the reduced state
$|b\rangle\!\langle b|$ on the register, so its leakage equals $\delta^{2}$. For the non-unitary case, let $\Pi_B=|1\rangle\!\langle1|$
undergo amplitude damping of strength $\gamma$, which moves population from
$|1\rangle$ to $|0\rangle$. The adjoint gives $\Lambda^{\dagger}(\Pi_B)=(1-\gamma)\Pi_B$, so
$\delta=\gamma$ and $L=\gamma$, which exceeds $\gamma^{2}$ for $\gamma\in(0,1)$.
\end{proof}

\begin{sremark}[Infinite rank on both sides]
\label{S-rem:shift}
The identity \hyperref[S-eq:etaeqdelta]{Eq.~(\ref*{S-eq:etaeqdelta})} can fail only if $\Pi_B$ and $\mathbb{I}-\Pi_B$ both
have infinite rank. For the bilateral shift $U|n\rangle=|n+1\rangle$ on $\ell^{2}(\mathbb{Z})$
and $\Pi_B=\sum_{n\geqslant0}|n\rangle\!\langle n|$, the shift maps the range of $\Pi_B$ into
itself, so $\eta(U)=0$, while $U^{\dagger}|0\rangle=|{-1}\rangle$ gives
$\eta(U^{\dagger})=\delta(U)^{2}=1$. The record is then preserved for every
$\Pi_B$-certain state although the defect is maximal, because the shift maps
the complementary value $n=-1$ into the range of $\Pi_B$.
\end{sremark}

For unitary channels, the bound tightens from $L\leqslant\delta$ to $L\leqslant\eta=\delta^{2}$, and
on finite-dimensional spaces \hyperref[S-crit:defect]{Criterion~\ref*{S-crit:defect}} coincides with the condition
$\eta=0$. The coherent measurements of the outside observers in the
Frauchiger--Renner protocol are unitary and act on rank-one records with
$\delta=\frac{1}{\sqrt{2}}$, so a second reading of these records has the leakage
$\delta^{2}=\frac{1}{2}$. The refused transfer crosses $F$'s own measurement, which is not
unitary and has $\delta=\eta=\frac{1}{2}$ (\hyperref[S-prop:frimports]{Proposition~\ref*{S-prop:frimports}}).

A unitary channel raises the question why the recipient cannot track the record
covariantly, replacing $\Pi_B$ by $U\Pi_BU^{\dagger}$. A coherent measurement
consists of a unitary $U$ on the record register followed by a
computational-basis readout, whose non-selective form is the dephasing
channel $\Zd(\sigma)=\sum_z|z\rangle\!\langle z|\sigma|z\rangle\!\langle z|$.

\begin{sproposition}[Dephased readout and relabelling]
\label{S-prop:dephasing}
For a record diagonal in the computational basis,
$L_{\Pi_B}(\rho_B;\Zd\circ U)=L_{\Pi_B}(\rho_B;U)$. For the qubit record
$\Pi_B=|1\rangle\!\langle1|$, the bit flip $U=X$ leaves the relabelled projector
$|0\rangle\!\langle0|$ certain after $\Zd\circ U$. The Hadamard gate leaves
$\Zd\bigl(H|1\rangle\!\langle1|H\bigr)=\frac{\mathbb{I}}{2}$, in which no projector other than $0$
and $\mathbb{I}$ has probability one.
\end{sproposition}

\begin{proof}
The channel $\Zd$ is self-adjoint and fixes diagonal operators, so
\begin{equation*}
\Tr\bigl[\Zd(U\rho_BU^{\dagger})\Pi_B\bigr]=\Tr\bigl[U\rho_BU^{\dagger}\Zd(\Pi_B)\bigr]=\Tr[U\rho_BU^{\dagger}\Pi_B].
\end{equation*}
For $\rho_B=|1\rangle\!\langle1|$, the channel gives $\Zd\bigl(X|1\rangle\!\langle1|X\bigr)=|0\rangle\!\langle0|$
and $\Zd\bigl(H|1\rangle\!\langle1|H\bigr)=\Zd\bigl(|{-}\rangle\!\langle{-}|\bigr)=\frac{\mathbb{I}}{2}$. The latter assigns
the probability $\frac{1}{2}\operatorname{rank}\Pi$ to a projector $\Pi$, which equals
one only for $\Pi=\mathbb{I}$.
\end{proof}

After a classical permutation, the relabelled proposition is certain and can
be imported. After the Hadamard rotation of a superobserver's coherent
measurement, the readout leaves the maximally mixed state, and no relabelled
proposition is certain. The leakage of the record therefore measures a loss
that relabelling cannot undo, and Supplementary Note~\ref{S-sn:tradeoff} quantifies it through the
information that the measuring observer gains.

Other approaches characterise inter-agent consistency by admissible global
circuit descriptions or conditioning rules. The quantum-circuit framework of
Vilasini and Woods represents choices of Heisenberg cuts by setting-labelled
channels \cite{Vilasini2026}. It blocks contradictions of the Frauchiger--Renner
type step by step, since predictions conditioned on distinct cut settings
cannot be combined as though they were independent of the setting. The present
criterion attaches quantitative measures to one specified record and one
specified channel, the leakage $L(\rho_B)$ and the worst-case quantities
$\eta_{\Pi_B}(\Lambda)$ and $\delta_{\Pi_B}(\Lambda)$. The leakage depends on the state, since one
channel can permit certainty transfer for one input state and forbid it for
another. Deciding the leakage up to a gap is $\mathrm{BQP}$-complete, deciding whether it
vanishes is $\mathrm{coNQP}$-complete, and certifying the worst-case quantities is
$\mathrm{QMA}$-complete (\hyperref[S-thm:complexity]{Theorem~\ref*{S-thm:complexity}}).
\hyperref[S-thm:tradeoff]{Theorem~\ref*{S-thm:tradeoff}} bounds the leakage by the complementary information that an
observer gains.

A Heisenberg cut that is not fixed in advance leaves the recipient with
several candidate channels, one for each admissible cut setting. The criterion
extends to the worst case over the candidates.

\begin{sproposition}[Cut-robust certainty transfer]
\label{S-prop:cutrobust}
Let $\{\Lambda^{(x)}\}_{x\in X}$ be a finite family of CPTP maps, each a candidate
description of the channel between the recording of $\Pi_B$ and the inference, and
let $\rho_B$ be $\Pi_B$-certain. Define the cut leakage
\begin{equation*}
L_{\mathrm{cut}}(\rho_B)\;=\;\max_{x\in X}L_{\Pi_B}\bigl(\rho_B;\Lambda^{(x)}\bigr).
\end{equation*}
\begin{enumerate}
\item[(i)] Every event $\Pi_E$ excluded by the record and every $x\in X$ satisfy $\Tr\bigl[\Lambda^{(x)}(\rho_B)\Pi_E\bigr]\leqslant L_{\mathrm{cut}}(\rho_B)$, with equality for $\Pi_E=\mathbb{I}-\Pi_B$ and any $x$ that attains the maximum.
\item[(ii)] The import admits no Dutch book against the Born prices of $\Lambda^{(x)}(\rho_B)$ for any $x\in X$ if and only if $L_{\mathrm{cut}}(\rho_B)=0$.
\end{enumerate}
\end{sproposition}

\begin{proof}
For each $x$, \hyperref[S-thm:sc]{Theorem~\ref*{S-thm:sc}}(ii) gives
$\Tr\bigl[\Lambda^{(x)}(\rho_B)\Pi_E\bigr]\leqslant L_{\Pi_B}\bigl(\rho_B;\Lambda^{(x)}\bigr)$ for every
excluded event, with equality for $\Pi_E=\mathbb{I}-\Pi_B$. Maximising over the
finite set $X$ gives (i). By \hyperref[S-thm:sc]{Theorem~\ref*{S-thm:sc}}(iii) and (iv), the import admits no
Dutch book against $\Lambda^{(x)}(\rho_B)$ if and only if
$L_{\Pi_B}\bigl(\rho_B;\Lambda^{(x)}\bigr)=0$. All these leakages vanish if and only if
their maximum vanishes, which gives (ii).
\end{proof}

The cut leakage is therefore the largest sure-loss rate that an agent incurs
by importing the record while ignoring which cut applies, and the bound is
attained. Each term is one expectation value of $\Pi_B$, so a laboratory with
access to the realised channel measures the relevant term without fixing a cut
by convention. For a computational-basis record, the dephased readout returns
the same value (\hyperref[S-prop:dephasing]{Proposition~\ref*{S-prop:dephasing}}). The proposition assigns the dependence on the cut a measurable cost.

\subsection{Selective instruments and branch-conditioned leakage}
\label{S-sn:criterion:selective}

The criterion compares the certainty of $B$ with the state of the recipient
after the channel. A recipient who conditions on the outcome of an intermediate
measurement holds a branch state, and the leakage must then be evaluated in
that state.

\begin{sproposition}[Selective branches]
\label{S-prop:selective}
Let $\{\mathcal{I}_y\}_y$ be a quantum instrument with non-selective channel
$\Lambda=\sum_y\mathcal{I}_y$, and let $\rho_B$ be $\Pi_B$-certain. For every outcome $y$
with record-conditioned probability $p_y=p_y(\rho_B)\coloneqq\Tr\bigl[\mathcal{I}_y(\rho_B)\bigr]>0$, define the conditional state
$\rho_{A\mid y}\coloneqq\frac{\mathcal{I}_y(\rho_B)}{p_y}$ of the recipient and the
\emph{selective branch leakage}
\begin{equation}
L_{\Pi_B}(\rho_B;\mathcal{I}_y)\;\coloneqq\;1-\Tr\bigl[\rho_{A\mid y}\,\Pi_B\bigr]\;\in\;[0,1].
\label{S-eq:lsel}
\end{equation}
Then
\begin{equation}
L_{\Pi_B}(\rho_B;\Lambda)\;=\;\sum_{y:\,p_y>0}p_y\,L_{\Pi_B}(\rho_B;\mathcal{I}_y).
\label{S-eq:lseldecomp}
\end{equation}
Hence $L_{\Pi_B}(\rho_B;\Lambda)=0$ if and only if $L_{\Pi_B}(\rho_B;\mathcal{I}_y)=0$
for every branch $y$ of positive probability. A vanishing non-selective
leakage therefore certifies every selective branch, while selective
admissibility in a single branch $y$ requires $L_{\Pi_B}(\rho_B;\mathcal{I}_y)=0$.
\end{sproposition}

\begin{proof}
Each $\mathcal{I}_y$ is completely positive, so $\rho_{A\mid y}$ is a state and the
leakage \hyperref[S-eq:lsel]{Eq.~(\ref*{S-eq:lsel})} lies in $[0,1]$. Because $\Lambda$ preserves the trace,
$\sum_yp_y=\Tr\bigl[\Lambda(\rho_B)\bigr]=1$, and a branch with $p_y=0$ has
$\mathcal{I}_y(\rho_B)=0$, since $\mathcal{I}_y(\rho_B)$ is positive with zero trace. Hence
\begin{equation*}
L_{\Pi_B}(\rho_B;\Lambda)\;=\;\sum_{y:\,p_y>0}\Bigl(p_y-\Tr\bigl[\mathcal{I}_y(\rho_B)\,\Pi_B\bigr]\Bigr)\;=\;\sum_{y:\,p_y>0}p_y\Bigl(1-\Tr\bigl[\rho_{A\mid y}\,\Pi_B\bigr]\Bigr),
\end{equation*}
which is \hyperref[S-eq:lseldecomp]{Eq.~(\ref*{S-eq:lseldecomp})}. The terms are non-negative, so the sum vanishes
if and only if every term does.
\end{proof}

The decomposition applies to every step of a chain in which an agent reasons
from its own outcome. Supplementary Note~\ref{S-sn:budget:branch} evaluates it on the L\"uders
states of the Frauchiger--Renner protocol.

\subsection{Soundness, completeness and the sure loss on excluded events}
\label{S-sn:criterion:sc}

\begin{stheorem}[Theorem~\ref{thm:soundcomplete} of the main text]
\label{S-thm:sc}
Let $\Pi_B$ be a record, $\rho_B$ a state with $\Tr[\rho_B\Pi_B]=1$, and $\Lambda$ a
channel.
\begin{enumerate}
\item[(i)] An excluded event $\Pi_E$ receives the imported price $0$ and the Born price $p_E=\Tr\bigl[\Lambda(\rho_B)\Pi_E\bigr]$. If $p_E>0$, the two prices admit a sure loss with net return $-S(p_E-\varepsilon_1-\varepsilon_2)$.
\item[(ii)] The largest sure-loss rate over excluded events is $L(\rho_B)$, attained by $\Pi_E=\mathbb{I}-\Pi_B$.
\item[(iii)] The import admits no sure loss over excluded events if and only if $L(\rho_B)=0$. It admits none for any state that makes the record certain if and only if $\eta=0$.
\item[(iv)] On $\Pi_B$ itself, the imported price $1$ and the Born price $1-L(\rho_B)$ admit a sure loss with net return $-S\bigl({L(\rho_B)-\varepsilon_{1}-\varepsilon_{2}}\bigr)$ whenever $L(\rho_B)>0$, by buying at $S(1-\varepsilon_{2})$ and selling at $S\bigl({1-L(\rho_B)+\varepsilon_{1}}\bigr)$. If $\Tr[\rho_B\Pi_B]=1-\varepsilon_B$ and $\Pi_B\leqslant\Pi$, then $\Tr\bigl[\Lambda(\rho_B)\Pi\bigr]\geqslant\qlow=1-D(\rho_B)$, and accepting purchases only at prices $p\leqslant\qlow$ admits no sure loss against $A$'s Born assignment.
\end{enumerate}
\end{stheorem}

\begin{proof}
(i) As in \hyperref[S-prop:book]{Proposition~\ref*{S-prop:book}}, selling at $S\varepsilon_1$ and buying at
$S(p_E-\varepsilon_2)$ produce identical payouts and a negative net return.
(ii) The condition $\Pi_E\Pi_B=0$ gives $\Pi_E\leqslant\mathbb{I}-\Pi_B$, and positivity of
$\Lambda(\rho_B)$ gives $p_E\leqslant\Tr\bigl[{\Lambda(\rho_B)(\mathbb{I}-\Pi_B)}\bigr]=L(\rho_B)$, with
equality for $\Pi_E=\mathbb{I}-\Pi_B$. (iii) If $L(\rho_B)>0$, part (ii) supplies an
event with a sure loss. If $L(\rho_B)=0$, every excluded event has $p_E=0$, the
imported prices coincide with the expectation values of the single state
$\Lambda(\rho_B)$, and \hyperref[S-thm:coherence]{Theorem~\ref*{S-thm:coherence}} excludes a Dutch book. The statement
about all $\Pi_B$-certain states follows from \hyperref[S-prop:eta]{Proposition~\ref*{S-prop:eta}}. (iv) The two-price
transaction on $\Pi_B$ cancels the indicator as in (i). In the case of partial
certainty, \hyperref[S-prop:deficit]{Proposition~\ref*{S-prop:deficit}} gives $\Tr\bigl[\Lambda(\rho_B)\Pi\bigr]\geqslant1-D(\rho_B)=\qlow$.
Every purchase at a price $p\leqslant\qlow$ then has a non-negative expected return
under the single state $\Lambda(\rho_B)$, and \hyperref[S-thm:coherence]{Theorem~\ref*{S-thm:coherence}} makes it
coherent with all Born-priced transactions.
\end{proof}

\hyperref[S-thm:sc]{Theorem~\ref*{S-thm:sc}} identifies the worst-case loss over the whole family of events
excluded by the record. No excluded event yields a larger sure-loss rate than
the complementary event $\mathbb{I}-\Pi_B$, and this rate is attained. The leakage
is therefore both a measure of record failure and the optimal certificate of
the inconsistency caused by a certainty transfer.

If agent $A$ replaces the Born price $p_E$ by the imported price $0$ instead of
trading at both prices, \hyperref[S-prop:score]{Proposition~\ref*{S-prop:score}} still penalises the import whenever
$p_E>0$. Against the statistics of $\rho_A$, the report $q=0$ incurs an excess
quadratic penalty $p_{E}^{2}\leqslant L(\rho_B)^{2}$ per round. It also incurs a
logarithmic penalty that is infinite in expectation and is realised at the
first occurrence of $\Pi_E$, after $\frac{1}{p_E}\geqslant\frac{1}{L(\rho_B)}$ rounds on
average.

\begin{stheorem}[Equation~\eqref{eq:dutchbound} of the main text]
\label{S-thm:db}
For a record $\Pi_B$, a $\Pi_B$-certain state $\rho_B$ and an excluded event $\Pi_E$, the
post-channel probability $p_E=\Tr\bigl[\Lambda(\rho_B)\Pi_E\bigr]$ obeys
\begin{align}
p_E\;&\leqslant\;L(\rho_B)\;\leqslant\;\eta\;\leqslant\;\delta,
\label{S-eq:dbleak}\\
p_E\;&\leqslant\;\bigl\|\Pi_B\,\Lambda^{\dagger}(\Pi_E)\,\Pi_B\bigr\|_{\infty}
\;\leqslant\;\min\Bigl\{\eta,\;\bigl\|\Lambda^{\dagger}(\Pi_E)-\Pi_E\bigr\|_{\infty}\Bigr\}.
\label{S-eq:dbgeneral}
\end{align}
For unitary channels, $p_E\leqslant L(\rho_B)\leqslant\eta\leqslant\delta^{2}$, with $\eta=\delta^{2}$ whenever $\dim\mathcal{H}<\infty$.
\end{stheorem}

\begin{proof}
The first line combines \hyperref[S-thm:sc]{Theorem~\ref*{S-thm:sc}}(ii) with \hyperref[S-prop:eta]{Proposition~\ref*{S-prop:eta}}, and
\hyperref[S-prop:unitary]{Proposition~\ref*{S-prop:unitary}} gives the unitary case. For the second line,
\hyperref[S-lem:support]{Lemma~\ref*{S-lem:support}} gives $\rho_B=\Pi_B\rho_B\Pi_B$, so cyclicity yields
$p_E=\Tr\bigl[\rho_B\Pi_B\Lambda^{\dagger}(\Pi_E)\Pi_B\bigr]$, and the H\"older inequality with
$\|\rho_B\|_{1}=1$ gives the first bound. The adjoint is positive and
$\Pi_E\leqslant\mathbb{I}-\Pi_B$, so
$\Pi_B\Lambda^{\dagger}(\Pi_E)\Pi_B\leqslant\Pi_B\Lambda^{\dagger}(\mathbb{I}-\Pi_B)\Pi_B=\Pi_B\bigl({\mathbb{I}-\Lambda^{\dagger}(\Pi_B)}\bigr)\Pi_B$,
whose norm is $\eta$. Since $\Pi_B\Pi_E\Pi_B=0$, the same operator equals
$\Pi_B\bigl({\Lambda^{\dagger}(\Pi_E)-\Pi_E}\bigr)\Pi_B$, and compression by a projector does not
increase the operator norm \cite{Bhatia1997}.
\end{proof}

An agent need not hold both prices at the same time. If the import is announced
as a policy, the loss follows from trades made in succession.

\begin{sproposition}[Theorem~\ref{thm:soundcomplete} of the main text, policies]
\label{S-prop:policy}
Before a run, let agent $A$ hold the Born prices of a state $\sigma$ and announce a
policy. Whenever the outcome $y$ of an instrument $\{\mathcal{I}_y\}$ occurs, $A$ adopts the
price one for $\Pi_B$ and zero for every excluded event. Let
$p_y=\Tr\bigl[\mathcal{I}_y(\sigma)\bigr]>0$, $\rho_{A\mid y}=\frac{\mathcal{I}_y(\sigma)}{p_y}$ and
$\ell_y=1-\Tr[\rho_{A\mid y}\Pi_B]$.
\begin{enumerate}
\item[(i)] If $\ell_y>0$, then for every stake $S>0$ and margins $\varepsilon_1,\varepsilon_2>0$ with $\varepsilon_1+\varepsilon_2<p_y\ell_y$, two transactions, each acceptable at the prices that $A$ holds when it is made, return at most $-S(p_y\ell_y-\varepsilon_1-\varepsilon_2)<0$ for every outcome.
\item[(ii)] If $\ell_y=0$, no finite set of acceptable transactions has a negative total return for every outcome.
\item[(iii)] If the policy applies after every outcome, its loss rates sum to $\sum_yp_y\ell_y=1-\Tr\bigl[\sum_y\mathcal{I}_y(\sigma)\,\Pi_B\bigr]$, the non-selective leakage when $\sigma$ is $\Pi_B$-certain.
\end{enumerate}
\end{sproposition}

\begin{proof}
(i) The event ``$y$, and then not $\Pi_B$'' has the Born price
$\Tr\bigl[\mathcal{I}_y(\sigma)(\mathbb{I}-\Pi_B)\bigr]=p_y\ell_y$. Before the run, $A$ buys a ticket on it
for $S(p_y\ell_y-\varepsilon_2)$. If $y$ occurs, the policy prices ``not $\Pi_B$'' at zero, so
$A$ sells a ticket on this event for $S\varepsilon_1$. Both tickets now pay on the same
event, their payouts cancel, and the return is $-S(p_y\ell_y-\varepsilon_1-\varepsilon_2)$. If $y$ does
not occur, the first ticket is worthless, no further ticket is traded, and the return is $-S(p_y\ell_y-\varepsilon_2)$. (ii) If $\ell_y=0$, then $\Pi_B\in\Fcert(\rho_{A\mid y})$, so the
prices adopted after $y$ are the Born prices of $\rho_{A\mid y}$. Let $\{E_e\}$ be the
measurement that settles the bets. All prices before the run are expectation
values under $P(y,e)=\Tr\bigl[\mathcal{I}_y(\sigma)E_e\bigr]$, and all prices after $y$ are
conditional expectation values under $P(e\,|\,y)$. Every acceptable transaction
therefore has a non-negative expected return, before the run or given $y$, and
so has their sum. A negative return for every outcome is impossible. (iii)
Summing $p_y\ell_y=\Tr\bigl[\mathcal{I}_y(\sigma)(\mathbb{I}-\Pi_B)\bigr]$ over $y$ gives the claim.
\end{proof}

Part (i) is the Dutch book over time of Lewis, published by Teller
\cite{Teller1973}, and Fuchs and Schack discuss its meaning for quantum states
\cite{FuchsSchack2012}. It applies because the policy is announced, so $A$ knows
the later price before the run. For $\sigma=\Bigl|\psi\bigl(\frac{1}{3}\bigr)\Bigr\rangle\!\Bigl\langle\psi\bigl(\frac{1}{3}\bigr)\Bigr|$,
the trigger $\bar w=\ok$ and the statement $w=\fail$, $p_y=\frac{1}{6}$ and
$\ell_y=\frac{1}{2}$, so the policy of the chain loses at the rate $\frac{1}{12}$ of
\hyperref[S-prop:book]{Proposition~\ref*{S-prop:book}}.

Because $L(\rho_B)\leqslant\eta\leqslant\delta$, \hyperref[S-crit:defect]{Criterion~\ref*{S-crit:defect}} and the condition
$\eta=0$ are sound. Used as necessary conditions, they would refuse channels that
are safe for the state at hand, as the qutrit channel of \hyperref[S-prop:incomplete]{Proposition~\ref*{S-prop:incomplete}}
shows.

\section{Information--leakage tradeoff for complementary readouts}
\label{S-sn:tradeoff}

Leakage alone does not separate a coherent measurement from a classical relabelling: a bit
flip has $L=1$ and yet extracts no information about superpositions of the record basis. The
separating quantity is the information that an observer gains about a complementary basis,
and the leakage of the interaction bounds it tightly.

Let the values $b=1,\dots,d$ of a record correspond to orthogonal projectors
$\Pi_1,\dots,\Pi_d$ on a memory $R$ of any dimension, let $|b\rangle$ be a unit vector in the
range of $\Pi_b$, and write $\Pi_\perp=\mathbb{I}-\sum_b\Pi_b$. An observer couples $R$ to a probe
$E$ of any dimension through an isometry
$V:\mathcal{H}_R\to\mathcal{H}_R\otimes\mathcal{H}_E$, which induces the memory
channel $\Lambda(\rho)=\Tr_E[V\rho V^{\dagger}]$ and the probe channel
$\Lambda_E(\rho)=\Tr_R[V\rho V^{\dagger}]$. The leakages of the record values and their mean are
\begin{equation}
L_b=1-\Tr\Bigl[\Lambda\bigl(|b\rangle\!\langle b|\bigr)\Pi_b\Bigr],\qquad
\bar L=\frac{1}{d}\sum_{b=1}^{d}L_b .
\label{S-eq:tradeoffdefs}
\end{equation}
For a rank-one record, $L_b=\eta_{\Pi_b}(\Lambda)$, because $|b\rangle\!\langle b|$ is the only
state that makes $\Pi_b$ certain. Let $\{|x_k\rangle\}$ be another orthonormal basis of the span
of the $|b\rangle$, and let
\begin{equation}
c=\max_{b,k}\bigl|\langle b|x_k\rangle\bigr|^{2},\qquad
p_{\mathrm g}=\max_{\{M_k\}}\frac{1}{d}\sum_{k=1}^{d}\Tr\Bigl[\Lambda_E\bigl(|x_k\rangle\!\langle x_k|\bigr)M_k\Bigr]
\label{S-eq:guessdefs}
\end{equation}
denote the overlap of the two bases and the optimal probability of guessing a
uniformly random $k$ from the probe. For $d=2$ and a qubit memory with $|b\rangle\in\{|0\rangle,|1\rangle\}$
and $|x_k\rangle\in\{|{+}\rangle,|{-}\rangle\}$, $\Vis=2p_{\mathrm g}-1$ is the bias with which a
measurement on $E$ distinguishes the complementary states \cite{Watrous2018}. The joint
probabilities $P(b,y)=\frac{1}{d}\Tr\bigl[\Lambda(|b\rangle\!\langle b|)\Pi_y\bigr]$ with
$y\in\{1,\dots,d,\perp\}$ describe a later reading of the memory, and
$\sum_bP(b,b)=1-\bar L$.

\begin{stheorem}[Theorem~\ref{thm:tradeoff} of the main text]
\label{S-thm:tradeoff}
Let $V:\mathcal{H}_R\to\mathcal{H}_R\otimes\mathcal{H}_E$ be an isometry.
\begin{enumerate}
\item[(i)] For every $d$,
\begin{equation}
\frac{p_{\mathrm g}}{c}\;\leqslant\;\sum_{y}\Bigl(\sum_{b}\sqrt{P(b,y)}\Bigr)^{2}\;\leqslant\;\Bigl(\sqrt{1-\bar L}+\sqrt{(d-1)\bar L}\,\Bigr)^{2},
\label{S-eq:tradeoffd}
\end{equation}
where the second inequality holds if $\Pi_\perp=0$ or $\bar L\leqslant1-\frac{1}{d}$.
\item[(ii)] For a qubit memory and the states $|{\pm}\rangle$,
\begin{equation}
\Vis\;\leqslant\;\sqrt{(1-L_0)L_1}+\sqrt{L_0(1-L_1)}\;\leqslant\;2\sqrt{\bar L(1-\bar L)},
\qquad\text{equivalently}\qquad
\Vis^{2}+(1-2\bar L)^{2}\leqslant1 .
\label{S-eq:tradeoff}
\end{equation}
The mean leakage therefore lies in the closed interval
$\Bigl[{\frac{1}{2}\bigl(1-\sqrt{1-\Vis^{2}}\bigr),\,\frac{1}{2}\bigl(1+\sqrt{1-\Vis^{2}}\bigr)}\Bigr]$, and
$\max\{L_0,L_1\}\geqslant\bar L\geqslant\frac{1}{2}\bigl({1-\sqrt{1-\Vis^{2}}}\bigr)$.
\item[(iii)] Let $R$ have dimension $d$ and let the bases be mutually unbiased, $c=\frac{1}{d}$. The readouts $V|x_k\rangle=|x_k\rangle|e_k\rangle$ with $\langle e_j|e_k\rangle=s\in[0,1]$ for $j\neq k$ attain equality throughout \hyperref[S-eq:tradeoffd]{Eq.~(\ref*{S-eq:tradeoffd})}, with $L_b=\bar L=\frac{(d-1)(1-s)}{d}$ for every $b$. For $d=2$ and $s=\cos2\gamma$, they are the weak complementary readouts
\begin{equation}
V_\gamma|{\pm}\rangle_R=|{\pm}\rangle_R\bigl(\cos\gamma\,|0\rangle_E\pm\sin\gamma\,|1\rangle_E\bigr),
\qquad\gamma\in\left[0,\frac{\pi}{4}\right],
\label{S-eq:vgamma}
\end{equation}
with $L_0=L_1=\bar L=\sin^{2}\gamma$ and $\Vis=\sin2\gamma=2\sqrt{\bar L(1-\bar L)}$.
\end{enumerate}
\end{stheorem}

\begin{proof}
(i) Let $\{M_k\}$ be an optimal measurement and $|v_{b,y}\rangle=(\Pi_y\otimes\mathbb{I})V|b\rangle$, so
that $\|v_{b,y}\|^{2}=d\,P(b,y)$. The projectors $\Pi_y$ sum to the identity, and
$|x_k\rangle=\sum_b\langle b|x_k\rangle|b\rangle$ with $\bigl|\langle b|x_k\rangle\bigr|\leqslant\sqrt c$, so the triangle
inequality gives
\begin{equation*}
p_{\mathrm g}=\frac{1}{d}\sum_{y,k}\Bigl\|\sum_b\langle b|x_k\rangle\bigl(\mathbb{I}\otimes\sqrt{M_k}\bigr)|v_{b,y}\rangle\Bigr\|^{2}
\leqslant\frac{c}{d}\sum_y\sum_k\Bigl(\sum_b\bigl\|\bigl(\mathbb{I}\otimes\sqrt{M_k}\bigr)|v_{b,y}\rangle\bigr\|\Bigr)^{2}
\leqslant\frac{c}{d}\sum_y\Bigl(\sum_b\|v_{b,y}\|\Bigr)^{2}.
\end{equation*}
The last step is Minkowski's inequality for the sum over $k$, with
$\sum_k\bigl\|\bigl(\mathbb{I}\otimes\sqrt{M_k}\bigr)|v_{b,y}\rangle\bigr\|^{2}=\|v_{b,y}\|^{2}$. The first
inequality follows. For the second, let $f(u)=\bigl(\sqrt u+\sqrt{(d-1)(1-u)}\bigr)^{2}$. It is the sum of an
affine function and a multiple of $\sqrt{u(1-u)}$, hence concave on $[0,1]$, and it
decreases on $\bigl[\frac{1}{d},1\bigr]$ from $f\bigl(\frac{1}{d}\bigr)=d$. Let $P(y)=\sum_bP(b,y)$. The Cauchy--Schwarz
inequality bounds the term $y\leqslant d$ by $P(y)f\bigl(\frac{P(y,y)}{P(y)}\bigr)$ and the term $y=\perp$
by $d\,P(\perp)=P(\perp)f\bigl(\frac{1}{d}\bigr)$. By concavity, the sum is at most
$f\bigl(1-\bar L+\frac{P(\perp)}{d}\bigr)$. If $\Pi_\perp=0$, this is $f(1-\bar L)$. Otherwise
$1-\bar L\geqslant\frac{1}{d}$, and $f$ decreases, so it is at most $f(1-\bar L)$.

(ii) A qubit memory has $\Pi_\perp=0$, and $c=\frac{1}{2}$. The four probabilities are
$P(0,0)=\frac{1-L_0}{2}$, $P(0,1)=\frac{L_0}{2}$, $P(1,0)=\frac{L_1}{2}$ and
$P(1,1)=\frac{1-L_1}{2}$, so the first inequality of \hyperref[S-eq:tradeoffd]{Eq.~(\ref*{S-eq:tradeoffd})} reads
$1+\Vis\leqslant1+\sqrt{(1-L_0)L_1}+\sqrt{L_0(1-L_1)}$. Squaring and using
$2\sqrt{L_0(1-L_0)L_1(1-L_1)}\leqslant L_0(1-L_0)+L_1(1-L_1)$ gives
\begin{equation*}
\Bigl[\sqrt{(1-L_0)L_1}+\sqrt{L_0(1-L_1)}\Bigr]^{2}\leqslant2(L_0+L_1)-(L_0+L_1)^{2}=4\bar L(1-\bar L),
\end{equation*}
which is the second inequality. Since $4\bar L(1-\bar L)=1-(1-2\bar L)^{2}$, the
bound is equivalent to $\Vis^{2}+(1-2\bar L)^{2}\leqslant1$, and solving for $\bar L$
gives the interval.

(iii) Tracing out the probe gives
$\Lambda(|b\rangle\!\langle b|)=s|b\rangle\!\langle b|+(1-s)\sum_k\bigl|\langle x_k|b\rangle\bigr|^{2}|x_k\rangle\!\langle x_k|=s|b\rangle\!\langle b|+(1-s)\frac{\mathbb{I}}{d}$,
which yields $L_b$, so that $d(1-\bar L)=1+(d-1)s$. The Gram matrix
$G=(1-s)\mathbb{I}+sJ$ of the probe states, where all entries of $J$ equal one, has a square root whose diagonal
entries are $g=\frac{1}{d}\bigl(\sqrt{1+(d-1)s}+(d-1)\sqrt{1-s}\bigr)$. An orthonormal basis $\{|m_k\rangle\}$ of the
probe with $\langle m_j|e_k\rangle=\bigl(\sqrt G\bigr)_{jk}$ exists and guesses $k$ with probability $g^{2}$,
which equals the right-hand side of \hyperref[S-eq:tradeoffd]{Eq.~(\ref*{S-eq:tradeoffd})} multiplied by $c=\frac{1}{d}$.
For $V_\gamma$, the probe states $\cos\gamma\,|0\rangle\pm\sin\gamma\,|1\rangle$ have the overlap
$\cos2\gamma$, so $\bar L=\frac{1-\cos2\gamma}{2}=\sin^{2}\gamma$, and their bias is
$\sqrt{1-\cos^{2}2\gamma}=\sin2\gamma=2\sin\gamma\cos\gamma$.
\end{proof}

\begin{scorollary}[Perfect complementary readout]
\label{S-cor:tradeoff}
If the bases are mutually unbiased and the probe identifies $k$ perfectly,
$p_{\mathrm g}=1$, then $\bar L\geqslant1-\frac{1}{d}$, with equality if $\Pi_\perp=0$. For a qubit
memory and $\Vis=1$, this gives $L_0+L_1=1$, so the mean leakage is $\bar L=\frac{1}{2}$, and at least
one record value leaks with probability $\max\{L_0,L_1\}\geqslant\frac{1}{2}$.
\end{scorollary}

\begin{proof}
With $c=\frac{1}{d}$, \hyperref[S-eq:tradeoffd]{Eq.~(\ref*{S-eq:tradeoffd})} gives $d\leqslant f(1-\bar L)$ if $\Pi_\perp=0$ or
$\bar L\leqslant1-\frac{1}{d}$. The maximum $d$ of $f$ is attained only at $1-\bar L=\frac{1}{d}$.
\end{proof}

The condition on $\bar L$ in part (i) cannot be dropped for a memory with further
levels. If the observer moves the state of the memory into the probe and resets
the memory to a ready state orthogonal to every $\Pi_b$, then $\bar L=1$ and
$p_{\mathrm g}=1$. For $d=2$ and $c=\frac{1}{2}$, this gives $\Vis^{2}+(1-2\bar L)^{2}=2$.
The individual leakages are not fixed by $\Vis=1$. The isometry
$V|b\rangle=|0\rangle_R|b\rangle_E$, which swaps the memory into the probe and resets
it, has $\Vis=1$ with $L_0=0$ and $L_1=1$. The Hadamard readout of the
Frauchiger--Renner protocol has $\Vis=1$ with $L_0=L_1=\frac{1}{2}$, the endpoint
$\gamma=\frac{\pi}{4}$ of \hyperref[S-eq:vgamma]{Eq.~(\ref*{S-eq:vgamma})}, at which the probe records the value
of the complementary basis. At the other endpoint, $\gamma=0$, the channel is a
quantum non-demolition channel with $\bar L=\Vis=0$. A classical bit flip lies at
$(\bar L,\Vis)=(1,0)$, and a controlled-NOT gate that copies the record into
the probe lies at $(0,0)$.

The family \hyperref[S-eq:vgamma]{Eq.~(\ref*{S-eq:vgamma})} is generated by the unitary
$U_\gamma=\exp(-i\gamma X_R\otimes Y_E)$ acting on $|0\rangle_E$. As a unitary channel on
$R\otimes E$ with the record $\Pi_b\otimes\mathbb{I}_E$, it has the defect
$\delta(U_\gamma)=\sin\gamma$. Every state that makes the record certain has
leakage $\sin^{2}\gamma=\delta(U_\gamma)^{2}$, in agreement with
\hyperref[S-prop:unitary]{Proposition~\ref*{S-prop:unitary}}. The memory channel alone is the bit-flip channel
$\rho\mapsto\cos^{2}\gamma\,\rho+\sin^{2}\gamma\,X\rho X$, whose defect is
$\sin^{2}\gamma$.

The first inequality of \hyperref[S-eq:tradeoffd]{Eq.~(\ref*{S-eq:tradeoffd})} is the entropic uncertainty
relation $H_{\min}(X|E)+H_{\max}(Z|Y)\geqslant\log\frac{1}{c}$ of Tomamichel and Renner
\cite{TomamichelRenner2011}, with $p_{\mathrm g}=2^{-H_{\min}(X|E)}$ and
$2^{H_{\max}(Z|Y)}=\sum_y\bigl(\sum_b\sqrt{P(b,y)}\bigr)^{2}$ for the record value $Z$ and its
later reading $Y$. The proof above is elementary. Coles, Kaniewski and Wehner
derive wave--particle duality relations from the same source \cite{Coles2014}. For $d=2$,
\hyperref[S-eq:tradeoff]{Eq.~(\ref*{S-eq:tradeoff})} has the form of the duality relation between
which-way distinguishability and fringe visibility \cite{Englert1996}, and it
belongs to the family of quantum information--disturbance relations
\cite{FuchsPeres1996}. It pairs the leakages $(L_0,L_1)$ of a binary record that
exists before the channel, including the asymmetric bound
$\Vis\leqslant\sqrt{(1-L_0)L_1}+\sqrt{L_0(1-L_1)}$, with the optimal distinguishability
$\Vis$ of the complementary value by the probe. The record contrast $1-2\bar L$ plays the role of the fringe visibility and
measures how well the memory still reveals the record after the channel. The
observer's bias $\Vis$ for the complementary basis plays the role of the
which-way distinguishability. The relation bounds the leakage, and hence the sure-loss rate of
\hyperref[S-thm:sc]{Theorem~\ref*{S-thm:sc}}, from below by an information gain that a classical relabelling
cannot produce. Supplementary Note~\ref{S-sn:emulation} realises $U_\gamma$ with gate-level noise,
and every emulated point lies in the region allowed by \hyperref[S-eq:tradeoff]{Eq.~(\ref*{S-eq:tradeoff})}
(Figure~\ref{fig:tradeoff} of the main text).

\section{Absoluteness of observed events and Local Friendliness}
\label{S-sn:aoe}

Two questions connect the criterion with Local Friendliness. The defect decides which
recorded propositions remain absolute under a given channel. Whether the correlations of the
agents admit a joint distribution that satisfies local agency and absoluteness is tested on
two facets of the three-setting Local Friendliness polytope, a genuine facet that the Bell
polytope lacks and the Collins--Gisin facet $I_{3322}$ that both polytopes share.

\subsection{Absoluteness and the defect}
\label{S-sn:aoe:theorem}

Bong et al.\ introduced the absoluteness of observed events
\cite{Bong2020}, the assumption that every observed outcome is a single fact
independent of the agent. Operationally, the outcomes of all agents, friends
included, must then share a joint probability distribution whose marginals
reproduce the observed statistics. Two projective measurements admit such a
distribution for every state if and only if they are jointly measurable, which
requires their projectors to commute \cite{Heinosaari2016}.

\begin{stheorem}[Record preservation and absoluteness]
\label{S-thm:aoe}
Let $\Lambda(\rho)=U\rho\,U^{\dagger}$ be a unitary channel and $\Pi_B$ a record. The
condition $\delta=0$ is equivalent to the requirement that a projective
measurement of the record after the channel return the recorded value with
certainty for every state. Either condition implies that the record and its post-channel reading are
jointly measurable, so that absoluteness holds for that pair. The converse
does not hold.
\end{stheorem}

\begin{proof}
If $\delta=0$, then $U^{\dagger}\Pi_BU=\Pi_B$, and every state with $\Tr[\rho\,\Pi_B]=1$
gives $\Tr[U\rho\,U^{\dagger}\Pi_B]=\Tr[\rho\,\Pi_B]=1$, and likewise for the complement
$\mathbb{I}-\Pi_B$. Conversely, let $X=U^{\dagger}\Pi_BU$, so that $0\leqslant X\leqslant\mathbb{I}$. If
$\langle v|X|v\rangle=1$ for every unit vector $v$ in the range of $\Pi_B$, positivity
of $\mathbb{I}-X$ gives $Xv=v$. If $\langle w|X|w\rangle=0$ for every unit vector $w$ in the
range of $\mathbb{I}-\Pi_B$, positivity of $X$ gives $Xw=0$. Hence $X=\Pi_B$ and
$\delta=0$. In the Heisenberg picture, the post-channel reading is then $\Pi_B$
itself, which commutes with $\Pi_B$. The converse fails for a channel $U$ that
exchanges the ranges of $\Pi_B$ and $\mathbb{I}-\Pi_B$, since the reading
$U^{\dagger}\Pi_BU=\mathbb{I}-\Pi_B$ commutes with $\Pi_B$ while $\delta=1$.
\end{proof}

By \hyperref[S-thm:aoe]{Theorem~\ref*{S-thm:aoe}}, a record that fails absoluteness for some state has a
non-zero defect and lies outside $\Fix(\Lambda^{\dagger})$. \hyperref[S-sn:crit]{Criterion~\ref*{S-sn:crit}} imposes a
stronger condition than pairwise absoluteness, since it demands that the
recorded value be the value found. It is also state-dependent, and it licenses
an import whenever the leakage of the given state vanishes, which is possible
outside the fixed-point set (\hyperref[S-prop:incomplete]{Proposition~\ref*{S-prop:incomplete}}). Outside that set,
absoluteness must be abandoned while local agency is retained, a combination
that the Local Friendliness theorem accommodates.

The role of communication channels in the emergence of effectively classical
records has also been studied. Baumann showed that the information revealed
through a classical channel interpolates between paradoxical and effectively
collapsed regimes, including extended scenarios \cite{Baumann2023ClassicalInfo}.
The present analysis draws a different distinction. It tests whether a
specified projector, the friend's record, is preserved by the intervening
quantum channel. The defect characterises the preservation of the recorded
observable, while the leakage quantifies the failure of the particular
recorded value.

\subsection{The marginal problem and Bell-type inequalities}
\label{S-sn:aoe:bell}

The defects might be expected to generate a new inequality that separates
quantum theory from frameworks with absolute outcomes. \hyperref[S-thm:budget]{Theorem~\ref*{S-thm:budget}} is, by contrast, internal to
quantum theory and satisfied by every quantum state. The separating power of
the protocol rests on whether the four statements of the argument admit one
joint distribution. Their four compatible pairings are the correlations
$E_{ZZ}$, $E_{ZX}$, $E_{XZ}$ and $E_{XX}$ between computational-basis and
rotated-basis measurements on the two registers. By Fine's theorem, a joint
distribution that reproduces these pairwise statistics exists if and only if
every Clauser--Horne--Shimony--Holt inequality holds \cite{Fine1982,Clauser1969}.

\begin{sproposition}[Two-setting correlation of the state family]
\label{S-prop:chsh}
For the state \hyperref[S-eq:psi]{Eq.~(\ref*{S-eq:psi})}, the correlators $E_{PQ}=\bigl\langle{\psi(a)\big|P\otimes Q\big|\psi(a)}\bigr\rangle$
are $E_{ZZ}=a$, $E_{ZX}=-(1-a)$ and $E_{XZ}=E_{XX}=2\alpha\beta$. The
Clauser--Horne--Shimony--Holt combination is
\begin{equation}
S(a)=E_{ZZ}-E_{ZX}+E_{XZ}+E_{XX}=1+4\alpha\beta=1+2\sqrt{2a(1-a)},
\end{equation}
which equals $\frac{7}{3}$ at $a=\frac{1}{3}$ and exceeds the classical bound $2$
whenever $a(1-a)>\frac{1}{8}$.
\end{sproposition}
\begin{proof}
In the computational basis, \hyperref[S-eq:psi]{Eq.~(\ref*{S-eq:psi})} gives the weights $\alpha^{2}$,
$\beta^{2}$ and $\beta^{2}$ to $|00\rangle$, $|10\rangle$ and $|11\rangle$, with parities
$+1$, $-1$ and $+1$, so $E_{ZZ}=\alpha^{2}=a$. In the heads branch, the spin is $|0\rangle$ with $\langle X\rangle=0$. In the tails
branch, of weight $2\beta^{2}$ and $Z=-1$ on $q_0$, the spin is $|{\rightarrow}\rangle$ with $\langle X\rangle=+1$, so
$E_{ZX}=-2\beta^{2}=-(1-a)$. Applying $X\otimes Z$ and $X\otimes X$ to
\hyperref[S-eq:psi]{Eq.~(\ref*{S-eq:psi})} gives the overlap $2\alpha\beta$ in both cases.
\end{proof}

The four statements therefore lack a joint distribution, and the inequality
that separates theories with absolute facts from quantum theory at this level
is already known. New constraints appear only with three settings per party
(Supplementary Note~\ref{S-sn:lf}).

\subsection{Local Friendliness scenario and polytope}
\label{S-sn:lf}

In a Local Friendliness scenario \cite{Bong2020}, two superobservers each choose
among three settings, and each is paired with a friend. Setting $1$ opens the
laboratory and reads the friend's record, and settings $2$ and $3$ are coherent
measurements of the whole laboratory. Absoluteness of observed events requires
a joint distribution of all outcomes, including the friends' outcomes $c$ and
$d$, with $a=c$ when $x=1$ and $b=d$ when $y=1$. Local agency requires each
setting to be uncorrelated with every event outside its future light cone,
including the friends' outcomes. The correlations compatible with both
assumptions form the Local Friendliness polytope. With two settings per party,
or with a third setting for one party only, this polytope coincides with the
Bell polytope \cite{Bong2020,Walleghem2024}.

\begin{sproposition}[Vertices of the polytope]
\label{S-prop:lfvertices}
For outcomes $\pm1$ and three settings per party, the Local Friendliness
polytope \cite{Bong2020} is the convex hull of $96$ behaviours. Each combines
deterministic outcomes $A_1=c$ and $B_1=d$, with $(c,d)\in\{\pm1\}^{2}$, with one
of the $24$ extremal no-signalling behaviours of the settings
$\{2,3\}\times\{2,3\}$. These $24$ behaviours are the $16$ deterministic
assignments and the $8$ Popescu--Rohrlich boxes \cite{Barrett2005}. The $64$ behaviours that combine deterministic assignments
are the vertices of the Bell polytope. In the $15$ correlator coordinates
$\langle A_x\rangle$, $\langle B_y\rangle$ and $\langle A_xB_y\rangle$, both polytopes have
dimension $15$.
\end{sproposition}

\begin{proof}
By absoluteness and local agency, a behaviour in the polytope has the form
\begin{equation*}
P(a,b|x,y)=\sum_{c,d}P(c,d)\,P(a,b|x,y,c,d) .
\end{equation*}
Here $P(c,d)$ does not depend on the settings, $a=c$ for $x=1$ and $b=d$ for
$y=1$, and each conditional behaviour is no-signalling \cite{Bong2020}. For fixed $(c,d)$, a no-signalling behaviour
with deterministic outcomes for $x=1$ and $y=1$ is fixed by its restriction to
the settings $\{2,3\}\times\{2,3\}$, because every correlator involving $A_1$ or
$B_1$ factorises. The restriction ranges over the no-signalling polytope of
two settings and two outcomes per party, whose vertices are the $16$
deterministic assignments and the $8$ Popescu--Rohrlich boxes \cite{Barrett2005}.
Mixing over $(c,d)$ gives the convex hull of the $4\times24=96$ products. The
affine dimensions were computed by exact enumeration.
\end{proof}

\subsection{The facets evaluated}
\label{S-sn:lf:facet}

The first inequality is one of the genuine Local Friendliness facets of the
$(3,3,2,2)$ scenario classified by Bong et al.\ \cite{Bong2020}, written in $\pm1$
correlators,
\begin{equation}
\begin{aligned}
\GLF\;\coloneqq{}&-\langle A_1\rangle-\langle A_2\rangle-\langle B_1\rangle-\langle B_2\rangle-\langle A_1B_1\rangle-2\langle A_1B_2\rangle-2\langle A_2B_1\rangle\\
&+2\langle A_2B_2\rangle-\langle A_2B_3\rangle-\langle A_3B_2\rangle-\langle A_3B_3\rangle-6\;\leqslant\;0 .
\end{aligned}
\label{S-eq:glf}
\end{equation}
The second is the inequality of Collins and Gisin \cite{Collins2004}, evaluated
without the correlation between the two third settings,
\begin{equation}
\begin{aligned}
I_{3322}=\;&P(11|11)+P(11|12)+P(11|13)+P(11|21)+P(11|22)-P(11|23)\\
&+P(11|31)-P(11|32)-P_A(1|1)-2P_B(1|1)-P_B(1|2)\;\leqslant\;0 .
\end{aligned}
\label{S-eq:i3322}
\end{equation}
Here $P(11|xy)$ is the probability that both parties return outcome $1$ for
settings $x$ and $y$. The single-party marginals are $P_A(1|x)$ and $P_B(1|y)$.

\begin{sproposition}[Facet structure]
\label{S-prop:glf}
\begin{enumerate}
\item[(i)] All $96$ vertices satisfy \hyperref[S-eq:glf]{Eq.~(\ref*{S-eq:glf})}, and equality holds at $17$ of them, $3$ of which contain a box of Popescu and Rohrlich. These span an affine space of dimension $14$, so \hyperref[S-eq:glf]{Eq.~(\ref*{S-eq:glf})} is a facet of the Local Friendliness polytope.
\item[(ii)] The $64$ Bell vertices satisfy \hyperref[S-eq:glf]{Eq.~(\ref*{S-eq:glf})}, with equality at $14$ vertices that span an affine space of dimension $11$. The inequality is therefore valid for the Bell polytope but is not one of its facets.
\item[(iii)] Inequality \hyperref[S-eq:i3322]{Eq.~(\ref*{S-eq:i3322})} holds at every vertex of both polytopes and is tight on vertex sets of affine dimension $14$ in each, so it is a facet of both.
\end{enumerate}
\end{sproposition}

\begin{proof}
The values of \hyperref[S-eq:glf]{Eqs.~(\ref*{S-eq:glf})} and~\hyperref[S-eq:i3322]{(\ref*{S-eq:i3322})} at the $96$ vertices, and the affine
dimensions of the tight sets, were computed by exact enumeration. A face of a polytope of dimension $15$ is a facet if and only if
its affine dimension is $14$.
\end{proof}

Bong et al.\ report that the Local Friendliness polytope of this scenario has
$932$ facets, of which $512$ are genuine \cite{Bong2020}. Every correlation
that violates \hyperref[S-eq:glf]{Eq.~(\ref*{S-eq:glf})} also lies outside the Bell polytope, because the
inequality is valid for it. The converse does not hold, and \hyperref[S-eq:glf]{Eq.~(\ref*{S-eq:glf})} is a
facet only of the Local Friendliness polytope, so it probes the boundary that
absoluteness and local agency alone determine. A correlation that violates \hyperref[S-eq:i3322]{Eq.~(\ref*{S-eq:i3322})} lies outside both polytopes.
Because the inequality is a facet of the Bell polytope as well, such a
violation does not witness a Local Friendliness constraint distinct from Bell nonlocality.

\subsection{Optimisation of the settings}
\label{S-sn:lf:opt}

Each coherent setting is a projective qubit measurement. For the genuine facet,
the record readouts are fixed to $A_1=-Z$, which assigns $+1$ to
$|1_{\bar L}\rangle$ (tails), and $B_1=+Z$, which assigns $+1$ to $|0_{L}\rangle$
(spin down). The coherent settings are $O(\theta)=\cos\theta\,Z+\sin\theta\,X$. The
four angles were optimised by the Nelder--Mead method \cite{Nelder1965}, as
implemented in SciPy \cite{Virtanen2020}, from uniformly random starting
points to an absolute tolerance of $10^{-11}$. Optimisation over the full Bloch
sphere gave no higher value. The other three sign conventions for the record
readouts give no violation at $a=\frac{1}{3}$. \hyperref[S-tab:glfsettings]{Table~\ref*{S-tab:glfsettings}} lists the
results, which are the best values attained numerically within projective
qubit measurements and are lower bounds on the true maxima. The facet itself
is due to Bong et al.\ \cite{Bong2020}. The Frauchiger--Renner state family violates it, including at the canonical point,
with the friend readouts fixed at $A_1=-Z$ and $B_1=+Z$ and only the coherent
settings optimised.

\begin{table*}[htbp]
\centering
\caption{Settings that give the largest violation of \hyperref[S-eq:glf]{Eq.~(\ref*{S-eq:glf})} found at the
canonical preparation and over the state family \hyperref[S-eq:psi]{Eq.~(\ref*{S-eq:psi})}. Angles are in
radians, and $p^{*}$ is the depolarising strength at which the violation
vanishes with the settings held fixed.}
\label{S-tab:glfsettings}
\begin{ruledtabular}
\begin{tabular}{lrrrrrr}
$a$ & $\theta_{A_2}$ & $\theta_{A_3}$ & $\theta_{B_2}$ & $\theta_{B_3}$ & $\GLF$ & $p^{*}$ \\
\hline
$\frac{1}{3}$ & $-1.429817$ & $3.085692$ & $-1.711775$ & $0.055901$ & $0.762707$ & $6.147\%$ \\
$0.474033$ & $-1.675536$ & $3.054479$ & $-1.747890$ & $0.053176$ & $0.825729$ & $6.617\%$ \\
\end{tabular}
\end{ruledtabular}
\end{table*}

For \hyperref[S-eq:i3322]{Eq.~(\ref*{S-eq:i3322})}, the first setting of each party is the record readout,
represented by the projector $|1\rangle\!\langle1|$ of outcome $1$, and the four
coherent settings have eight Bloch angles. The same optimisation, repeated on
a grid of nine values of $a$ between $0.44$ and $0.60$, gave the best value $I_{3322}=0.130542$ at $a=0.54$ with the settings of
\hyperref[S-tab:settings]{Table~\ref*{S-tab:settings}}. At $a=\frac{1}{3}$, it gave $I_{3322}=0.110755$. Every azimuth in
\hyperref[S-tab:settings]{Table~\ref*{S-tab:settings}} is $0$ or $\pi$, so all settings lie in the $X$--$Z$ plane. A
single rotation about the $y$ axis before a computational readout implements
each of them.

\begin{table*}[htbp]
\centering
\caption{Settings that give the largest violation of \hyperref[S-eq:i3322]{Eq.~(\ref*{S-eq:i3322})} found, at
$a=0.54$, as Bloch angles of the projector of outcome $1$.}
\label{S-tab:settings}
\begin{ruledtabular}
\begin{tabular}{llrr}
Setting & Role & $\theta$ & $\varphi$ \\
\hline
$A_1$ & reads the record & $\pi$ & $0$ \\
$A_2$ & coherent & $1.7179$ & $\pi$ \\
$A_3$ & coherent & $3.7658$ & $\pi$ \\
$B_1$ & reads the record & $\pi$ & $0$ \\
$B_2$ & coherent & $2.4834$ & $\pi$ \\
$B_3$ & coherent & $1.3572$ & $0$ \\
\end{tabular}
\end{ruledtabular}
\end{table*}

The optimisation fixes the first setting of each party to the readout of the
friend's record and optimises the coherent settings. Every configuration that
violates either facet therefore contains at least one superobserver
measurement that disturbs the corresponding record, which makes the violation
directly comparable with the criteria of Supplementary Note~\ref{S-sn:criterion}.

\subsection{Tolerance to noise}
\label{S-sn:lf:noise}

The settings are held fixed at the values of \hyperref[S-tab:glfsettings]{Tables~\ref*{S-tab:glfsettings}} and~\hyperref[S-tab:settings]{\ref*{S-tab:settings}},
whose first settings read the records of the friends. Per-register
depolarising noise of strength $p$ then
multiplies single-party expectation values by $1-p$ and correlators by
$(1-p)^{2}$. The violation of \hyperref[S-eq:glf]{Eq.~(\ref*{S-eq:glf})} vanishes at $p^{*}=6.147\%$ at the
canonical preparation and at $p^{*}=6.617\%$ at $a=0.474033$. The violation of
\hyperref[S-eq:i3322]{Eq.~(\ref*{S-eq:i3322})} at $a=0.54$ vanishes at $p^{*}=6.268\%$ (\hyperref[S-fig:i3322]{Fig.~\ref*{S-fig:i3322}}).

\begin{figure}[htbp]
\centering
\begin{tikzpicture}
\begin{axis}[width=6.9cm,height=5.0cm,xmin=0,xmax=8,ymin=-0.25,ymax=0.9,
  xlabel={depolarising strength $p$ (\%)},ylabel={$\mathcal{G}_{\mathrm{LF}}$},
  title={\textbf{a}},title style={at={(0,1)},anchor=south west,font=\small},
  tick label style={font=\footnotesize},label style={font=\small},
  legend style={font=\footnotesize,at={(0.97,0.97)},anchor=north east},legend cell align=left,
  yticklabel style={/pgf/number format/fixed}]
\addplot[thick,mark=*,mark size=1.1pt] coordinates {(0.00000,0.76271) (0.50000,0.69897) (1.00000,0.63553) (1.50000,0.57239) (2.00000,0.50955) (2.50000,0.44701) (3.00000,0.38477) (3.50000,0.32284) (4.00000,0.26120) (4.50000,0.19986) (5.00000,0.13883) (5.50000,0.07810) (6.00000,0.01766) (6.50000,-0.04247) (7.00000,-0.10230) (7.50000,-0.16183) (8.00000,-0.22106)};
\addlegendentry{$a=\frac{1}{3}$}
\addplot[thick,dashed,mark=o,mark size=1.1pt] coordinates {(0.00000,0.82573) (0.50000,0.76148) (1.00000,0.69754) (1.50000,0.63390) (2.00000,0.57056) (2.50000,0.50753) (3.00000,0.44480) (3.50000,0.38237) (4.00000,0.32024) (4.50000,0.25842) (5.00000,0.19690) (5.50000,0.13568) (6.00000,0.07476) (6.50000,0.01415) (7.00000,-0.04616) (7.50000,-0.10617) (8.00000,-0.16587)};
\addlegendentry{$a=0.474$}
\addplot[gray,domain=0:8] {0};
\end{axis}
\end{tikzpicture}\hspace{0.2cm}%
\begin{tikzpicture}
\begin{axis}[width=6.9cm,height=5.0cm,xmin=0,xmax=8,ymin=-0.04,ymax=0.14,
  xlabel={depolarising strength $p$ (\%)},ylabel={$I_{3322}$},
  title={\textbf{b}},title style={at={(0,1)},anchor=south west,font=\small},
  tick label style={font=\footnotesize},label style={font=\small},
  yticklabel style={/pgf/number format/fixed}]
\addplot[thick,mark=*,mark size=1.1pt] coordinates {(0.00000,0.13054) (0.50000,0.11984) (1.00000,0.10918) (1.50000,0.09858) (2.00000,0.08802) (2.50000,0.07752) (3.00000,0.06707) (3.50000,0.05667) (4.00000,0.04632) (4.50000,0.03602) (5.00000,0.02577) (5.50000,0.01557) (6.00000,0.00543) (6.50000,-0.00467) (7.00000,-0.01471) (7.50000,-0.02471) (8.00000,-0.03465)};
\addplot[gray,domain=0:8] {0};
\end{axis}
\end{tikzpicture}
\caption{Local Friendliness violations under per-register depolarising noise,
with the settings held fixed. \textbf{a}, The genuine facet \hyperref[S-eq:glf]{Eq.~(\ref*{S-eq:glf})} at the
canonical preparation and at $a=0.474033$, with the settings of
\hyperref[S-tab:glfsettings]{Table~\ref*{S-tab:glfsettings}}. \textbf{b}, The facet \hyperref[S-eq:i3322]{Eq.~(\ref*{S-eq:i3322})} at $a=0.54$, with
the settings of \hyperref[S-tab:settings]{Table~\ref*{S-tab:settings}}. The grey lines mark the bound $0$ obeyed by
every model with absolute outcomes and local agency. The curves are computed
in closed form and have no statistical uncertainty.}
\label{S-fig:i3322}
\end{figure}

\subsection{The violation and the fixed-point set}
\label{S-sn:lf:location}

A violation of Local Friendliness shows that absoluteness fails, and the next
proposition locates the failure.

\begin{sproposition}[Location of the failure]
\label{S-prop:location}
Consider a Local Friendliness scenario in which each friend's record is given
by a projective measurement $\{C^{c}\}$ of the laboratory. If every
superobserver measurement $\{A_x^{a}\}$ commutes with the friend's record, the
statistics satisfy every Local Friendliness inequality. If each setting
consists of a unitary $U_x$ followed by a reading of the record register, a
violation therefore requires $\delta>0$ for at least one of these channels.
\end{sproposition}

\begin{proof}
For commuting projectors, the product $A_x^{a}C^{c}$ is a projector. Let
$\{B_y^{b}\}$ and $\{D^{d}\}$ be the corresponding operators of the second party.
The quantity $P(a,b,c,d\,|\,x,y)=\Tr\bigl[{\rho\,(A_x^{a}C^{c}\otimes B_y^{b}D^{d})}\bigr]$ is
a probability distribution for every pair of settings. Summing over $a$ and $b$
gives $\Tr\bigl[{\rho\,(C^{c}\otimes D^{d})}\bigr]$, which does not depend on the settings, and
summing over $a$ alone removes the dependence on $x$, so local agency holds.
The first setting reads the record, $A_1^{a}=C^{a}$, so $A_1^{a}C^{c}$ vanishes unless
$a=c$, and the superobserver's outcome matches the friend's, as absoluteness
requires. The observed statistics are therefore marginals of a model that
satisfies both assumptions, and every Local Friendliness inequality holds
\cite{Bong2020}. If a setting consists of a unitary $U_x$ followed by a reading
of the register, then $A_x^{a}=U_x^{\dagger}C^{a}U_x$. When $\delta=0$, the channel
preserves the record and its complement, so $A_x^{a}=C^{a}$, which commutes with
every $C^{c}$.
\end{proof}

In the protocol, the coherent settings of \hyperref[S-tab:glfsettings]{Tables~\ref*{S-tab:glfsettings}} and~\hyperref[S-tab:settings]{\ref*{S-tab:settings}}
rotate the record registers, so their channels have $\delta>0$. Provided local
agency holds, a violation of \hyperref[S-eq:glf]{Eq.~(\ref*{S-eq:glf})} or \hyperref[S-eq:i3322]{Eq.~(\ref*{S-eq:i3322})} shows that
absoluteness fails, and \hyperref[S-prop:location]{Proposition~\ref*{S-prop:location}} traces the failure to records
that cross these channels. For these rank-one unitary readouts,
$\delta>0$ implies $L(\rho_B)=\delta^{2}>0$ for every $\Pi_B$-certain state
(\hyperref[S-prop:unitary]{Proposition~\ref*{S-prop:unitary}}), so \hyperref[S-sn:crit]{Criterion~\ref*{S-sn:crit}} refuses to transfer
the same records across these readouts. For records of higher rank, or for non-unitary channels, $\delta>0$ does not by
itself force $L(\rho_B)>0$ (\hyperref[S-prop:incomplete]{Proposition~\ref*{S-prop:incomplete}}). At the settings of the
Frauchiger--Renner protocol, a second reading of $r$ or $z$ crosses such a readout
with $L=\delta^{2}=\frac{1}{2}$ (\hyperref[S-prop:frimports]{Proposition~\ref*{S-prop:frimports}}). Within the Local Friendliness assumptions, local
agency excludes correlations between a superobserver's setting and events
outside its future light cone. The refusal therefore involves no retrocausal
or superluminal dependence on settings. Local agency alone does not derive the
full relativistic causal structure, and the import of Local Friendliness
violations for absoluteness remains debated \cite{Walleghem2024,Okon2025,Adlam2026,Walleghem2026Free}.

\section{Consistency on the lattice of projectors and in von Neumann algebras}
\label{S-sn:consistency}

Consistency, the absence of a contradiction in any scenario that quantum theory describes,
follows from a filter on the lattice of projectors. The same filter exists for normal states
on all von Neumann algebras, and
\hyperref[S-prop:notalgebra]{Proposition~\ref*{S-prop:notalgebra}} shows why a fixed-point
algebra cannot replace it.

\subsection{The lattice of projectors}

The projectors on $\mathcal{H}$ are partially ordered by $\Pi\leqslant\Pi'$, which holds
when the range of $\Pi$ lies in the range of $\Pi'$ and agrees with the operator
order of Supplementary Note~\ref{S-sn:notation}. Under this order the projectors form a lattice
\cite{Birkhoff1936}, in which any two projectors have a greatest lower bound
$\Pi\wedge\Pi'$, their \emph{meet}, the projector onto the intersection of their
ranges. In the reading of Birkhoff and von Neumann, projectors represent
propositions, and the meet represents their conjunction.

\begin{sdefinition}[Filter]
\label{S-def:filter}
A set $\mathcal{S}$ of projectors is a \emph{filter} if it is non-empty, contains
$\Pi\wedge\Pi'$ whenever it contains $\Pi$ and $\Pi'$, and contains $\Pi'$ whenever it
contains some $\Pi\leqslant\Pi'$. The filter is \emph{proper} if it excludes the zero
projector.
\end{sdefinition}

A proper filter is the lattice counterpart of a consistent set of
propositions, since it is closed under conjunction and weakening and excludes
the false proposition.

\subsection{The consistency theorem}

\begin{stheorem}[Theorem~\ref{thm:filter} of the main text]
\label{S-thm:filter}
Let $\rho_A$ be agent $A$'s state assignment at the moment of inference, and let
$\Fcert(\rho_A)=\bigl\{{\Pi:\Tr[\rho_A\Pi]=1}\bigr\}$ be the set of projectors that $\rho_A$ makes
certain. Every sharp proposition that $A$ holds under \hyperref[S-sn:crit]{Criterion~\ref*{S-sn:crit}}, by direct
measurement or by an allowed import, lies in $\Fcert(\rho_A)$. This set is a
proper filter with least element $\operatorname{supp}\rho_A$, and it contains no two
orthogonal projectors.
\end{stheorem}

\begin{proof}
A statement that $A$ obtains from a direct measurement is certain in $A$'s
state assignment by assumption (Q). A statement imported under \hyperref[S-sn:crit]{Criterion~\ref*{S-sn:crit}}
has zero leakage by \hyperref[S-thm:sc]{Theorem~\ref*{S-thm:sc}} and is therefore certain in the same
assignment. Both kinds lie in $\Fcert(\rho_A)$, and \hyperref[S-lem:support]{Lemma~\ref*{S-lem:support}} gives
$\Fcert(\rho_A)=\{\Pi:\operatorname{supp}\rho_A\leqslant\Pi\}$. Since $\Tr\rho_A=1$, the non-zero
projector $\operatorname{supp}\rho_A$ belongs to the set, which is closed under weakening.
It is closed under meets, because a projector that lies below both $\Pi$ and
$\Pi'$ also lies below their meet. It is therefore a proper filter with least
element $\operatorname{supp}\rho_A$. For orthogonal projectors, $\Pi+\Pi'$ is a projector, so
$\Tr\bigl[{\rho_A(\Pi+\Pi')}\bigr]\leqslant1$, and both cannot have unit probability.
\end{proof}

A Frauchiger--Renner contradiction requires certainty in two mutually exclusive
propositions, which are orthogonal projectors. \hyperref[S-thm:filter]{Theorem~\ref*{S-thm:filter}} excludes such
contradictions in every scenario that quantum theory describes, and
Figure~\ref{fig:consistency}a of the main text displays the structure. The
theorem concerns sharp propositions. An unsharp outcome, represented by an
effect $0\leqslant E\leqslant\mathbb{I}$, becomes a projector on an enlarged space through a
Naimark dilation $V$ with $E=V^{\dagger}\bigl({|0\rangle\!\langle0|\otimes\mathbb{I}}\bigr)V$. The theorem then
applies on the dilated space. Effects themselves do not form a lattice, so the
filter argument does not apply to them directly.

\subsection{Infinite-dimensional algebras}
\label{S-sn:consistency:vn}

A von Neumann algebra $\mathcal{M}$ is an algebra of bounded operators on a Hilbert
space that contains the identity, is closed under adjoints and equals its
bicommutant \cite{Takesaki2002}. The type of an algebra is set by its
projectors. Type I algebras, such as the finite-dimensional $\B$, contain
minimal projectors. Type II algebras lack minimal projectors but admit a
trace, and type III algebras admit no non-zero normal semifinite trace. Normal
states on a type III algebra are therefore positive normal linear functionals,
and no density operator with respect to an intrinsic trace represents them.
Such algebras describe observables localised in bounded regions of
relativistic quantum field theory \cite{Haag1996,Yngvason2005}. A state on
$\mathcal{M}$ is a positive normalised linear functional $\omega$, and it is normal if
it is continuous under increasing limits of projectors. Every normal state has
a support projector $s(\omega)$ \cite{Takesaki2002}.

\begin{scorollary}[Consistency in general von Neumann algebras]
\label{S-cor:vn}
For a normal state $\omega$ on a von Neumann algebra $\mathcal{M}$, the set of
projectors $P\in\mathcal{M}$ with $\omega(P)=1$ equals $\bigl\{{P:s(\omega)\leqslant P}\bigr\}$. It is a
proper filter and contains no two orthogonal projectors.
\end{scorollary}

\begin{proof}
The characterisation through the support projector follows from the
definition of $s(\omega)$ \cite{Takesaki2002}. The remainder of the proof of
\hyperref[S-thm:filter]{Theorem~\ref*{S-thm:filter}} uses only the order structure of the projectors and the
inequality $\omega(P+P')\leqslant\omega(\mathbb{I})=1$ for orthogonal $P$ and $P'$.
\end{proof}

The price of a chain extends in the same way. Let projectors of $\mathcal{M}$ satisfy the
commutation relations of \hyperref[S-thm:budget]{Theorem~\ref*{S-thm:budget}}(iii), and let each inference hold with certainty,
$\omega(P_iP_{i+1})=\omega(P_i)$ for $i<n$ and $\omega(P_n\Pi P_n)=\omega(P_n)$. In the
Gelfand--Naimark--Segal representation with cyclic vector $\Omega$ \cite{Takesaki2002},
$\|(\mathbb{I}-P_{i+1})P_i\Omega\|^{2}=\omega(P_i)-\omega(P_iP_{i+1})=0$. The proof of the theorem
then applies to the vector $\Omega$ and gives
$\omega(P_1)\,L_{\mathrm{chain}}=\omega\bigl(P_1(\mathbb{I}-\Pi)\bigr)$.

\subsection{The unavailability of an algebraic argument}
\label{S-sn:algebra}

An alternative argument would note that licensed records lie in
$\Fix(\Lambda^{\dagger})$ and use closure of that set under multiplication. The
fixed-point set of an adjoint channel is a von Neumann algebra when the channel
has a faithful invariant state, one supported on the whole space
\cite{Arias2002,Kribs2003,BlumeKohout2008}. Without such a state, closure under
multiplication can fail.

\begin{sproposition}[A fixed-point set that is not an algebra]
\label{S-prop:notalgebra}
A completely positive trace-preserving map can have a fixed-point set that is
not closed under multiplication.
\end{sproposition}

\begin{proof}
On $\mathbb{C}^{3}$, let $P=|0\rangle\!\langle0|+|1\rangle\!\langle1|$, with Kraus operators $K_0=P$
and $K_1=|0\rangle\!\langle2|$. They satisfy $K_0^{\dagger}K_0+K_1^{\dagger}K_1=P+|2\rangle\!\langle2|=\mathbb{I}$.
The map $\Lambda(\rho)=P\rho P+\langle2|\rho|2\rangle\,|0\rangle\!\langle0|$ drains the population
of $|2\rangle$, so every invariant state has zero weight on $|2\rangle$ and no faithful
invariant state exists. The adjoint is
$\Lambda^{\dagger}(X)=PXP+\langle0|X|0\rangle\,|2\rangle\!\langle2|$, and a fixed point has no
matrix elements between the range of $P$ and $|2\rangle$ and satisfies
$\langle2|X|2\rangle=\langle0|X|0\rangle$. The operators $X=|0\rangle\!\langle1|$ and
$Y=|1\rangle\!\langle0|$ satisfy these conditions, but their product
$XY=|0\rangle\!\langle0|$ has $\langle0|XY|0\rangle=1$ and $\langle2|XY|2\rangle=0$, so it is not a
fixed point.
\end{proof}

\hyperref[S-thm:filter]{Theorem~\ref*{S-thm:filter}} avoids this limitation, because the filter $\Fcert(\rho_A)$ is
defined from the recipient's state assignment and needs neither a faithful
invariant state nor closure of any fixed-point set under multiplication. The
consistency of the criterion therefore holds for every completely positive
trace-preserving channel, including the non-unital channels of \hyperref[S-prop:unitary]{Proposition~\ref*{S-prop:unitary}}.

\section{The cost of a contradiction, post-selection and the inference budget}
\label{S-sn:budget}

The consistency of the licensed statements leaves open how strongly a channel must disturb a
record before a contradiction becomes possible. A serial and a parallel bound answer this
question, and a post-selected chain has an exact price. For the Frauchiger--Renner chain,
the price singles out the one transfer on which the argument rests, and a tilted version of
the protocol shows how a small average leakage can hide a large loss in one branch. The
bounds then set an inference budget for noisy hardware.

\subsection{Accumulated leakage and defect}
\label{S-sn:budget:thm}

\begin{stheorem}[Theorem~\ref{thm:budget} of the main text]
\label{S-thm:budget}
Let $\Pi$ and $\Pi'$ be orthogonal projectors.
\begin{enumerate}
\item[(i)] \emph{Serial propagation.} Let $\Pi$ be certain in $\rho_1$, let channels $\Lambda_1,\dots,\Lambda_k$ produce $\rho_{i+1}=\Lambda_i(\rho_i)$, and write $\Delta_i=\Tr[\rho_i\Pi]-\Tr[\rho_{i+1}\Pi]$ for the signed decrements and $\delta_i=\bigl\|{\Lambda_i^{\dagger}(\Pi)-\Pi}\bigr\|_{\infty}$ for the defects of the channels. Then
\begin{equation}
1-\Tr[\rho_{k+1}\Pi]=\sum_{i=1}^{k}\Delta_i,\qquad \Delta_1=L_{\Pi}(\rho_1;\Lambda_1)\leqslant\eta_{\Pi}(\Lambda_1),\qquad \Delta_i\leqslant\delta_i ,
\label{S-eq:budgetserial}
\end{equation}
and if $\Pi'$ is certain in $\rho_{k+1}$, then $\sum_i\Delta_i=1\leqslant\sum_i\delta_i$.
\item[(ii)] \emph{Parallel import.} Let pairwise commuting records $\Pi_1,\dots,\Pi_k$ and the projector $\Pi'$ be imported into one state assignment $\sigma$, with deficits $D_i=1-\Tr[\sigma\Pi_i]$ and $D'=1-\Tr[\sigma\Pi']$. If some $R\in\Fcert(\sigma)$ commutes with $P=\Pi_1\cdots\Pi_k$ and satisfies $RP\leqslant\Pi$, then
\begin{equation}
1\;\leqslant\;\sum_{i=1}^{k}D_i+D' .
\label{S-eq:budgetpar}
\end{equation}
For two imports, of $\Pi$ and $\Pi'$ from states $\rho$ and $\rho'$ that make them certain, into $\sigma=\Lambda(\rho)=\Lambda'(\rho')$,
\begin{equation}
1\;\leqslant\;L_{\Pi}(\rho;\Lambda)+L_{\Pi'}(\rho';\Lambda')\;\leqslant\;\eta_{\Pi}(\Lambda)+\eta_{\Pi'}(\Lambda')\;\leqslant\;\delta_{\Pi}(\Lambda)+\delta_{\Pi'}(\Lambda').
\label{S-eq:budget}
\end{equation}
The worst-case leakages satisfy $\eta_{\Pi}(\Lambda)+\eta_{\Pi'}(\Lambda')=\delta_{\Pi}(\Lambda)^{2}+\delta_{\Pi'}(\Lambda')^{2}$ when both channels are unitary
on finite-dimensional spaces (\hyperref[S-prop:unitary]{Proposition~\ref*{S-prop:unitary}}).
\item[(iii)] \emph{Price of a chain.} Let $P_1,\dots,P_n$ be projectors whose neighbours $P_i$ and $P_{i+1}$ commute, let $\Pi$ commute with $P_1$, and let $\rho$ satisfy $P_{i+1}P_i\rho=P_i\rho$ for $i<n$, $\Pi P_n\rho=P_n\rho$ and $p_1=\Tr[P_1\rho]>0$. Start from $\rho_n=\frac{P_n\rho P_n}{\Tr[P_n\rho]}$ and apply the selective L\"uders maps $\rho_i=\frac{P_i\rho_{i+1}P_i}{\Tr[P_i\rho_{i+1}]}$ for $i=n-1,\dots,1$. The decrements $\Tr[\rho_{i+1}\Pi]-\Tr[\rho_i\Pi]$ then sum to $L_{\mathrm{chain}}=1-\Tr[\rho_1\Pi]$, and
\begin{equation}
p_1\,L_{\mathrm{chain}}\;=\;\Tr\bigl[\rho\,P_1(\mathbb{I}-\Pi)\bigr].
\label{S-eq:chainprice}
\end{equation}
\end{enumerate}
All bounds of (i) and (ii) are attained.
\end{stheorem}

\begin{proof}
(i) The sum telescopes,
$1-\Tr[\rho_{k+1}\Pi]=\sum_i\bigl({\Tr[\rho_i\Pi]-\Tr[\rho_{i+1}\Pi]}\bigr)$, and each term
equals $\Tr\Bigl[{\rho_i\bigl(\Pi-\Lambda_i^{\dagger}(\Pi)\bigr)}\Bigr]=\Delta_i$. The first input is certain,
so $\Delta_1=L_{\Pi}(\rho_1;\Lambda_1)\leqslant\eta_{\Pi}(\Lambda_1)$ by \hyperref[S-prop:eta]{Proposition~\ref*{S-prop:eta}}, and $\Delta_i\leqslant\delta_i$ by
\hyperref[S-lem:implications]{Lemma~\ref*{S-lem:implications}}. If $\Pi'$ is certain in $\rho_{k+1}$, orthogonality gives
$\Tr[\rho_{k+1}\Pi]\leqslant1-\Tr[\rho_{k+1}\Pi']=0$. (ii) By \hyperref[S-lem:support]{Lemma~\ref*{S-lem:support}},
$\sigma=R\sigma R$. The records commute, so $P$ is a projector, and since $R$
commutes with $P$, $\Tr[\sigma P]=\Tr[\sigma RPR]=\Tr[\sigma RP]\leqslant\Tr[\sigma\Pi]$, using
$RP\leqslant\Pi$ and positivity. The identity
$\mathbb{I}-P=\sum_i\Pi_1\cdots\Pi_{i-1}(\mathbb{I}-\Pi_i)$ writes $\mathbb{I}-P$ as a sum of projectors,
each below $\mathbb{I}-\Pi_i$, so $\Tr\bigl[{\sigma(\mathbb{I}-P)}\bigr]\leqslant\sum_iD_i$. Orthogonality gives
$\Tr[\sigma\Pi]\leqslant1-\Tr[\sigma\Pi']=D'$. Together,
$1-\sum_iD_i\leqslant\Tr[\sigma P]\leqslant\Tr[\sigma\Pi]\leqslant D'$. For two imports, take
$k=1$, $\Pi_1=\Pi$ and $R=\mathbb{I}$, so that $D_1=L_{\Pi}(\rho;\Lambda)$ and
$D'=L_{\Pi'}(\rho';\Lambda')$, and apply \hyperref[S-prop:eta]{Proposition~\ref*{S-prop:eta}} and \hyperref[S-prop:unitary]{Proposition~\ref*{S-prop:unitary}}. On a qubit, let $\Pi=|0\rangle\!\langle0|$ and
$\Pi'=|1\rangle\!\langle1|$, let $\Lambda$ be the identity acting on $|0\rangle\!\langle0|$, and let
$\Lambda'$ be the bit flip acting on $|1\rangle\!\langle1|$. Then $\sigma=|0\rangle\!\langle0|$,
$L=\eta=\delta=0$ and $L'=\eta'=\delta'=1$, so every member of \hyperref[S-eq:budget]{Eq.~(\ref*{S-eq:budget})} and
of its unitary refinement equals one, and the serial and parallel bounds are
attained in the same way. \hyperref[S-rem:twoattain]{Remark~\ref*{S-rem:twoattain}} attains \hyperref[S-eq:budgetpar]{Eq.~(\ref*{S-eq:budgetpar})} with
two records and $R\neq\mathbb{I}$. (iii) Commutation and certainty give
$P_iP_{i+1}\rho=P_{i+1}P_i\rho=P_i\rho$, so $P_i(P_{i+1}\rho P_{i+1})P_i=P_i\rho P_i$. The product
$P_{i+1}P_i$ is a projector below $P_{i+1}$, so $\Tr[P_i\rho]=\Tr[P_{i+1}P_i\rho]\leqslant\Tr[P_{i+1}\rho]$.
All these probabilities are therefore at least $p_1>0$, the maps are defined, and
$\rho_i=\frac{P_i\rho P_i}{\Tr[P_i\rho]}$ by induction. Since $\Pi P_n\rho=P_n\rho$, the statement $\Pi$ is certain in
$\rho_n$, and the decrements telescope to $1-\Tr[\rho_1\Pi]$. Because $\Pi$ commutes with
$P_1$, $p_1\bigl(1-\Tr[\rho_1\Pi]\bigr)=\Tr\bigl[P_1\rho P_1(\mathbb{I}-\Pi)\bigr]=\Tr\bigl[\rho P_1(\mathbb{I}-\Pi)\bigr]$.
\end{proof}

\begin{sremark}[Two records and a non-trivial implication projector]
\label{S-rem:twoattain}
On two memory qubits $M_1$ and $M_2$ and a system qubit $S$, let
$\Pi_1=|1\rangle\!\langle1|_{M_1}\otimes\mathbb{I}_{M_2S}$ and
$\Pi_2=\mathbb{I}_{M_1}\otimes|1\rangle\!\langle1|_{M_2}\otimes\mathbb{I}_S$, so that
$P=\Pi_1\Pi_2=|11\rangle\!\langle11|_{M_1M_2}\otimes\mathbb{I}_S$. The projector
\begin{equation*}
R=\bigl(\mathbb{I}_{M_1M_2}-|11\rangle\!\langle11|_{M_1M_2}\bigr)\otimes\mathbb{I}_S+|11\rangle\!\langle11|_{M_1M_2}\otimes|0\rangle\!\langle0|_S
\end{equation*}
commutes with $P$, and
$RP=|11\rangle\!\langle11|_{M_1M_2}\otimes|0\rangle\!\langle0|_S\leqslant\mathbb{I}_{M_1M_2}\otimes|0\rangle\!\langle0|_S\eqqcolon\Pi$,
although $P$ itself is not below $\Pi$. Let
$\sigma=\frac{1}{2}\bigl({|01\rangle\!\langle01|+|10\rangle\!\langle10|}\bigr)_{M_1M_2}\otimes|1\rangle\!\langle1|_S$ and
$\Pi'=\mathbb{I}_{M_1M_2}\otimes|1\rangle\!\langle1|_S$, which is orthogonal to $\Pi$. Then
$R\in\Fcert(\sigma)$, $D_1=D_2=\frac{1}{2}$ and $D'=0$, so \hyperref[S-eq:budgetpar]{Eq.~(\ref*{S-eq:budgetpar})} holds with
equality, $D_1+D_2+D'=1$, for an implication projector $R\neq\mathbb{I}$.
\end{sremark}

The parallel regime requires the records to entail the conclusion through an
operator inequality, possibly on a subspace that $\sigma$ makes certain. A
weaker condition on supports does not suffice, because the projection lattice
is not distributive.

\begin{sproposition}[Support conditions do not suffice]
\label{S-prop:entailcounter}
The condition $RP\leqslant\Pi$ in \hyperref[S-thm:budget]{Theorem~\ref*{S-thm:budget}} cannot be replaced by
$\operatorname{supp}\sigma\wedge P\leqslant\Pi$. For $\sigma=|{+}\rangle\!\langle{+}|$, $\Pi_1=|0\rangle\!\langle0|$ and
$\Pi=0$, the support condition holds, because the ranges of $\sigma$ and $\Pi_1$
intersect only in the zero vector, whereas $\Tr[\sigma\Pi]=0<\frac{1}{2}=\Tr[\sigma\Pi_1]$.
\end{sproposition}

\begin{proof}
The range of $\sigma$ is spanned by $|{+}\rangle$ and that of $\Pi_1$ by $|0\rangle$, and
the two lines meet only at the origin. The probabilities follow from
$\bigl|\langle0|{+}\rangle\bigr|^{2}=\frac{1}{2}$.
\end{proof}

\begin{sremark}[The worst-case leakage in the serial regime]
\label{S-rem:serialeta}
In the serial regime the worst-case leakage bounds only the first decrement,
because the later inputs need not make the record certain. For
$\Pi=|0\rangle\!\langle0|$, $\rho_1=|0\rangle\!\langle0|$, $\Lambda_1=R_y\bigl(-\frac{\pi}{4}\bigr)$ and
$\Lambda_2=H$, the decrements sum to $0.854$, whereas $\eta_1+\eta_2=0.646$ and
$\delta_1+\delta_2=1.090$. The second decrement reaches $\delta_2=\frac{1}{\sqrt{2}}$
and exceeds $\eta_2=\frac{1}{2}$. The defect bound of \hyperref[S-eq:budgetserial]{Eq.~(\ref*{S-eq:budgetserial})}
therefore cannot be replaced by the sum of worst-case leakages.
\end{sremark}

\begin{sremark}[Stability of the chain price]
\label{S-rem:chainstable}
Let the projectors of \hyperref[S-thm:budget]{Theorem~\ref*{S-thm:budget}}(iii) satisfy the same commutation relations,
but let the inferences fail with probabilities
$\epsilon_i=\Tr\bigl[\rho P_i(\mathbb{I}-P_{i+1})\bigr]$ for $i<n$. Let $p_{\mathrm{path}}$ be the probability that
the projectors $P_n,\dots,P_1$ all hold when they are measured in this order, and let
$D$ be the deficit of $\Pi$ in the resulting state. Then
\begin{equation}
\biggl|\sqrt{p_{\mathrm{path}}\,D}-\sqrt{\Tr\bigl[\rho\,P_1(\mathbb{I}-\Pi)\bigr]}\biggr|\;\leqslant\;\sum_{i=1}^{n-1}\sqrt{\epsilon_i}.
\label{S-eq:chainstable}
\end{equation}
For a purification $|\varphi\rangle$ of $\rho$ and $K=P_1P_2\cdots P_n$, the two square roots are the
norms of $(\mathbb{I}-\Pi)K|\varphi\rangle$ and $(\mathbb{I}-\Pi)P_1|\varphi\rangle$, so they differ by at
most $\|(P_1-K)|\varphi\rangle\|$. The telescoping sum
$P_1-K=\sum_{i<n}P_1\cdots P_{i-1}(\mathbb{I}-P_{i+1})P_i$ and
$\|(\mathbb{I}-P_{i+1})P_i|\varphi\rangle\|^{2}=\epsilon_i$ give the bound. For the state $\bigl|\psi(a)\bigr\rangle$, only
the inference of $\bar W$ is imperfect, with $\epsilon_1=\frac{(\alpha-\beta)^{2}}{2}$
(\hyperref[S-prop:gap]{Proposition~\ref*{S-prop:gap}}). The left-hand side equals $\frac{|\alpha-\beta|}{2}$ and the
right-hand side $\frac{|\alpha-\beta|}{\sqrt{2}}$.
\end{sremark}

If every decrement in part (iii) is at most $\epsilon$, then $L_{\mathrm{chain}}\leqslant(n-1)\epsilon$, so the
conclusion of the chain fails with at most this probability once its trigger
$P_1$ has occurred. Figure~\ref{fig:consistency}b of the main text displays the price
\hyperref[S-eq:chainprice]{Eq.~(\ref*{S-eq:chainprice})} of the canonical chain, of the tilted-Hardy family of Supplementary
Note~\ref{S-sn:budget:post} and of the five-cycle argument of Supplementary
Note~\ref{S-sn:ewfs:context}. \hyperref[S-thm:budget]{Theorem~\ref*{S-thm:budget}} is a constraint internal to quantum
theory, satisfied by every state, so it yields no new inequality of Bell type
(Supplementary Note~\ref{S-sn:aoe:bell}).

\subsection{The refused transfer of the protocol}
\label{S-sn:budget:fr}

The chain of Supplementary Note~\ref{S-sn:protocol:chain} combines four statements, the outcome
$\bar w$ of $\bar W$, the record $z$ of $F$, the record $r$ of $\bar F$ and the
outcome $w$ of $W$. Its three inferences, $\bar w=\ok\Rightarrow z=+\frac12$,
$z=+\frac12\Rightarrow r=\text{tails}$ and $r=\text{tails}\Rightarrow w=\fail$, each
hold in a pairwise joint distribution at the canonical preparation. Chaining
them presupposes one joint distribution of all four statements. In the argument of
Frauchiger and Renner \cite{Frauchiger2018}, assumption (C) composes the
inferences and is applied each time to the same statement. $\bar F$, who holds
$r=\text{tails}$, is certain that $w=\fail$, and this certainty passes to $F$, to
$\bar W$ and to $W$.

The statement $w=\fail$ concerns the register $q_1$. $F$ measures $q_1$ in the
computational basis, so the transfer from $\bar F$ to $F$ crosses a measurement
that is complementary to $\{|\fail\rangle,|\ok\rangle\}$. $\bar W$ measures $q_0$, and $W$
receives the statement before measuring $q_1$, so the other two transfers satisfy
\hyperref[S-crit:support]{Criterion~\ref*{S-crit:support}}. The records that each agent adopts
from its neighbour, $r$ in the transfer to $F$ and $z$ in the transfer to $\bar W$, are
licensed as well. When $\bar F$ prepares the spin on $q_1$ conditionally on the
coin, the controlled-Hadamard gate acts on $q_0$ and fails \hyperref[S-crit:support]{Criterion~\ref*{S-crit:support}}
for $\bar F$'s record. It commutes with the computational-basis record, however,
like the controlled-NOT gate of \hyperref[S-rem:strict]{Remark~\ref*{S-rem:strict}}, so it satisfies
\hyperref[S-crit:defect]{Criterion~\ref*{S-crit:defect}}. $F$'s spin measurement acts on a register disjoint from
$\bar F$'s record, and $\bar W$'s measurement on a register disjoint from $F$'s
record, so both satisfy \hyperref[S-crit:support]{Criterion~\ref*{S-crit:support}}. On both kinds of channel,
\hyperref[S-lem:implications]{Lemma~\ref*{S-lem:implications}} gives $\delta=L=0$, and no sure loss arises.

\begin{sproposition}[The refused transfer and later readings of the records]
\label{S-prop:frimports}
At the canonical preparation, the following holds.
\begin{enumerate}
\item[(i)] The transfer of $w=\fail$ from $\bar F$ to $F$ crosses $F$'s measurement of $q_1$ in the computational basis. Its non-selective channel has $L=\eta=\delta=\frac{1}{2}$ for the rank-one projector $\Pi_{w=\fail}$, and each outcome of $F$ gives $L_{\mathrm{sel}}=\frac{1}{2}$.
\item[(ii)] \hyperref[S-thm:budget]{Theorem~\ref*{S-thm:budget}}(iii) applies to $\Bigl|\psi\bigl(\frac{1}{3}\bigr)\Bigr\rangle$ when $P_1$, $P_2$, $P_3$ and $\Pi$ project onto $\bar w=\ok$, $z=+\frac{1}{2}$, $r=\text{tails}$ and $w=\fail$. The decrements are $\frac{1}{2}$ and $0$, and the price is $\frac{1}{6}\cdot\frac{1}{2}=\frac{1}{12}=P_\psi(\bar w=\ok,w=\ok)$.
\item[(iii)] A second reading of $r$ after $\bar W$'s measurement, or of $z$ after $W$'s, crosses a Hadamard gate $H$ on a register holding a rank-one record. If the outcome is recorded again in that register, the channel has $\delta=\frac{1}{\sqrt{2}}$, and every state that makes the record certain has leakage $L=\eta=\delta^{2}=\frac{1}{2}$.
\end{enumerate}
\end{sproposition}

\begin{proof}
(i) The non-selective measurement is the dephasing channel $\Zd$ of
\hyperref[S-prop:dephasing]{Proposition~\ref*{S-prop:dephasing}}, which is self-adjoint. For
$\Pi=|{+}\rangle\!\langle{+}|$, it gives $\Zd(\Pi)=\frac{\mathbb{I}}{2}$. The operator $\Zd(\Pi)-\Pi$ has
the eigenvalues $\pm\frac{1}{2}$, so $\delta=\frac{1}{2}$, and
$\Pi\bigl(\mathbb{I}-\Zd(\Pi)\bigr)\Pi=\frac{1}{2}\Pi$ gives $\eta=\frac{1}{2}$. The only state of $q_1$ that makes $\Pi$
certain is $|{+}\rangle\!\langle{+}|$, so $L=\eta$. Each outcome leaves a computational-basis
state, whose overlap with $|{+}\rangle$ has the squared modulus $\frac{1}{2}$. (ii) The three inferences
hold with certainty at $a=\frac{1}{3}$ (Supplementary Note~\ref{S-sn:protocol:chain}). The projectors $P_1$ and
$P_3$ act on $q_0$, and $P_2$ and $\Pi$ act on $q_1$, so the required pairs commute. The
states of the transfers are $|1_{\bar L}\fail_L\rangle$, $|1_{\bar L}1_L\rangle$ and $|\ok_{\bar L}1_L\rangle$,
in which $w=\fail$ has the probabilities $1$, $\frac{1}{2}$ and $\frac{1}{2}$.
\hyperref[S-prop:frbranches]{Proposition~\ref*{S-prop:frbranches}}(i) gives $P_\psi(\bar w=\ok)=\frac{1}{6}$ and
$P_\psi(\bar w=\ok,w=\ok)=\frac{1}{12}$. (iii) The coherent measurement in the basis $|{\pm}\rangle$ consists of a Hadamard gate
followed by a computational readout, and that readout is the reading of the
register after the channel. For the record $\Pi=|1\rangle\!\langle1|$, the adjoint gives
$\Lambda^{\dagger}(\Pi)=H\Pi H=|{-}\rangle\!\langle{-}|$, and \hyperref[S-lem:rankone]{Lemma~\ref*{S-lem:rankone}} with
$\bigl|\langle1|{-}\rangle\bigr|^{2}=\frac{1}{2}$ gives $\delta=\frac{1}{\sqrt{2}}$.
\hyperref[S-prop:unitary]{Proposition~\ref*{S-prop:unitary}} with $\bigl|\langle1|H|1\rangle\bigr|^{2}=\frac{1}{2}$ gives
$L=\eta=\frac{1}{2}$ for every $\Pi$-certain state. The record $|0\rangle\!\langle0|$ gives the
same values.
\end{proof}

\begin{scorollary}[Corollary~\ref{cor:minimal} of the main text]
\label{S-cor:minimal}
At the canonical preparation, the transfer of $w=\fail$ from $\bar F$ to $F$ has
$L_{\mathrm{sel}}=\frac{1}{2}$ in both branches and $L=\eta=\delta=\frac{1}{2}$ for the
non-selective measurement. The later transfers of $w=\fail$ have zero decrement,
and the price of the chain is $\frac{1}{6}\cdot\frac{1}{2}=\frac{1}{12}$. A second reading of $r$ after
$\bar W$'s measurement, or of $z$ after $W$'s, has $L=\eta=\frac{1}{2}$ and
$\delta=\frac{1}{\sqrt{2}}$.
\end{scorollary}

\begin{proof}
\hyperref[S-prop:frimports]{Proposition~\ref*{S-prop:frimports}} gives the values. No operation acts on $q_1$ between
$\bar W$'s inference and the reception of the statement by $W$, so the last transfer has
zero decrement as well.
\end{proof}

$F$'s measurement is a perfect readout of the basis complementary to
$\{|\fail\rangle,|\ok\rangle\}$, $\Vis=1$. \hyperref[S-thm:tradeoff]{Theorem~\ref*{S-thm:tradeoff}} then forces the mean leakage of one half in
part (i) for every device that reads $z$ perfectly. The outside observers perform
perfect complementary readouts of the friends' records, which gives the value one
half in part (iii) in the same way. Part (iii) assumes that the outcome is recorded again in the
register. If a superobserver undoes the friend's recording and keeps the outcome
elsewhere, the memory returns to its ready state. The records $r=\text{tails}$
and $z=+\frac{1}{2}$ then leak with $L=1$, as in Supplementary Note~\ref{S-sn:ewfs:context}.

The placement of the Heisenberg cut decides whether $F$'s measurement is a channel
for $w=\fail$. In the description of $\bar F$, $F$'s recording is a unitary interaction
between spin and memory, the statement refers to the laboratory after this
interaction, and it stays certain. $F$ conditions on the outcome $z$ and so places
the cut at its own memory. The right-hand side of \hyperref[S-eq:chainprice]{Eq.~(\ref*{S-eq:chainprice})} is a Born
probability of $\Bigl|\psi\bigl(\frac{1}{3}\bigr)\Bigr\rangle$ in the fully unitary
description and holds for every choice of cut. An
agent who leaves the cut open has both descriptions as candidates, and their cut leakage is $\frac{1}{2}$
(\hyperref[S-prop:cutrobust]{Proposition~\ref*{S-prop:cutrobust}}).

The price is not an instance of the other parts of \hyperref[S-thm:budget]{Theorem~\ref*{S-thm:budget}}. The outcome-conditioned
updates $\rho\mapsto\frac{\mathcal{I}_y(\rho)}{\Tr[\mathcal{I}_y(\rho)]}$ are not CPTP channels, so the
bound $1\leqslant\sum_i\delta_i$ of part (i) does not apply to them. The parallel bound
\hyperref[S-eq:budgetpar]{Eq.~(\ref*{S-eq:budgetpar})} constrains records that entail the
conclusion through a commuting operator inequality $RP\leqslant\Pi$, with $R$
certain in one unconditioned state assignment. The records of the chain fail
this condition, because
$\Pi_{\mathrm{tails}}\Pi_{z=+1/2}=|1_{\bar L}1_L\rangle\!\langle1_{\bar L}1_L|$ is not below
$\Pi_{w=\fail}$. A projector $R$ that commutes with this rank-one product either
contains it, so that $RP=P$, or annihilates it. In the second case,
$R\in\Fcert(\sigma)$ forces $\Tr[\sigma P]=0$, and the bound reduces to $D_1+D_2\geqslant1$. The inferences of the chain hold with certainty only in the branch
states of the agents who draw them, and part (iii) covers this case.

\subsection{Branch-conditioned imports}
\label{S-sn:budget:branch}

The non-selective channels above average over the outcomes of the agents. Each
inference of the chain, however, is drawn in a branch selected by the outcome
of the agent who draws it, and three probability assignments enter its
analysis. The coherent probability $P_\psi(y)$ of an outcome $y$ is its Born
probability on $\Bigl|\psi\bigl(\frac{1}{3}\bigr)\Bigr\rangle$, with every laboratory measured
earlier modelled unitarily, as each agent of the protocol models them. The
record-conditioned probability $p_y(\rho_B)=\Tr\bigl[\mathcal{I}_y(\rho_B)\bigr]$ of
\hyperref[S-prop:selective]{Proposition~\ref*{S-prop:selective}} belongs to a single transfer from a sender $B$ to a
recipient $A$. There, the recipient's selective operation $\mathcal{I}_y$ acts on the
sender's $\Pi_B$-certain conditional state $\rho_B$. The sequential probabilities
$P_{\mathrm{path}}$ and $P_{\mathrm{seq}}$ describe a different physical process, in which all
four measurements collapse the state in turn. The next proposition keeps the
three assignments apart.

\begin{sproposition}[Coherent, record-conditioned and sequential probabilities of the protocol]
\label{S-prop:frbranches}
At the canonical preparation
$\Bigl|\psi\bigl(\frac{1}{3}\bigr)\Bigr\rangle=\frac{1}{\sqrt{3}}\bigl({|0_{\bar L}0_L\rangle+|1_{\bar L}0_L\rangle+|1_{\bar L}1_L\rangle}\bigr)$,
consider the records $\Pi_{\mathrm{tails}}=|1_{\bar L}\rangle\!\langle1_{\bar L}|\otimes\mathbb{I}_L$,
$\Pi_{z=+1/2}=\mathbb{I}_{\bar L}\otimes|1_L\rangle\!\langle1_L|$,
$\Pi_{\bar w=\ok}=|\ok_{\bar L}\rangle\!\langle\ok_{\bar L}|\otimes\mathbb{I}_L$ and
$\Pi_{w=\fail}=\mathbb{I}_{\bar L}\otimes|\fail_L\rangle\!\langle\fail_L|$.
\begin{enumerate}
\item[(i)] Conditioning $\Bigl|\psi\bigl(\frac{1}{3}\bigr)\Bigr\rangle$ on an agent's own outcome gives the
L\"uders states $|1_{\bar L}\fail_L\rangle$, $|1_{\bar L}1_L\rangle$, $|\ok_{\bar L}1_L\rangle$ and
$|\ok_{\bar L}\ok_L\rangle$, with the coherent probabilities $P_\psi(r=\text{tails})=\frac{2}{3}$,
$P_\psi\bigl({z=+\frac{1}{2}}\bigr)=\frac{1}{3}$, $P_\psi(\bar w=\ok)=\frac{1}{6}$ and
$P_\psi(\bar w=\ok,w=\ok)=\frac{1}{12}$. The value of $P_\psi(\bar w=\ok)$ rests on the
cancellation of the components $|0_{\bar L}0_L\rangle$ and $|1_{\bar L}0_L\rangle$, which also
gives $P_\psi\bigl({\bar w=\ok,z=-\frac{1}{2}}\bigr)=0$.
\item[(ii)] Under sequential projective collapse at all four measurements, the
single trajectory with the outcomes $r=\text{tails}$, $z=+\frac{1}{2}$, $\bar w=\ok$ and $w=\ok$ has the path probability
$P_{\mathrm{path}}=\frac{2}{3}\bigl(\frac{1}{2}\bigr)^{3}=\frac{1}{12}$, which equals $P_\psi(\bar w=\ok,w=\ok)$
numerically. Summing over the earlier outcomes $(r,z)$ removes the interference
of (i) and gives the marginals $P_{\mathrm{seq}}(\bar w=\ok,w=\ok)=\frac{1}{4}$ and
$P_{\mathrm{seq}}\bigl({\bar w=\ok,z=-\frac{1}{2}}\bigr)=\frac{1}{3}$, to which each coin value contributes
$\frac{1}{6}$.
\item[(iii)] Each pairwise transfer of the chain applies the recipient's selective
L\"uders map to the sender's $\Pi_B$-certain conditional state, with the
record-conditioned probabilities and selective leakages of \hyperref[S-tab:frbranches]{Table~\ref*{S-tab:frbranches}}.
Every branch that the chain uses has $p_y(\rho_B)=\frac{1}{2}$. In each transfer, the
proposition on the unmeasured register keeps $L_{\mathrm{sel}}=0$, whereas the
proposition on the measured register has $L_{\mathrm{sel}}=\frac{1}{2}$. In the transfer
from $\bar F$ to $F$, the latter is the statement $w=\fail$ that the chain passes on.
\item[(iv)] In the state $|1_{\bar L}\fail_L\rangle$ of $\bar F$, conditioned solely on
$r=\text{tails}$, the direct outcome $w=\ok$ has $p_{w=\ok}(\rho_B)=0$. Only after the
selective outcome $z=+\frac{1}{2}$ of $F$, which already incurs $L_{\mathrm{sel}}=\frac{1}{2}$ on
$\Pi_{w=\fail}$, does $w=\ok$ acquire the conditional probability $\frac{1}{2}$. The terminal
state $|\ok_{\bar L}\ok_L\rangle$ of $W$ gives $\Pi_{w=\fail}$ the deficit
$1-\bigl|\langle\fail_L|\ok_L\rangle\bigr|^{2}=1$.
\end{enumerate}
\end{sproposition}

\begin{table*}[htbp]
\centering
\caption{Pairwise selective transfers of the protocol at $a=\frac{1}{3}$. Each row
applies the recipient's selective L\"uders map $\mathcal{I}_y$ to the sender's
$\Pi_B$-certain state $\rho_B$. The record-conditioned probability
$p_y(\rho_B)=\Tr\bigl[\mathcal{I}_y(\rho_B)\bigr]$ enters \hyperref[S-prop:selective]{Proposition~\ref*{S-prop:selective}}, and the
coherent global probability $P_\psi(y)$ on $\Bigl|\psi\bigl(\frac{1}{3}\bigr)\Bigr\rangle$ is listed for
comparison. The normalised output state is $\rho_{A\mid y}=\frac{\mathcal{I}_y(\rho_B)}{p_y(\rho_B)}$, and
the selective leakage is $L_{\mathrm{sel}}=1-\Tr[\rho_{A\mid y}\Pi_B]$. Superscripts mark the
probability of the terminal branch $(\bar w,w)=(\ok,\ok)$ (a), a branch that is
impossible in $\rho_B$, so that no output state is defined (b), the deficit of
$\Pi_{w=\fail}$ in the terminal state $|\ok_{\bar L}\ok_L\rangle$ (c), and a sender state that
does not make $\Pi_B$ certain, so that the entry is the decrement (d).}
\label{S-tab:frbranches}
\small
\setlength{\tabcolsep}{5pt}
\begin{ruledtabular}
\begin{tabular}{lcccccc}
\begin{tabular}[b]{@{}l@{}}Transfer $B\to A$,\\ proposition $\Pi_B$\end{tabular} & \begin{tabular}[b]{@{}c@{}}Sender\\ state $\rho_B$\end{tabular} & \begin{tabular}[b]{@{}c@{}}Selective\\ map $\mathcal{I}_y$\end{tabular} & $p_y(\rho_B)$ & $P_\psi(y)$ & \begin{tabular}[b]{@{}c@{}}Output\\ state $\rho_{A\mid y}$\end{tabular} & $L_{\mathrm{sel}}$ \\
\hline
$\bar F\to F$, $\Pi_{\mathrm{tails}}$ & $|1_{\bar L}\fail_L\rangle$ & $\mathcal{I}_{z=+1/2}$ & $\frac{1}{2}$ & $\frac{1}{3}$ & $|1_{\bar L}1_L\rangle$ & $0$ \\[2pt]
$\bar F\to F$, $\Pi_{w=\fail}$ & $|1_{\bar L}\fail_L\rangle$ & $\mathcal{I}_{z=+1/2}$ & $\frac{1}{2}$ & $\frac{1}{3}$ & $|1_{\bar L}1_L\rangle$ & $\frac{1}{2}$ \\[2pt]
$F\to\bar W$, $\Pi_{z=+1/2}$ & $|1_{\bar L}1_L\rangle$ & $\mathcal{I}_{\bar w=\ok}$ & $\frac{1}{2}$ & $\frac{1}{6}$ & $|\ok_{\bar L}1_L\rangle$ & $0$ \\[2pt]
$F\to\bar W$, $\Pi_{\mathrm{tails}}$ & $|1_{\bar L}1_L\rangle$ & $\mathcal{I}_{\bar w=\ok}$ & $\frac{1}{2}$ & $\frac{1}{6}$ & $|\ok_{\bar L}1_L\rangle$ & $\frac{1}{2}$ \\[2pt]
$F\to\bar W$, $\Pi_{w=\fail}$ & $|1_{\bar L}1_L\rangle$ & $\mathcal{I}_{\bar w=\ok}$ & $\frac{1}{2}$ & $\frac{1}{6}$ & $|\ok_{\bar L}1_L\rangle$ & $0$\textsuperscript{d} \\[2pt]
$\bar W\to W$, $\Pi_{w=\fail}$ & $|\ok_{\bar L}1_L\rangle$ & none & $1$ & $\frac{1}{6}$ & $|\ok_{\bar L}1_L\rangle$ & $0$\textsuperscript{d} \\[2pt]
$\bar W\to W$, $\Pi_{\bar w=\ok}$ & $|\ok_{\bar L}1_L\rangle$ & $\mathcal{I}_{w=\ok}$ & $\frac{1}{2}$ & $\frac{1}{12}$\textsuperscript{a} & $|\ok_{\bar L}\ok_L\rangle$ & $0$ \\[2pt]
$\bar W\to W$, $\Pi_{z=+1/2}$ & $|\ok_{\bar L}1_L\rangle$ & $\mathcal{I}_{w=\ok}$ & $\frac{1}{2}$ & $\frac{1}{12}$\textsuperscript{a} & $|\ok_{\bar L}\ok_L\rangle$ & $\frac{1}{2}$ \\[2pt]
$\bar F\to W$ (direct), $\Pi_{w=\fail}$ & $|1_{\bar L}\fail_L\rangle$ & $\mathcal{I}_{w=\ok}$ & $0$ & $\frac{1}{12}$\textsuperscript{a} & none\textsuperscript{b} & $1$\textsuperscript{c} \\
\end{tabular}
\end{ruledtabular}
\end{table*}

\begin{proof}
Write $|\fail\rangle=|{+}\rangle$ and $|\ok\rangle=|{-}\rangle$ on either laboratory. (i) Conditioning
$\Bigl|\psi\bigl(\frac{1}{3}\bigr)\Bigr\rangle$ on $r=\text{tails}$ keeps
$|1_{\bar L}0_L\rangle+|1_{\bar L}1_L\rangle$, of total weight $\frac{2}{3}$, which normalises to
$|1_{\bar L}\fail_L\rangle$. Conditioning on $z=+\frac{1}{2}$ keeps $|1_{\bar L}1_L\rangle$, of weight
$\frac{1}{3}$. The projection onto $\bar w=\ok$ gives
$\Bigl\langle\ok_{\bar L}\Big|\psi\bigl(\frac{1}{3}\bigr)\Bigr\rangle=-\frac{1}{\sqrt{6}}|1_L\rangle$, because the
components $|0_{\bar L}0_L\rangle$ and $|1_{\bar L}0_L\rangle$ contribute $\pm\frac{1}{\sqrt{6}}|0_L\rangle$ and
cancel. Hence $P_\psi(\bar w=\ok)=\frac{1}{6}$ and
$P_\psi\bigl({\bar w=\ok,z=-\frac{1}{2}}\bigr)=0$. The further projection onto $w=\ok$ multiplies the
amplitude by $\langle\ok|1\rangle=-\frac{1}{\sqrt{2}}$, which leaves the weight $\frac{1}{12}$ and the
state $|\ok_{\bar L}\ok_L\rangle$. (ii) Under sequential collapse, the records $r$ and $z$
leave the states $|0_{\bar L}0_L\rangle$, $|1_{\bar L}0_L\rangle$ and $|1_{\bar L}1_L\rangle$ with weight
$\frac{1}{3}$ each. A later measurement in the basis $|{\pm}\rangle$ returns $\ok$ with
probability $\frac{1}{2}$ on each of them. The trajectory therefore has
$P_{\mathrm{path}}=\frac{2}{3}\cdot\frac{1}{2}\cdot\frac{1}{2}\cdot\frac{1}{2}=\frac{1}{12}$, and the marginals are
$P_{\mathrm{seq}}(\ok,\ok)=\frac{1}{4}$ and
$P_{\mathrm{seq}}\bigl({\bar w=\ok,z=-\frac{1}{2}}\bigr)=\frac{1}{3}\cdot\frac{1}{2}+\frac{1}{3}\cdot\frac{1}{2}=\frac{1}{3}$. (iii) The
projection of $|1_{\bar L}\fail_L\rangle$ onto $|1_L\rangle$ has weight
$\bigl|\langle1|\fail\rangle\bigr|^{2}=\frac{1}{2}$ and leaves $|1_{\bar L}1_L\rangle$. The projection of
$|1_{\bar L}1_L\rangle$ onto $|\ok_{\bar L}\rangle$ has weight $\bigl|\langle\ok|1\rangle\bigr|^{2}=\frac{1}{2}$ and
leaves $|\ok_{\bar L}1_L\rangle$, and the projection of $|\ok_{\bar L}1_L\rangle$ onto $|\ok_L\rangle$ has
weight $\frac{1}{2}$ and leaves $|\ok_{\bar L}\ok_L\rangle$. Each map leaves the unmeasured
register unchanged, and on the measured register the selective leakages follow
from $\bigl|\langle1|\fail\rangle\bigr|^{2}=\bigl|\langle1|\ok\rangle\bigr|^{2}=\frac{1}{2}$. (iv) Since
$\langle\ok|\fail\rangle=0$, the projection of $|1_{\bar L}\fail_L\rangle$ onto $|\ok_L\rangle$ vanishes,
and $P_\psi(w=\ok)=\frac{1}{6}$ comes from the heads component $|0_{\bar L}0_L\rangle$ alone.
After the outcome $z=+\frac{1}{2}$, the state $|1_{\bar L}1_L\rangle$ gives $w=\ok$ the probability
$\bigl|\langle\ok|1\rangle\bigr|^{2}=\frac{1}{2}$. The terminal state gives
$\Tr\bigl[|\ok_{\bar L}\ok_L\rangle\!\langle\ok_{\bar L}\ok_L|\,\Pi_{w=\fail}\bigr]=\bigl|\langle\fail|\ok\rangle\bigr|^{2}=0$.
\end{proof}

The three assignments weight different events. The coherent probabilities
$P_\psi(y)$ weight the branches of the chain as the agents of the protocol
predict them, and they fix the rate $\frac{1}{12}$ at which the contradiction is
observed. For the single trajectory, the path probability of the sequential process takes the same
value. Its marginals $P_{\mathrm{seq}}$ differ, because
sequential collapse removes the interference on which the chain relies. The
record-conditioned probabilities $p_y(\rho_B)=\frac{1}{2}$ weight the branches of a
single transfer, and \hyperref[S-prop:selective]{Proposition~\ref*{S-prop:selective}} combines them with the selective
leakages. In the transfer from $\bar F$ to $F$, the record $r=\text{tails}$ is
licensed, because the outcome of $F$ selects the component in which the coin
showed tails. The prediction $w=\fail$ is refused there, because the projection
of $F$ onto $|1_L\rangle$ destroys the superposition
$|\fail_L\rangle=\frac{1}{\sqrt{2}}\bigl({|0_L\rangle+|1_L\rangle}\bigr)$ that made it certain. In the
transfer from $F$ to $\bar W$, the deduction
$z=+\frac{1}{2}$ is licensed and the coin record is refused. For the coin record in the state $|1_{\bar L}1_L\rangle$, the
non-selective measurement of $\bar W$ gives the leakage $\frac{1}{2}$, the mean of its
two branch leakages (\hyperref[S-eq:lseldecomp]{Eq.~(\ref*{S-eq:lseldecomp})}). In the transfer from $\bar W$ to $W$,
the outcome $\bar w=\ok$ is licensed and the deduction $z=+\frac{1}{2}$ is refused. A
direct transfer of $w=\fail$ from $\bar F$ to $W$ cannot be evaluated in the branch
of $W$, which has probability zero in the state of $\bar F$. The terminal state of
the chain contradicts the prediction with certainty.

The chain needs neither the coin record at $\bar W$ nor the record $z$ at $W$, since it
passes on the statement $w=\fail$. An alternative route, on which $\bar W$ imports
$r=\text{tails}$ from $F$ and infers $w=\fail$ from it, fails as well, because that import crosses
$\bar W$'s own measurement of $q_0$ and leaks one half. \hyperref[S-sn:crit]{Criterion~\ref*{S-sn:crit}}
therefore declines the paradoxical transfer in the branch-conditioned
description as well as in the non-selective one, and \hyperref[S-thm:filter]{Theorem~\ref*{S-thm:filter}} holds
in every branch state separately. The Frauchiger--Renner deduction is valid under unrestricted (C), and the criterion replaces
that unrestricted transfer by a channel-relative admissibility rule.

\subsection{Post-selection}
\label{S-sn:budget:post}

\begin{sproposition}[Post-selected deficits]
\label{S-prop:postselect}
Let an instrument $\{\Lambda_k\}$ with $\sum_k\Lambda_k=\Lambda$ act on $\rho_B$, and let
outcome $k$ occur with probability $p_k=\Tr\bigl[\Lambda_k(\rho_B)\bigr]>0$. Conditional on
$k$, every proposition $\Pi\geqslant\Pi_B$ satisfies
\begin{equation}
\frac{\Tr\bigl[\Lambda_k(\rho_B)\Pi\bigr]}{p_k}\;\geqslant\;1-\frac{D(\rho_B)}{p_k},
\label{S-eq:postselect}
\end{equation}
and the bound cannot be improved in general. Post-selection on an outcome of
probability $p_k$ thus multiplies the deficit by up to $\frac{1}{p_k}$.
\end{sproposition}

\begin{proof}
Every branch is completely positive, so
\begin{equation*}
\Tr\bigl[\Lambda_k(\rho_B)(\mathbb{I}-\Pi)\bigr]\leqslant\Tr\bigl[\Lambda_k(\rho_B)(\mathbb{I}-\Pi_B)\bigr]\leqslant
\sum_j\Tr\bigl[\Lambda_j(\rho_B)(\mathbb{I}-\Pi_B)\bigr]=D(\rho_B),
\end{equation*}
and dividing by $p_k$ gives \hyperref[S-eq:postselect]{Eq.~(\ref*{S-eq:postselect})}. For equality, let $\Lambda$ be the identity channel,
decomposed into the instrument with branches $\Pi_B\cdot\Pi_B$ and
$(\mathbb{I}-\Pi_B)\cdot(\mathbb{I}-\Pi_B)$, and take $\Pi=\Pi_B$. The second branch has
probability $D(\rho_B)$ and conditional deficit $1=\frac{D(\rho_B)}{p_k}$.
\end{proof}

\begin{sproposition}[Tilted Hardy family]
\label{S-prop:hardy}
For $\theta\in\bigl(0,\frac{\pi}{4}\bigr]$, let
\begin{equation}
|\psi_\theta\rangle=\frac{\cot\theta\cos\theta\,|00\rangle+\cos\theta\,|10\rangle+\sin\theta\,|11\rangle}{N_\theta},
\qquad N_\theta=\sqrt{\cot^{2}\theta\cos^{2}\theta+1},
\label{S-eq:hardy}
\end{equation}
and let both outside observers measure with
$U_\theta=\begin{psmallmatrix}\cos\theta&\sin\theta\\ \sin\theta&-\cos\theta\end{psmallmatrix}$,
whose outcome $\ok$ corresponds to $U_\theta^{\dagger}|1\rangle=\sin\theta\,|0\rangle-\cos\theta\,|1\rangle$.
\begin{enumerate}
\item[(i)] The three inferences of the chain hold with certainty,
\begin{equation*}
P\left(\bar w=\ok,\;z=-\frac{1}{2}\right)=P\left(z=+\frac{1}{2},\;r=\text{heads}\right)=P(r=\text{tails},\;w=\ok)=0.
\end{equation*}
\item[(ii)] The paradoxical outcome has probability $p_{\ok\ok}(\theta)=\frac{\sin^{2}\theta\cos^{4}\theta}{N_\theta^{2}}>0$, and $P(w=\ok\,|\,\bar w=\ok)=\cos^{2}\theta$.
\item[(iii)] The transfer of $w=\fail$ from $\bar F$ to $F$ has the selective leakage $\cos^{2}\theta$ in the branch $z=+\frac{1}{2}$, which has probability $\sin^{2}\theta$ in the state of $\bar F$, and $\sin^{2}\theta$ in the branch $z=-\frac{1}{2}$. Its non-selective channel has $L=\eta=2\sin^{2}\theta\cos^{2}\theta$ and $\delta=\sin\theta\cos\theta$.
\item[(iv)] The chain has the decrements $\cos^{2}\theta$ and $0$, so $L_{\mathrm{chain}}=\cos^{2}\theta$, and its price is $p_{\ok\ok}(\theta)$.
\item[(v)] A second reading of $r$ after $\bar W$'s measurement, or of $z$ after $W$'s, recorded again in its register, has $L=\sin^{2}\theta$ and $\delta=\sin\theta$.
\end{enumerate}
At $\theta=\frac{\pi}{4}$, the family reduces to the canonical protocol.
\end{sproposition}

\begin{proof}
Write $c=\cos\theta$ and $s=\sin\theta$, so that $\ok=s|0\rangle-c|1\rangle$ and
$N_\theta|\psi_\theta\rangle=\frac{c^{2}}{s}|00\rangle+c|10\rangle+s|11\rangle$. (i) The amplitude of
$\ok$ on $q_0$ with $q_1=|0\rangle$ is proportional to $s\frac{c^{2}}{s}-c\cdot c=0$, and the
state has no $|01\rangle$ component. The amplitude of $q_0=|1\rangle$ with $\ok$ on
$q_1$ is proportional to $c\,s-s\,c=0$. (ii) The amplitude of $\ok\otimes\ok$ is
$\frac{1}{N_\theta}\bigl({s^{2}\frac{c^{2}}{s}-cs\cdot c+c^{2}s}\bigr)=\frac{sc^{2}}{N_\theta}$. Given $\bar w=\ok$,
part (i) leaves $q_1$ in $|1\rangle$, so $P(w=\ok\,|\,\bar w=\ok)=\bigl|\langle\ok|1\rangle\bigr|^{2}=c^{2}$.
(iii) The outcome $r=\text{tails}$ leaves $q_1$ in $|\fail\rangle=c|0\rangle+s|1\rangle$. The outcome
$z=+\frac{1}{2}$ has probability $s^{2}$ and leaves $|1\rangle$, in which $w=\fail$ has probability $s^{2}$. The
outcome $z=-\frac{1}{2}$ has probability $c^{2}$ and leaves $|0\rangle$, in which $w=\fail$ has probability $c^{2}$. The mean
leakage is $2s^{2}c^{2}$, which equals $\eta$ because $\Pi_{w=\fail}$ has rank one. The operator
$\Zd(\Pi_{w=\fail})-\Pi_{w=\fail}$ has zero diagonal and the off-diagonal entries $-sc$, so $\delta=sc$.
(iv) By (i), \hyperref[S-thm:budget]{Theorem~\ref*{S-thm:budget}}(iii) applies. The states of the transfers are $|1\rangle|\fail\rangle$,
$|1\rangle|1\rangle$ and $|\ok\rangle|1\rangle$, in which $w=\fail$ has the probabilities $1$, $s^{2}$ and $s^{2}$, and
(ii) gives the price.
(v) $U_\theta$ is a reflection with $\bigl|\langle b|U_\theta|b\rangle\bigr|^{2}=c^{2}$ for $b=0,1$, so
\hyperref[S-prop:unitary]{Proposition~\ref*{S-prop:unitary}} gives $L=1-c^{2}=s^{2}$ and $\delta=s$. At $\theta=\frac{\pi}{4}$,
all three amplitudes equal $\frac{1}{\sqrt3}$ and $U_\theta=H$.
\end{proof}

At $\theta=15^{\circ}$, $p_{\ok\ok}=0.00417$, and the trigger $\bar w=\ok$ has probability
$\frac{s^{2}c^{2}}{N_\theta^{2}}=0.0045$. The transfer from $\bar F$ to $F$ leaks $0.933$ in the branch that the
chain uses and only $0.125$ on average, because this branch has probability $0.067$
in the state of $\bar F$. The later readings of $r$ and $z$, which the chain does not use,
leak $0.067$ each. As $\theta\to0$, the average leakage vanishes as $2\theta^{2}$ and
$p_{\ok\ok}$ as $\theta^{4}$, while the loss in the used branch tends to one. A
criterion that tolerated a fixed average leakage would therefore admit a chain
for small enough $\theta$. The conclusion $w=\fail$ of that chain is false with
probability $\cos^{2}\theta$ in the rounds selected by $\bar w=\ok$. A tolerance
$\epsilon<\frac{1}{2}$ on each selective branch refuses the chain for every $\theta$, since
$\cos^{2}\theta\geqslant\frac{1}{2}$, and \hyperref[S-sn:crit]{Criterion~\ref*{S-sn:crit}} refuses it without tolerance. The unconditional
budget of \hyperref[S-thm:budget]{Theorem~\ref*{S-thm:budget}}(ii) applies whenever no outcome is post-selected. Walleghem et
al.\ construct a GHZ--Mermin version of the Frauchiger--Renner paradox that
requires neither post-selection nor reasoning by quantum-modelled observers \cite{Walleghem2026GHZ}. Where imported records in such scenarios entail the conclusion
through the commuting operator inequality $RP\leqslant\Pi$ of \hyperref[S-thm:budget]{Theorem~\ref*{S-thm:budget}}(ii),
the multi-record bound \hyperref[S-eq:budgetpar]{Eq.~(\ref*{S-eq:budgetpar})} forces the imported leakages to
satisfy $\sum_iL_i\geqslant1$. The next proposition works out this case for three friends.

\begin{sproposition}[A GHZ--Mermin chain without post-selection]
\label{S-prop:ghz}
Let three qubits be prepared in $\frac{1}{\sqrt2}\bigl(|000\rangle+|111\rangle\bigr)$, so that $X_1X_2X_3=+1$ and
$X_iY_jY_k=-1$ hold with certainty for $\{i,j,k\}=\{1,2,3\}$. Friend $i$ measures $Y_i$ and records the
value $y_i=\pm1$ in a memory $M_i$ with a separate ready state. Superobserver $i$ reverses this
recording, measures $X_i$ and writes the value $x_i=\pm1$ into a register $W_i$ with its own ready
state. Let every recording be unitary, and let $\sigma$ be the state after all three superobservers
have acted. For a triple $(y_1,y_2,y_3)$, let $\Pi_i$ project onto the value $y_i$ of $M_i$, and let
$P=\Pi_1\Pi_2\Pi_3$. Let $R$ project onto the configurations in which $x_i=-y_jy_k$ for every $i$ for which
$W_i$, $M_j$ and $M_k$ all hold values. Let $\Pi'$ project onto recorded values with $x_1x_2x_3=+1$, and
let $\Pi=\mathbb{I}-\Pi'$.
\begin{enumerate}
\item[(i)] $R$ is certain after every step of the protocol, in whichever order the superobservers act, and $\Pi'$ is certain in $\sigma$.
\item[(ii)] $R$ commutes with $P$, and $RP\leqslant\Pi$ for every triple, although $P$ itself is not below $\Pi$.
\item[(iii)] \hyperref[S-thm:budget]{Theorem~\ref*{S-thm:budget}}(ii) therefore gives $1\leqslant D_1+D_2+D_3$ for every triple. In the protocol, $D_1=D_2=D_3=1$.
\end{enumerate}
\end{sproposition}

\begin{proof}
(i) After the superobservers in a set $A$ have acted, the memories $M_i$ with $i\in A$ are in their ready
states, and only the registers $W_i$ with $i\in A$ hold values. The relation for $i$ compares three
values only if $A=\{i\}$. In this case, $x_i$, $y_j$ and $y_k$ are the outcomes of the commuting
observables $X_i$, $Y_j$ and $Y_k$, whose product is $-1$. For every other $A$, $R$ imposes no
condition. In $\sigma$, the registers hold the outcomes of $X_1$, $X_2$ and $X_3$, whose product is
$+1$. (ii) All projectors are diagonal in the values of the memories and registers. On the range
of $RP$, either some register holds no value, or
$x_1x_2x_3=(-y_2y_3)(-y_1y_3)(-y_1y_2)=-1$. Both cases lie in the range of $\Pi$. The given triple together
with $x_1=x_2=x_3=+1$ lies in the range of $P$ and not in that of $\Pi$. (iii) $R$ and $\Pi'$ are certain in
$\sigma$, so $D'=0$ in \hyperref[S-eq:budgetpar]{Eq.~(\ref*{S-eq:budgetpar})}. The reversal leaves $M_i$ in its ready state, which
is orthogonal to both recorded values, so $D_i=1$.
\end{proof}

The observables are those of the paradox of Walleghem et al. Each value $y_j$ enters
two of the three relations $x_i=-y_jy_k$, which together imply $x_1x_2x_3=-1$. They can be combined
only if all three records persist in the state in which all three values $x_i$ exist. The bound prices
this demand at one unit of leakage at least, and the reversals exceed it, since they erase every
record. No outcome is selected, because the statement holds for each of the eight equally likely
triples.

\subsection{The inference budget of a device}
\label{S-sn:budget:device}

On a noisy processor, the defect of a channel does not vanish, because noise
disturbs every register. Certainty transfer with zero leakage is then
unavailable, and the
operational question is how many successive imports remain consistent when
each transferred proposition receives the conservative confidence of
\hyperref[S-sn:crit]{Criterion~\ref*{S-sn:crit}}. By \hyperref[S-thm:budget]{Theorem~\ref*{S-thm:budget}}, a contradiction with a directly observed
outcome requires the accumulated decrements to reach one.

\begin{scorollary}[Inference budget]
\label{S-cor:budget}
Under per-register depolarising noise of strength $p$, the defect of a
rank-one record is $\delta_{\mathcal{N}}=\frac{p}{2}$. A chain of $N$ such imports cannot
produce an unconditional contradiction when $\frac{Np}{2}<1$, and the largest such
$N$ is
\begin{equation}
N_{\mathrm{safe}}=\left\lceil\frac{2}{p}\right\rceil-1 .
\label{S-eq:nsafe}
\end{equation}
\end{scorollary}

\begin{proof}
The depolarising map
$\mathcal{D}(\rho)=(1-p)\rho+p\Tr[\rho]\,\frac{\mathbb{I}}{2}$ has the adjoint
$\mathcal{D}^{\dagger}(X)=(1-p)X+p\Tr[X]\,\frac{\mathbb{I}}{2}$. For a rank-one projector,
$\mathcal{D}^{\dagger}(\Pi)-\Pi=p\bigl({\frac{\mathbb{I}}{2}-\Pi}\bigr)$, whose eigenvalues are $\pm\frac{p}{2}$,
so $\delta_{\mathcal{N}}=\frac{p}{2}$. By \hyperref[S-thm:budget]{Theorem~\ref*{S-thm:budget}}(i), a contradiction requires
$1=\sum_i\Delta_i\leqslant\frac{Np}{2}$, which $\frac{Np}{2}<1$ excludes. At $\frac{Np}{2}=1$
the bound no longer excludes a contradiction, so the largest admissible
integer is $\bigl\lceil\frac{2}{p}\bigr\rceil-1$.
\end{proof}

The certificate is sufficient and conservative, and it applies when each
import or re-encoding contributes the defect $\frac{p}{2}$. If a single record is
instead left to depolarise for $N$ steps, its leakage telescopes to
$\frac{1}{2}\bigl({1-(1-p)^{N}}\bigr)<\frac{1}{2}$ for every $N$. The intermediate states are then no
longer certain, and their decrements shrink.

\begin{sproposition}[Attribution of the defect on noisy hardware]
\label{S-prop:attribution}
Let the channel realised on a processor be $\Lambda_{\mathrm{tot}}=\mathcal{N}\circ\Lambda_{\mathrm{ag}}$,
where $\Lambda_{\mathrm{ag}}$ is the agent's intended operation and $\mathcal{N}$ the noise of
the apparatus. Let $\delta_{\mathrm{tot}}$, $\delta_{\mathrm{ag}}$ and $\delta_{\mathcal{N}}$ be their
defects for a record $\Pi$. Then
\begin{equation}
\bigl|\delta_{\mathrm{tot}}-\delta_{\mathrm{ag}}\bigr|\leqslant\delta_{\mathcal{N}}.
\end{equation}
\end{sproposition}
\begin{proof}
The adjoint of the composition is $\Lambda_{\mathrm{tot}}^{\dagger}=\Lambda_{\mathrm{ag}}^{\dagger}\circ\mathcal{N}^{\dagger}$,
so $\Lambda_{\mathrm{tot}}^{\dagger}(\Pi)-\Pi=\Lambda_{\mathrm{ag}}^{\dagger}\bigl({\mathcal{N}^{\dagger}(\Pi)-\Pi}\bigr)+\bigl({\Lambda_{\mathrm{ag}}^{\dagger}(\Pi)-\Pi}\bigr)$.
The map $\Lambda_{\mathrm{ag}}^{\dagger}$ is positive and unital, hence a contraction in the
operator norm by the Russo--Dye theorem \cite{Paulsen2002}. The triangle
inequality gives $\delta_{\mathrm{tot}}\leqslant\delta_{\mathcal{N}}+\delta_{\mathrm{ag}}$, and rearranging the
same decomposition gives $\delta_{\mathrm{ag}}\leqslant\delta_{\mathrm{tot}}+\delta_{\mathcal{N}}$.
\end{proof}

\section{Self-imports across time, networks of agents and complexity}
\label{S-sn:networks}

A usable criterion must license the reasoning of an agent who imports its own earlier
records, cope with conflicting sources and remain tractable for long chains of agents. The
first two demands reduce to the filter of Supplementary Note~\ref{S-sn:consistency}. The
third depends on the task: the leakage of a given state can be estimated efficiently,
certifying a channel for every state is $\mathrm{QMA}$-complete, and the decrements of a
chain add up and can be measured channel by channel.

\subsection{An agent reasoning over time}
\label{S-sn:networks:time}

An agent reasoning over several time steps forms a network of successive
selves, each of which imports the records of its predecessors. The record is
then the agent's memory, and the channel comprises the physical operations
between the two times. \hyperref[S-thm:filter]{Theorem~\ref*{S-thm:filter}} concerns the state at one moment, so
two further properties extend it to reasoning over time.

\begin{sproposition}[Reasoning across time]
\label{S-prop:time}
Let agent $A$ establish the statement $\Pi_1$ at time $t_1$ with the state
assignment $\rho_1$. At time $t_2$, while retaining $\Pi_1$, let $A$ establish the
statement $\Pi_2$ with the state assignment $\rho_2$. Then $\Pi_1$ and $\Pi_2$ both lie in the
filter $\Fcert(\rho_2)$ and are not orthogonal.
\end{sproposition}

\begin{proof}
Retaining $\Pi_1$ is a self-import from $A$'s memory across the interval.
\hyperref[S-sn:crit]{Criterion~\ref*{S-sn:crit}} licenses it if and only if $\Tr[\rho_2\Pi_1]=1$, so both
statements lie in $\Fcert(\rho_2)$, and \hyperref[S-thm:filter]{Theorem~\ref*{S-thm:filter}} applies.
\end{proof}

\begin{sproposition}[Reasoning from several sources]
\label{S-prop:sources}
Let $A$ import statements from several agents whose records are mutually
inconsistent. All licensed imports lie in $\Fcert(\rho_A)$ and are pairwise
non-orthogonal.
\end{sproposition}

\begin{proof}
An import is licensed if and only if $A$'s own state assignment makes it
certain, which places every accepted statement in $\Fcert(\rho_A)$, whatever its
origin.
\end{proof}

The criterion is applied to the memory register that holds the record. Suppose that an
agent measures a system, stores the outcome in a separate memory register and
later acts only on the system. The later operation then satisfies
\hyperref[S-crit:support]{Criterion~\ref*{S-crit:support}} for the memory record $\mathbb{I}\otimes|1\rangle\!\langle1|$, and
\hyperref[S-lem:implications]{Lemma~\ref*{S-lem:implications}} gives $\delta=0$, so the agent retains the result. If
the outcome is encoded only in the system register and a Hadamard gate later
rotates that register, \hyperref[S-lem:rankone]{Lemma~\ref*{S-lem:rankone}} gives $\delta=\frac{1}{\sqrt{2}}$. The outcome
is then no longer certain in the rotated register, and its unadjusted import is
rightly declined. Storage in a memory register on which no later operation acts
preserves access across time. A superobserver who rotates the memory
itself also produces $\delta=\frac{1}{\sqrt{2}}$, which is the mechanism of the
protocol.

\subsection{Complexity of certification}
\label{S-sn:networks:complexity}

The state-dependent leakage and the channel-wide quantities $\eta$ and $\delta$
differ in their computational cost. In the following theorem, the record and
the channel are given by polynomial-size quantum circuits. A channel that is not
unitary is given by a polynomial-size Stinespring dilation with ancillas in a
fixed state. The record is a projector of the form
$W^{\dagger}\bigl({|0\rangle\!\langle0|^{\otimes m}\otimes\mathbb{I}}\bigr)W$ for a polynomial-size circuit $W$, so
that it can be measured efficiently.

\begin{stheorem}[Theorem~\ref{thm:complexity} of the main text]
\label{S-thm:complexity}
\begin{enumerate}
\item[(i)] Let $\rho_B$ be an efficiently preparable state that makes the record certain. Deciding whether $L(\rho_B)\geqslant b$ or $L(\rho_B)\leqslant a$, with $b-a\geqslant\frac{1}{\mathrm{poly}}$, is $\mathrm{BQP}$-complete.
\item[(ii)] Deciding whether $\eta\geqslant b$ or $\eta\leqslant a$, and whether $\delta\geqslant b$ or $\delta\leqslant a$, is in $\mathrm{QMA}$ whenever $b-a\geqslant\frac{1}{\mathrm{poly}}$, for general CPTP channels. The instances $(b,a)=(1-\epsilon,2\epsilon)$ for $\eta$ and $(b,a)=\bigl(\sqrt{1-\epsilon},\sqrt{2\epsilon}\bigr)$ for $\delta$, with $\epsilon=\frac{1}{10}$, are $\mathrm{QMA}$-hard already for unitary channels. These two promise problems are therefore $\mathrm{QMA}$-complete, both for unitary channels and for general CPTP channels.
\item[(iii)] Let $\rho_B$ be as in (i), and let all circuits use a fixed gate set that has algebraic amplitudes and contains the Hadamard and Toffoli gates. Deciding whether $L(\rho_B)=0$ is $\mathrm{coNQP}$-complete, where $\mathrm{coNQP}$ is the complement of the class $\mathrm{NQP}$ of problems decided by a non-zero acceptance probability of a quantum circuit. It is therefore hard for the polynomial hierarchy under randomised reductions \cite{Fenner1999}.
\end{enumerate}
\end{stheorem}

\begin{proof}
\emph{(i), membership.} Prepare $\rho_B$, run the circuit of the channel and measure
$\Pi_B$. The outcome in which the record is absent has probability $L(\rho_B)$,
so $O\bigl({(b-a)^{-2}}\bigr)$ repetitions decide the promise with bounded error by
Hoeffding's inequality \cite{Hoeffding1963}. \emph{(i), hardness.} For a circuit
$C$ that decides a language in $\mathrm{BQP}$ through its output qubit, take
$\rho_B=|0\cdots0\rangle\!\langle0\cdots0|$, the record $\Pi_B=|0\rangle\!\langle0|_{\mathrm{out}}\otimes\mathbb{I}$,
which $\rho_B$ makes certain, and the channel $C$. The leakage $L(\rho_B)$ then equals
the acceptance probability of $C$ \cite{Kitaev2002,Watrous2009}.

\emph{(ii), membership for $\eta$.} The verifier receives a witness $\rho$, measures
$\Pi_B$ and rejects if the record is absent. It then applies the channel, through
its dilation with fresh ancillas, measures $\Pi_B$ again and accepts if the record
is absent. The acceptance probability is
$\Tr[\Pi_B\rho\Pi_B]\,L\bigl(\frac{\Pi_B\rho\Pi_B}{\Tr[\Pi_B\rho]}\bigr)=\Tr\Bigl[{\rho\,\Pi_B\bigl(\mathbb{I}-\Lambda^{\dagger}(\Pi_B)\bigr)\Pi_B}\Bigr]$,
which is at most $\eta$ and equals $\eta$ for an eigenvector of the largest
eigenvalue (\hyperref[S-prop:eta]{Proposition~\ref*{S-prop:eta}}). The two cases of the promise are separated by
$b-a$, and standard amplification gives bounded error \cite{Kitaev2002}.

\emph{(ii), membership for $\delta$.} The witness consists of a sign qubit and a
state $\rho$ of the system. The verifier first measures the sign qubit in the
computational basis and obtains $s\in\{+,-\}$. With probability $\frac{1}{2}$ it then
measures $\Pi_B$ on the system, and otherwise it applies the channel and measures
$\Pi_B$. For $s=+$, it accepts if $\Pi_B$ holds in the first branch or fails in the
second, and for $s=-$ it accepts on the complementary outcomes. For a definite
sign and the operator $X=\Pi_B-\Lambda^{\dagger}(\Pi_B)$, the acceptance probability is
$\frac{1}{2}\pm\frac{1}{2}\Tr[\rho X]$, whose largest value over $\rho$ and $s$ is
$\frac{1}{2}+\frac{1}{2}\|X\|_{\infty}=\frac{1}{2}+\frac{\delta}{2}$, since $X$ is self-adjoint.
Measuring the sign qubit first turns any witness that is entangled with it
into a mixture of witnesses with definite signs, so by convexity no witness
exceeds $\frac{1}{2}+\frac{\delta}{2}$. The two cases are separated by
$\frac{b-a}{2}\geqslant\frac{1}{\mathrm{poly}}$.

\emph{(ii), hardness.} Let $V$ be a polynomial-size verifier acting on a witness
register $\mathsf W$ and ancillas $\mathsf A$ initialised in $|0\rangle$, and let
$\Pi_{\mathrm{acc}}$ project its output qubit onto acceptance. Deciding whether some
witness is accepted with probability at least $1-\epsilon$, or every witness with
probability at most $\epsilon$, is $\mathrm{QMA}$-complete. Amplification reaches
$\epsilon=\frac{1}{10}$ with polynomial overhead \cite{Kitaev2002,Watrous2009}. Adjoin a
qubit $\mathsf R$ and define the channel $U=V^{\dagger}CV$, where $C$ flips $\mathsf R$ upon
acceptance. Since $C^{2}=\mathbb{I}$, the channel is self-inverse. Let the record be
$\Pi=\mathbb{I}_{\mathsf W}\otimes|0\rangle\!\langle0|_{\mathsf A}\otimes|0\rangle\!\langle0|_{\mathsf R}$, whose range
consists of the vectors $|\psi\rangle|0\rangle|0\rangle$. For such a unit vector, let
$|\phi\rangle=V|\psi,0\rangle$, let $p=\|\Pi_{\mathrm{acc}}\phi\|^{2}$ be its acceptance
probability, and let $|\chi\rangle=\Pi_{\mathsf A}V^{\dagger}\Pi_{\mathrm{acc}}|\phi\rangle$, where
$\Pi_{\mathsf A}$ projects the ancillas onto $|0\rangle$. The component of
$U|\psi,0,0\rangle$ in the range of $\Pi$ is $\bigl({|\psi,0\rangle-|\chi\rangle}\bigr)|0\rangle$. The relations
$\langle\psi,0|\chi\rangle=p$ and $p^{2}\leqslant\|\chi\|^{2}\leqslant p$ give the leakage
$L=2p-\|\chi\|^{2}$ in the interval $[p,2p-p^{2}]$. Maximising over $\psi$ gives
$p_{\max}\leqslant\eta\leqslant2p_{\max}$, where $p_{\max}$ is the largest acceptance probability,
and \hyperref[S-prop:unitary]{Proposition~\ref*{S-prop:unitary}} with $U=U^{\dagger}$ gives $\delta^{2}=\eta$. Accepting instances
therefore have $\eta\geqslant1-\epsilon$ and $\delta\geqslant\sqrt{1-\epsilon}$, and rejecting
instances have $\eta\leqslant2\epsilon$ and $\delta\leqslant\sqrt{2\epsilon}$. The verifiers above accept general CPTP
channels, which contain the unitary channels, so the problems are complete for both classes of
channels.

\emph{(iii).} The circuit of the membership proof of (i) reports an absent record with probability
$L(\rho_B)$, so deciding $L(\rho_B)>0$ is in $\mathrm{NQP}$. Conversely, the hardness construction of (i)
turns an arbitrary polynomial-size circuit into an instance whose leakage equals its acceptance
probability, so deciding $L(\rho_B)>0$ is $\mathrm{NQP}$-hard. The question $L(\rho_B)=0$ is its complement.
Fenner, Green, Homer and Pruim proved that $\mathrm{NQP}=\mathrm{coC_{=}P}$ for algebraic amplitudes and that
this class is hard for the polynomial hierarchy under randomised reductions \cite{Fenner1999}.
Hadamard and Toffoli gates suffice for this hardness, since the amplitude that they produce for a
fixed outcome is a difference of path counts divided by a power of $\sqrt{2}$. The hierarchy is closed
under complements, so the same holds for $\mathrm{coNQP}$.
\end{proof}

Janzing, Wocjan and Beth proved two related problems $\mathrm{QMA}$-complete
\cite{Janzing2005}. Non-identity check asks whether a circuit acts as a
multiple of the identity on the whole space. Non-equivalence check asks whether
two circuits, restricted to a promised common invariant subspace, coincide up
to a phase. The certification of $\eta$ or $\delta$ presupposes no invariant
subspace. It tests whether a single unitary leaves $\operatorname{ran}\Pi_B$ invariant at
all, as quantified by the off-diagonal block
$\bigl\|{(\mathbb{I}-\Pi_B)\,U\,\Pi_B}\bigr\|_{\infty}$ of \hyperref[S-eq:etaeqdelta]{Eq.~(\ref*{S-eq:etaeqdelta})}. The channel may act arbitrarily inside $\operatorname{ran}\Pi_B$ and inside
$\operatorname{ran}(\mathbb{I}-\Pi_B)$. It is therefore an instance of neither problem, and
\hyperref[S-thm:complexity]{Theorem~\ref*{S-thm:complexity}} shows that it is equally hard. The contrast between parts (i) and (ii) is the computational
counterpart of the hierarchy of Supplementary Note~\ref{S-sn:criterion}. The state-dependent
leakage is an expectation value that a quantum computer estimates efficiently,
whereas a certificate valid for every $\Pi_B$-certain state requires a
worst-case optimisation. Unless $\mathrm{QMA}=\mathrm{BQP}$, no efficient quantum algorithm
estimates the worst case to inverse-polynomial precision. By \hyperref[S-thm:sc]{Theorem~\ref*{S-thm:sc}}, $\eta$ is the
largest sure-loss rate over all $\Pi_B$-certain states, so this worst-case price
defines the $\mathrm{QMA}$-complete problem. Part (iii) removes the gap of
part (i). An efficient quantum algorithm for the exact question would place the polynomial
hierarchy in $\mathrm{BQP}$. A test with a finite tolerance solves the problem with a gap
(Supplementary Note~\ref{S-sn:networks:additive}).

\subsection{Additivity of the decrements}
\label{S-sn:networks:additive}

The operational loss of Supplementary Note~\ref{S-sn:dutchbook} depends on the state that
enters each channel, and the decrements of the channels add up along a chain.

\begin{stheorem}[Chain additivity]
\label{S-thm:additive}
Let $\rho_1=\rho$ and $\rho_{i+1}=\Lambda_i(\rho_i)$, and let
$\Delta_i=\Tr[\rho_i\Pi_B]-\Tr[\rho_{i+1}\Pi_B]=\Delta_{\Pi_B}(\rho_i;\Lambda_i)$ be the signed
decrement of channel $i$. Then
\begin{equation}
\sum_{i=1}^{N}\Delta_i=\Tr[\rho_1\Pi_B]-\Tr[\rho_{N+1}\Pi_B],
\label{S-eq:additive}
\end{equation}
which equals the total leakage $L_{\mathrm{tot}}(\rho_1)=1-\Tr\bigl[{\Lambda_N\circ\cdots\circ\Lambda_1(\rho_1)\Pi_B}\bigr]$
when $\rho_1$ is $\Pi_B$-certain. A decrement can be negative, when a later channel
restores weight to the range of $\Pi_B$. It equals the leakage of its channel when
the state entering the channel is $\Pi_B$-certain.
\end{stheorem}

\begin{proof}
The sum telescopes. The definition of the adjoint gives
$\Tr[\rho_{i+1}\Pi_B]=\Tr\bigl[\rho_i\Lambda_i^{\dagger}(\Pi_B)\bigr]$, so
$\Delta_i=\Tr\Bigl[{\rho_i\bigl(\Pi_B-\Lambda_i^{\dagger}(\Pi_B)\bigr)}\Bigr]$, which is the leakage of channel $i$ when
$\Tr[\rho_i\Pi_B]=1$. \hyperref[S-prop:deficit]{Proposition~\ref*{S-prop:deficit}}(iv) gives a negative decrement.
\end{proof}

Each term of \hyperref[S-eq:additive]{Eq.~(\ref*{S-eq:additive})} is an expectation value measured on the state
that enters the channel. Certifying a chain therefore requires neither the global
channel nor a tomographic reconstruction of the composite process.
\hyperref[S-crit:support]{Criterion~\ref*{S-crit:support}} removes from the classical bookkeeping every channel that acts
only on registers disjoint from the record. The remaining classical work is
counted in arithmetic operations. Suppose that the chain is compiled into $N$
gates of constant arity, such as one- and two-qubit gates. Suppose further that
the record operator, propagated backwards through the gates in the Heisenberg
picture, stays supported on at most $w$ qubits after every step. It then has at most
$4^{w}$ Pauli components, and a gate on a constant number of qubits updates them
in $O(4^{w})$ arithmetic operations, so the $N$ steps cost $O(N\,4^{w})$ operations.
A dense superoperator on $w$ qubits would cost $O(16^{w})$ operations per step
instead.

The identity \hyperref[S-eq:additive]{Eq.~(\ref*{S-eq:additive})} supports three estimation tasks.
\emph{End-to-end cumulative deficit.} When only the net deficit
$1-\Tr[\rho_{N+1}\Pi_B]$ from a $\Pi_B$-certain state $\rho_1$ is needed, a reading of
$\Pi_B$ at the terminal output after all $N$ channels suffices. Hoeffding's
inequality \cite{Hoeffding1963} then requires
$m_{\mathrm e}=\bigl\lceil\frac{1}{2\epsilon^{2}}\ln\frac{2}{\eta_{\mathrm f}}\bigr\rceil=O\bigl(\epsilon^{-2}\log\frac{2}{\eta_{\mathrm f}}\bigr)$
shots of depth $N$ for precision $\epsilon$ with failure probability
$\eta_{\mathrm f}$. \emph{Joint per-channel tolerance testing.} Certifying every
individual channel to additive precision $\epsilon$ simultaneously, as \hyperref[S-sn:crit]{Criterion~\ref*{S-sn:crit}}
requires of each channel, uses the $N$ intermediate expectation values. A union
bound over the two-sided Hoeffding inequalities of the $N$ channels requires
$m_{\mathrm j}=\bigl\lceil\frac{1}{2\epsilon^{2}}\ln\frac{2N}{\eta_{\mathrm f}}\bigr\rceil=O\bigl(\epsilon^{-2}\log\frac{2N}{\eta_{\mathrm f}}\bigr)$
readouts per channel, or $O\bigl(N\epsilon^{-2}\log\frac{2N}{\eta_{\mathrm f}}\bigr)$ in total.
\emph{Sum of the decrements.} If each of the $N$ channel terms is estimated from $m$
independent binary readouts and the estimates are added, Hoeffding's
inequality bounds the error of the summed estimate by
\begin{equation}
\Pr\Bigl(\bigl|\widehat L_{\mathrm{tot}}-L_{\mathrm{tot}}\bigr|\geqslant\epsilon\Bigr)
\leqslant 2\exp\!\left(-\frac{2m\epsilon^2}{N}\right).
\end{equation}
An additive precision $\epsilon$ with failure probability at most $\eta_{\mathrm f}$
then requires $m=\bigl\lceil\frac{N}{2\epsilon^{2}}\ln\frac{2}{\eta_{\mathrm f}}\bigr\rceil$ readouts per channel
and
\begin{equation}
M=Nm=O\!\left(\frac{N^{2}}{\epsilon^{2}}\log\frac{2}{\eta_{\mathrm f}}\right)
\end{equation}
shots in total under equal allocation. For $N=8$, $\epsilon=0.05$ and
$\eta_{\mathrm f}=0.05$, the end-to-end deficit needs $m_{\mathrm e}=738$ shots. Joint per-channel
testing needs $m_{\mathrm j}=1154$ shots per channel and $9232$ in total, and the summed
estimate needs $m=5903$ shots per channel and $M=47224$ in total.

\emph{Audit of a triggered chain.} In the post-selected chain of \hyperref[S-thm:budget]{Theorem~\ref*{S-thm:budget}}(iii), every
selective decrement $\Delta_i$ is the difference of the probabilities of $\Pi$ in the branch states before and
after one transfer. Let each of these probabilities be estimated from $m$ readouts in its branch, and let
$\widehat\Delta_i$ be the difference of the two estimates. Hoeffding's inequality for the $2m$ independent
readouts gives $\Pr\bigl(\Delta_i\geqslant\widehat\Delta_i+t\bigr)\leqslant e^{-mt^{2}}$. With
$t=\sqrt{\frac{1}{m}\ln\frac{n-1}{\eta_{\mathrm f}}}$, the $n-1$ bounds $\Delta_i\leqslant\widehat\Delta_i+t$ hold jointly with
confidence $1-\eta_{\mathrm f}$. If each $\widehat\Delta_i+t$ is at most $\epsilon$, the conclusion of the triggered chain
fails with probability at most $(n-1)\epsilon$. The audit takes
$O\bigl(\epsilon^{-2}\log\frac{n-1}{\eta_{\mathrm f}}\bigr)$ readouts in each branch state. For $n-1=2$ and
$\epsilon=\eta_{\mathrm f}=0.05$, $m=1476$ readouts per branch state suffice when no decrement is observed. The
tolerance must refer to the decrements in the branch states, because leakages measured on fresh
$\Pi$-certain inputs need not bound them (\hyperref[S-rem:serialeta]{Remark~\ref*{S-rem:serialeta}}).

Exact admissibility, $L(\rho_B)=0$, is $\mathrm{coNQP}$-complete to decide
(\hyperref[S-thm:complexity]{Theorem~\ref*{S-thm:complexity}}(iii)) and lies beyond
certification by any finite number of shots. Operational $\epsilon$-admissibility,
$L(\rho_B)\leqslant\epsilon$, can be certified. Let $X_j\in\{0,1\}$ indicate whether the $j$th post-channel readout
falls outside $\operatorname{ran}\Pi_B$, and let $\widehat L=\frac{1}{m}\sum_{j=1}^{m}X_j$. The
one-sided Hoeffding inequality gives
\begin{equation}
\Pr\left(L(\rho_B)>\widehat L+\sqrt{\frac{\ln(1/\eta_{\mathrm f})}{2m}}\right)\;\leqslant\;\eta_{\mathrm f},
\label{S-eq:hoeffdingone}
\end{equation}
so the tolerance $L(\rho_B)\leqslant\epsilon$ is certified at confidence $1-\eta_{\mathrm f}$
whenever $\widehat L+\sqrt{\frac{\ln(1/\eta_{\mathrm f})}{2m}}\leqslant\epsilon$. For the promise problem
$L(\rho_B)\leqslant a$ against $L(\rho_B)\geqslant b$ with gap $d=b-a>0$, thresholding $\widehat L$ at
$\frac{a+b}{2}$ errs with probability at most $e^{-md^{2}/2}$ in either promise case. The
error is therefore at most $\eta_{\mathrm f}$ for $m\geqslant\frac{2}{d^{2}}\ln\frac{1}{\eta_{\mathrm f}}$, and at most
$\frac{\eta_{\mathrm f}}{2}$ in both cases for $m\geqslant\frac{2}{d^{2}}\ln\frac{2}{\eta_{\mathrm f}}$, so the thresholding
test decides the promise problem of \hyperref[S-thm:complexity]{Theorem~\ref*{S-thm:complexity}}(i). When no failure of
the record is observed, the binomial tail gives a sharper certificate, since
$(1-\epsilon)^{m}\leqslant e^{-m\epsilon}\leqslant\eta_{\mathrm f}$ for $m\geqslant\frac{1}{\epsilon}\ln\frac{1}{\eta_{\mathrm f}}$. For
$\epsilon=\eta_{\mathrm f}=0.05$ and $\widehat L=0$, \hyperref[S-eq:hoeffdingone]{Eq.~(\ref*{S-eq:hoeffdingone})} certifies
$L(\rho_B)\leqslant0.05$ at confidence $0.95$ after $m=600$ shots, whereas the binomial
tail needs only $m=60$ failure-free shots.

\section{Darwinian observers with internal structure}
\label{S-sn:encapsulated}

A friend represented by a single qubit leaves open whether the criterion behaves correctly
for observers with internal structure, as it must if it applies to every experiment that
quantum theory describes. The observer modelled here copies its outcome redundantly, and the
consistency theorem and the criteria apply to its local and collective records. The licence
holds for observers of any size, and majority voting makes the inference budget of a chain
grow exponentially with the number of copies. Imperfect control, in turn, degrades the
paradoxical signature.

The construction uses redundant pointer records as a controlled model of the
internal structure of an observer. It is motivated by quantum Darwinism, in
which information about the pointer observable of a system spreads across
fragments of the environment and becomes accessible to many observers
\cite{Zurek2009}. The model isolates one consequence of this redundancy, the
existence of several distinguishable registers that store the same recorded
value. 

\subsection{A redundantly recorded outcome}
\label{S-sn:darwin:licence}

In the protocol, a single qubit stores the friend's record. To model an
observer with internal structure, friend $F$'s outcome is copied into $n$
memory registers $M_1,\dots,M_n$ by controlled-NOT gates from the measured
register. The outcome can then be read from any single copy. Quantum
Darwinism \cite{Zurek2009} studies such redundant records and identifies
redundancy as the property that makes an outcome objective in practice. The
number $n$ serves here as a measure of the size of the observer.

For an outcome $b\in\{0,1\}$, with $\bar b=1-b$, copy $j$ stores the local record
$\Pi_j=|b\rangle\!\langle b|_{M_j}\otimes\mathbb{I}$. The copies also support collective
records. The \emph{consensus} record
$\Pi_{\wedge}=\bigwedge_{j}\Pi_j=|b\rangle\!\langle b|^{\otimes n}\otimes\mathbb{I}$ states that every copy
holds $b$, and the \emph{existential} record
$\Pi_{\vee}=\bigvee_{j}\Pi_j=\mathbb{I}-|\bar b\rangle\!\langle\bar b|^{\otimes n}\otimes\mathbb{I}$ states that at least
one copy holds $b$. For odd $n$, the \emph{majority} record $\Pi_{\mathrm{maj}}$
projects onto the computational states in which more than $\frac{n}{2}$ copies
hold $b$.

\begin{sproposition}[Licence for every size]
\label{S-prop:encap}
Let a state $\rho$ make every local record $\Pi_j$ certain.
\begin{enumerate}
\item[(i)] The filter $\Fcert(\rho)$ of \hyperref[S-thm:filter]{Theorem~\ref*{S-thm:filter}} contains every projector above the consensus record. These include each $\Pi_j$, the existential record and, for odd $n$, the majority record.
\item[(ii)] Let a superobserver's operation act non-trivially on $k$ copies, with $1\leqslant k<n$. Each copy outside the support of the operation, and the meet of these copies, satisfies \hyperref[S-crit:support]{Criterion~\ref*{S-crit:support}}, so $\delta=L(\rho)=0$. The existential record, and for $k<\frac{n}{2}$ the majority record, are entailed by that meet and keep $L(\rho)=0$, although \hyperref[S-crit:support]{Criterion~\ref*{S-crit:support}} fails for them.
\item[(iii)] Let the operation apply a Hadamard gate to every copy. The existential record then has leakage $L(\rho)=2^{-n}$ in every state that makes the consensus record certain, while its defect is $\delta=(1-2^{-n})^{\frac{1}{2}}$.
\item[(iv)] Let the operation apply a Hadamard gate to the copy $M_j$ from which the record is read. That record then has $\delta=\frac{1}{\sqrt{2}}$ for every $n$.
\end{enumerate}
\end{sproposition}

\begin{proof}
For (i), \hyperref[S-lem:support]{Lemma~\ref*{S-lem:support}} gives $\operatorname{supp}\rho\leqslant\Pi_j$ for every $j$, hence
$\operatorname{supp}\rho\leqslant\Pi_{\wedge}$, and \hyperref[S-thm:filter]{Theorem~\ref*{S-thm:filter}} places every projector above
$\Pi_{\wedge}$ in $\Fcert(\rho)$. Each $\Pi_j$ and the existential record lie above
$\Pi_{\wedge}$, and so does the majority record, because every copy holding $b$
gives a majority for $b$. For (ii), the operation acts on registers disjoint
from the remaining copies, so \hyperref[S-crit:support]{Criterion~\ref*{S-crit:support}} holds for them and for their
meet, and \hyperref[S-lem:implications]{Lemma~\ref*{S-lem:implications}} gives $\delta=0$, hence $L(\rho)=0$. A projector
$\Pi$ above that meet satisfies
$\Tr\bigl[\Lambda(\rho)\Pi\bigr]\geqslant\Tr\bigl[\Lambda(\rho)\bigwedge_{j>k}\Pi_j\bigr]=1$, so its leakage vanishes.
The existential record lies above the meet whenever $k<n$, and the majority
record whenever $n-k>\frac{n}{2}$. For (iii), let $P=|\bar b\rangle\!\langle\bar b|^{\otimes n}$, so
that $\mathbb{I}-\Pi_{\vee}=P\otimes\mathbb{I}$. By \hyperref[S-lem:support]{Lemma~\ref*{S-lem:support}}, a state that makes the
consensus record certain has the form $|b\rangle\!\langle b|^{\otimes n}\otimes\sigma$, and its
leakage is $\bigl|\langle\bar b|H|b\rangle\bigr|^{2n}=2^{-n}$. The difference
$\Lambda^{\dagger}(\Pi_{\vee})-\Pi_{\vee}=-(H^{\otimes n}PH^{\otimes n}-P)\otimes\mathbb{I}$ involves two
rank-one projectors with squared overlap $\bigl|\langle\bar b|H|\bar b\rangle\bigr|^{2n}=2^{-n}$, so
\hyperref[S-lem:rankone]{Lemma~\ref*{S-lem:rankone}} gives $\delta=(1-2^{-n})^{\frac{1}{2}}$. For (iv), the adjoint map
acts on the record $|b\rangle\!\langle b|_{M_j}\otimes\mathbb{I}$ only through the Hadamard gate on
$M_j$, so \hyperref[S-lem:rankone]{Lemma~\ref*{S-lem:rankone}} gives $\delta=\frac{1}{\sqrt{2}}$.
\end{proof}

\hyperref[S-prop:encap]{Proposition~\ref*{S-prop:encap}} shows an asymmetry between local and collective records. A local record can be erased by acting on its own register. A collective proposition is harder to
erase, since it remains certain while at least one undisturbed copy guarantees it.
The existential record keeps zero leakage when all copies but one are
disturbed, even though its defect approaches one as the number of copies
grows. The defect captures the worst-case vulnerability of a proposition under
the channel, and the leakage its fate in the given state of the observer.
Redundant records can therefore combine small leakage with a large defect. The worst case
is a superposition in which only some copies hold $b$, as in
\hyperref[S-prop:incomplete]{Proposition~\ref*{S-prop:incomplete}}.

Erasing the record of a Darwinian observer therefore requires coherent control
of every copy from which the record can be read, while control of a subset
leaves the conclusion importable. Part (iii) shows that independent rotations
of all copies still leave the existential record almost undisturbed in the
consensus state. Producing the paradoxical interference requires a measurement
that involves every copy, since tracing out a single copy decoheres the two
branches of the record.

Redundancy also protects chains of agents against noise. Let each agent of a
chain store its record in $n$ copies and read the previous agent's record by
majority vote. The agent then re-encodes the accepted value into a fresh
consensus record, so that every channel starts from a consensus record. The budget below assumes
independent and identically distributed depolarising errors on the copies.
Correlated errors, or chains without re-encoding, require a separate analysis
of the evolving joint memory state.

\begin{scorollary}[Inference budget of a Darwinian chain]
\label{S-cor:darwinbudget}
For odd $n$ and per-register depolarising noise of strength $p$ on each channel,
the majority record has, in the consensus state, the leakage
\begin{equation}
L_{\mathrm{maj}}(n,p)=\sum_{k=\frac{n+1}{2}}^{n}\binom{n}{k}
\left(\frac{p}{2}\right)^{k}\left(1-\frac{p}{2}\right)^{n-k}
\;\leqslant\;\exp\left(-\frac{n(1-p)^{2}}{2}\right).
\label{S-eq:lmaj}
\end{equation}
No chain of fewer than $\frac{1}{L_{\mathrm{maj}}}$ such channels can produce an
unconditional contradiction. The largest admissible number of channels is
$N_{\mathrm{safe}}(n,p)=\bigl\lceil\frac{1}{L_{\mathrm{maj}}}\bigr\rceil-1\geqslant\lceil e^{c}\rceil-1$, with
$c=\frac{n(1-p)^{2}}{2}$. For $n=1$, the leakage $L_{\mathrm{maj}}=\frac{p}{2}$ recovers
\hyperref[S-cor:budget]{Corollary~\ref*{S-cor:budget}}.
\end{scorollary}

\begin{proof}
The depolarising map flips each copy independently with probability
$q=\frac{p}{2}$, and the majority record fails if and only if at least
$\frac{n+1}{2}$ copies flip, which gives the sum. For the number $K$ of flips,
Hoeffding's inequality gives
$P\bigl({K\geqslant\frac{n}{2}}\bigr)\leqslant\exp\Bigl({-2n\bigl(\frac{1}{2}-q\bigr)^{2}}\Bigr)=\exp\bigl(-\frac{n(1-p)^{2}}{2}\bigr)$
\cite{Hoeffding1963}. By \hyperref[S-thm:budget]{Theorem~\ref*{S-thm:budget}}(i), a contradiction requires the
accumulated decrements to reach one, which $N$ channels of leakage $L_{\mathrm{maj}}$
reach only when $N\geqslant\frac{1}{L_{\mathrm{maj}}}$. The largest admissible integer is
$\bigl\lceil\frac{1}{L_{\mathrm{maj}}}\bigr\rceil-1$, and $\frac{1}{L_{\mathrm{maj}}}\geqslant e^{c}$ gives the lower
bound.
\end{proof}

\hyperref[S-tab:darwinbudget]{Table~\ref*{S-tab:darwinbudget}} lists the budget for two illustrative noise strengths.
The protection holds at the level of the state. The defect of the majority
record grows with $n$, because a computational state at the majority boundary
changes its majority under a single flip. For $p=0.1$, it rises from $0.05$
at $n=1$ to $0.19$ at $n=9$. The defect budget of \hyperref[S-crit:defect]{Criterion~\ref*{S-crit:defect}} therefore shrinks with redundancy, but the leakage budget of \hyperref[S-sn:crit]{Criterion~\ref*{S-sn:crit}} grows
exponentially. The exponential budget rests on fresh re-encoding at every channel
under independent noise. It is a controlled model of pointer redundancy.

\begin{table*}[htbp]
\centering
\caption{Inference budget $N_{\mathrm{safe}}(n,p)=\bigl\lceil\frac{1}{L_{\mathrm{maj}}}\bigr\rceil-1$ of a
Darwinian chain with majority voting and re-encoding (\hyperref[S-cor:darwinbudget]{Corollary~\ref*{S-cor:darwinbudget}}).}
\label{S-tab:darwinbudget}
\begin{ruledtabular}
\begin{tabular}{lrrrr}
$p$ & $n=1$ & $n=3$ & $n=5$ & $n=7$ \\
\hline
$0.02$ & $99$ & $3355$ & $101516$ & $2926802$ \\
$0.1$ & $19$ & $137$ & $863$ & $5165$ \\
\end{tabular}
\end{ruledtabular}
\end{table*}

\subsection{Degradation of the signature with size}
\label{S-sn:darwin:signature}

To observe the paradoxical outcome, the superobserver must undo the
redundancy, returning every memory copy to $|0\rangle$, before measuring the coin
and spin registers in the rotated basis. Imperfect control is first modelled
by per-register depolarising noise of strength $\varepsilon$ applied after the
decoding, and Supplementary Note~\ref{S-sn:emulation} adds noise during every gate.

\begin{sproposition}[Closed-form signature]
\label{S-prop:encapsig}
Under this model, consider the event that the outside observers obtain
$(\ok,\ok)$ on $(q_0,q_1)$ and that all $n$ uncomputed memory registers return to
$|0\rangle$. This event implements the coherent projector onto the laboratory
state $\ok$, and its probability is
\begin{equation}
p_{\ok\ok}(n,\varepsilon)=\left(1-\frac{\varepsilon}{2}\right)^{n}\,q(\varepsilon),
\qquad
q(\varepsilon)=(1-\varepsilon)^{2}\frac{a}{4}
+(1-\varepsilon)\frac{\varepsilon}{2}\left(\frac{1-2\alpha\beta}{2}+\frac{a}{2}\right)
+\frac{\varepsilon^{2}}{4}.
\label{S-eq:encapsig}
\end{equation}
At the canonical preparation, it reduces to
$p_{\ok\ok}(n,\varepsilon)=\frac{1}{12}\bigl({1-\frac{\varepsilon}{2}}\bigr)^{n}(1+2\varepsilon^{2})$.
\end{sproposition}

\begin{proof}
After noiseless decoding, the memory registers are in $|0\rangle^{\otimes n}$, in a
product with the coin and spin registers, and the noise acts independently on
every register. Depolarising noise maps the probability of reading $0$ from
$|0\rangle$ to $1-\frac{\varepsilon}{2}$, which gives the factor $\bigl({1-\frac{\varepsilon}{2}}\bigr)^{n}$. On the
coin and spin registers, the adjoint of the depolarising map sends the
projector of outcome $\ok$ to $(1-\varepsilon)$ times that projector plus
$\frac{\varepsilon}{2}\mathbb{I}$. The joint probability of $\ok$ on both registers is the
expectation of the product of two such operators in the noiseless decoded
state. Expanding the product and using \hyperref[S-eq:pokok]{Eqs.~(\ref*{S-eq:pokok})} and~\hyperref[S-eq:marginals]{(\ref*{S-eq:marginals})} gives
$q(\varepsilon)$. At $a=\frac{1}{3}$, $\alpha\beta=\frac{1}{3}$ and both marginals equal
$\frac{1}{6}$, so $q(\varepsilon)=\frac{1}{12}(1+2\varepsilon^{2})$.
\end{proof}

\begin{scorollary}[Largest observer]
\label{S-cor:nmax}
At the canonical preparation, the relative deviation of the signature from
$\frac{1}{12}$ is $1-\bigl({1-\frac{\varepsilon}{2}}\bigr)^{n}(1+2\varepsilon^{2})$, which equals $n\frac{\varepsilon}{2}$
to first order in $\varepsilon$. Requiring it not to exceed a tolerance $\tau$
limits the size of the observer to
\begin{equation}
n_{\max}=\left\lfloor
\frac{\ln\!\bigl[\frac{1-\tau}{1+2\varepsilon^{2}}\bigr]}{\ln\bigl(1-\frac{\varepsilon}{2}\bigr)}
\right\rfloor,
\label{S-eq:nmax}
\end{equation}
which for $\tau=0.05$ gives $n_{\max}=64$ at $\varepsilon=0.16\%$ and $n_{\max}=1$ at
$\varepsilon=6\%$.
\end{scorollary}

\hyperref[S-eq:encapsig]{Eq.~(\ref*{S-eq:encapsig})} holds for every $n$, and Figure~\ref{fig:darwin}a of the main
text displays it for three control errors. Noise can raise the probability of
$(\ok,\ok)$ above its ideal value, so the normalised signature
$12\,p_{\ok\ok}$ exceeds one for $n=1$ and $\varepsilon>1-\frac{1}{\sqrt{2}}\approx0.29$, since
$\bigl(1-\frac{\varepsilon}{2}\bigr)(1+2\varepsilon^{2})-1=-\varepsilon\bigl(\varepsilon^{2}-2\varepsilon+\frac{1}{2}\bigr)$. For $n=2$, the
same difference is $-\varepsilon\bigl(1-\frac{9}{4}\varepsilon+2\varepsilon^{2}-\frac{1}{2}\varepsilon^{3}\bigr)$, whose bracket is at least $0.22$ on
$[0,1]$. The signature falls with $n$, so it stays below one for every $n\geqslant2$ at every
error rate. The model applies
the noise after the decoding. In the gate-level emulation of
Supplementary Note~\ref{S-sn:emulation}, every encoding and uncomputation gate also acts on the
spin register, and errors accumulate along the ladder of controlled-NOT gates
(Figure~\ref{fig:darwin}b). A friend realised as a reversibly compiled language
model shows the same exponential dependence on the number of record registers
that differ between the two branches \cite{Zhang2026}.

\section{Contextuality-based arguments and the test case of del Rio and Renner}
\label{S-sn:ewfs}

Extended Wigner's friend paradoxes arise even without nonlocal correlations
\cite{Walleghem2025}, which makes them a test of whether the criterion extends beyond the
argument that motivated it. Walleghem et al.\ constructed such Local Friendliness arguments
from Kochen--Specker contextuality, among them the five-cycle and Peres--Mermin arguments
\cite{Walleghem2024}. In the temporal test case of del Rio and Renner \cite{delRio2024}, an
observer learns and later verifies a prediction while a superobserver may act on the
original laboratory.

\subsection{Contextuality-based arguments}
\label{S-sn:ewfs:context}

Contextuality is the impossibility of assigning outcomes to measurements
independently of the compatible measurements performed alongside them
\cite{Kochen1967}. In the five-cycle protocol, five friends measure in sequence
a qutrit prepared in $|\chi\rangle=\frac{1}{\sqrt{3}}(1,1,1)^{T}$. Each friend projects
onto one of the Klyachko vectors \cite{Klyachko2008}
$v_1=\frac{1}{\sqrt{3}}(1,-1,1)^{T}$, $v_2=\frac{1}{\sqrt{2}}(1,1,0)^{T}$,
$v_3=(0,0,1)^{T}$, $v_4=(1,0,0)^{T}$ and $v_5=\frac{1}{\sqrt{2}}(0,1,1)^{T}$. A
superobserver reverses each measurement before the next begins. Consecutive
vectors are orthogonal, so consecutive projectors commute and the corresponding
measurements are compatible. The statistics give
$P(11|A_1,A_2)=P(11|A_3,A_4)=0$ and $P(00|A_2,A_3)=P(00|A_4,A_5)=0$. Conditional on
$A_1=1$, an outcome of probability $\frac{1}{9}$, these four relations force
$A_2=0$, $A_3=1$, $A_4=0$ and $A_5=1$. The chain therefore predicts
$P(01|A_5,A_1)=0$, where the first index refers to $A_5$ and the second to $A_1$,
whereas the Born rule gives $P(01|A_5,A_1)=\frac{1}{9}$. \hyperref[S-thm:budget]{Theorem~\ref*{S-thm:budget}}(iii) prices this chain
without reference to a memory. Let $P_1,\dots,P_4$ and $\Pi$ project onto $A_1=1$, $A_2=0$,
$A_3=1$, $A_4=0$ and $A_5=1$. The decrements of $\Pi$ at $A_3=1$, $A_2=0$ and
$A_1=1$ are $\frac{1}{2}$, $0$ and $\frac{1}{2}$, so $L_{\mathrm{chain}}=1$, and the price is
$\frac{1}{9}\cdot1=P(01|A_5,A_1)$. The selective maps follow the inferences from $A_4$ back to $A_1$, against the order in
which the friends measure. In the Frauchiger--Renner chain, the two orders coincide.
The price here therefore belongs to the compatible contexts in the state
$|\chi\rangle$ alone.

An additional register makes the context $(A_5,A_1)$ operationally accessible.
As in the construction of Walleghem et al.\ \cite{Walleghem2024}, the outcome of
$A_1$ is encoded in an auxiliary qubit that is maximally entangled with a
further party. The auxiliary register keeps an accessible record of the first
outcome while the superobserver reverses the local measurement interaction.
The joint statistics of the context $(A_5,A_1)$ can therefore be evaluated after
friend 1's local memory has been reset. The auxiliary register is included in
the state and the circuit, and it is distinct from the local memory register on
which the criterion is evaluated.

To evaluate record disturbance independently of the outcome, the memory
encoding distinguishes the ready state from both records. Let $|r\rangle$ be the
ready state and $|m_0\rangle$, $|m_1\rangle$ two record states, with
$\langle r|m_b\rangle=0$ and $\langle m_0|m_1\rangle=0$. For a projective measurement
$\{P_i,\mathbb{I}-P_i\}$, the measurement-and-recording unitary $U_i$ acts on the ready
subspace as
\begin{equation}
U_i\bigl(|\psi\rangle|r\rangle\bigr)=(\mathbb{I}-P_i)|\psi\rangle|m_0\rangle+P_i|\psi\rangle|m_1\rangle .
\end{equation}
The superobserver then applies $U_i^{\dagger}$, which returns the memory to $|r\rangle$
in either branch, orthogonal to the recorded value. For the record projector
$\Pi_i^{(b)}=\mathbb{I}\otimes|m_b\rangle\!\langle m_b|$, the leakage is
\begin{equation}
L_i^{(b)}=1-\Tr\!\left[U_i^{\dagger}\rho_iU_i\,\Pi_i^{(b)}\right]=1,
\end{equation}
where $\rho_i$ is the state after the recording, conditional on outcome $b$. Both
outcomes therefore leak with $L=1$ when their records are reversed.

The Peres--Mermin protocol \cite{Peres1990,Mermin1990} uses state-independent
contextuality through nine two-qubit observables, arranged in a square whose
rows multiply to $\mathbb{I}$ and whose columns multiply to $\mathbb{I}$, $\mathbb{I}$ and $-\mathbb{I}$. A
friend measures a row, the superobserver reverses the measurement, and a friend
measures a column, and the argument requires the row record to persist across
the reversal. For each observable $O_j$ of the row, a qutrit memory $M_j$ with
ready state $|r\rangle$ and orthogonal record states $|m_{+}\rangle$ and $|m_{-}\rangle$
records the outcome through
\begin{equation}
U_j\bigl(|\psi\rangle|r\rangle_{M_j}\bigr)=P_{+}^{(j)}|\psi\rangle|m_{+}\rangle_{M_j}+P_{-}^{(j)}|\psi\rangle|m_{-}\rangle_{M_j},
\qquad P_{\pm}^{(j)}=\frac{\mathbb{I}\pm O_j}{2}.
\end{equation}
The observables of a row commute, so the row measurement $U_{\mathrm{row}}=U_3U_2U_1$
is well defined. For a recorded row value $s=(s_1,s_2,s_3)$, the record projector
is $\Pi^{(s)}=\mathbb{I}\otimes|m_{s_1}m_{s_2}m_{s_3}\rangle\!\langle m_{s_1}m_{s_2}m_{s_3}|$, and the
state after the recording, conditional on $s$, is proportional to
$P^{(s)}|\psi\rangle|m_{s_1}m_{s_2}m_{s_3}\rangle$ with $P^{(s)}=\prod_jP_{s_j}^{(j)}$. The
reversal maps it to $P^{(s)}|\psi\rangle|rrr\rangle$, which is orthogonal to every
record state, so
\begin{equation}
L^{(s)}=1-\Tr\bigl[U_{\mathrm{row}}^{\dagger}\rho^{(s)}U_{\mathrm{row}}\,\Pi^{(s)}\bigr]=1
\end{equation}
for every recorded value, and the import of the row record is refused.

If the superobserver reveals the friend's record instead of reversing the
measurement, the memory register remains undisturbed, \hyperref[S-crit:support]{Criterion~\ref*{S-crit:support}}
holds, and $\delta=0$ licenses every empirically available correlation. In both
constructions, the contradiction requires a recorded outcome to be imported
across a reversal that erases the corresponding memory record. With record
states orthogonal to the ready state, these imports incur unit leakage and are
refused, while revealing the record leaves the corresponding projector
invariant. The criterion therefore excludes neither contextuality nor the
correlations that demonstrate it. It identifies the channels across which an
inference would require a record to remain available after its erasure.

\subsection{The learnt-prediction experiment}
\label{S-sn:ewfs:lpe}

Del Rio and Renner proposed a test case for restrictions of (C)
\cite{delRio2024,Polychronakos2024}. Alice and Bob share the Bell state
$\frac{1}{\sqrt{2}}\bigl({|00\rangle+|11\rangle}\bigr)$. Bob measures one qubit, records the outcome $y$
and sends Alice the prediction that Alice's measurement of the other qubit will
match $y$. Alice
accepts the prediction and later confirms it, and Wigner chooses when to
measure Bob's entire laboratory, qubit and memory. A restriction to past
destructive measurements blocks the import if Wigner acts before Bob's
prediction, and its extension to future measurements blocks it whenever
Wigner measures.

The model has four registers, Bob's qubit, Bob's memory, Alice's qubit and the
register that stores the prediction. Bob's record is the projector $\Pi_B=|1\rangle\!\langle1|$ on Bob's
memory. Alice changes the basis of the prediction register, and Wigner's
destructive measurement applies Hadamard gates to Bob's qubit and memory. If
Wigner abstains, the channel that precedes Alice's inference acts only on the
prediction register, so \hyperref[S-crit:support]{Criterion~\ref*{S-crit:support}} holds and $\delta=0$. If Wigner
measures before the prediction, the rotation lies in the causal past of the
inference, and \hyperref[S-lem:rankone]{Lemma~\ref*{S-lem:rankone}} gives $\delta=\frac{1}{\sqrt{2}}$. If Wigner
measures after the prediction has been sent, whether before or after Alice's
verification, the measurement lies outside the causal past of the inference. It
acts on registers disjoint from Alice's qubit, so $\delta=0$. In this test case, the
criterion agrees with the restriction to past measurements that del Rio and
Renner advocate. An intervention after
Alice's verification does not belong to the channel that precedes the
inference, so it cannot alter the admissibility of the inference
retroactively. Here, the restriction follows from the causal structure of the process.

The agreement does not extend to the Frauchiger--Renner protocol. As the same
authors note, a restriction to past destructive measurements blocks no step of
that argument, because no agent there draws a conclusion after being measured
coherently. \hyperref[S-sn:crit]{Criterion~\ref*{S-sn:crit}} refuses the transfer from $\bar F$ to $F$, because its channel
also includes the recipient's own measurement.

\section{Gate-level noisy circuit emulation}
\label{S-sn:emulation}

The analytical models of the preceding notes apply noise at a single stage. A gate-level
emulation of the key circuits lets it act during every gate and serves as a numerical model
of noisy hardware. The leakage measurements emulated here apply without change to processors
on which agent-like friends already run inside Local Friendliness circuits \cite{Laux2026}.

Every circuit is compiled into single-qubit rotations and controlled-NOT gates.
A gate on a set $S$ of qubits is followed by the depolarising channel
$\rho\mapsto(1-e)\rho+e\,\frac{\mathbb{I}_S}{2^{|S|}}\otimes\Tr_S\rho$, with $e=e_1$ for
single-qubit gates and $e=e_2$ for two-qubit gates. Each measured bit is
flipped with probability $e_m$. The corresponding average gate infidelities are
$\frac{e_1}{2}$ and $\frac{3e_2}{4}$. Two parameter sets are compared,
$(e_1,e_2,e_m)=(1.5\times10^{-4},1.5\times10^{-3},10^{-3})$, of the order reported for
trapped-ion processors \cite{Moses2023}, and $(10^{-3},10^{-2},10^{-2})$, of the
order reported for superconducting processors \cite{AbuGhanem2025}. The
emulation computes the output distribution of each circuit from its density
matrix and then draws $10^{5}$ shots with a fixed seed. The
quoted uncertainties are binomial standard errors. For $\GLF$, a bootstrap of
the shots with $200$ replicates reproduces the standard error to within $3\%$.

Four families of circuits are emulated. In the first, the weak complementary
readout
\begin{equation*}
U_\gamma=H_R\,\mathrm{CNOT}_{R\to E}\,R_y^{(E)}(2\gamma)\,\mathrm{CNOT}_{R\to E}\,H_R=\exp(-i\gamma X_R\otimes Y_E)
\end{equation*}
is run for $\gamma\in\bigl\{0,\frac{\pi}{40},\dots,\frac{\pi}{4}\bigr\}$. The leakages follow from the inputs
$|0\rangle$ and $|1\rangle$ with $R$ read out. The bias follows from the inputs $|{\pm}\rangle$
with $E$ read in the $X$ basis. The estimator is the signed contrast
\begin{equation}
\hat v_{\pm}\;\coloneqq\;\frac{1}{2}\Bigl(\widehat{\langle X_E\rangle}_{+}-\widehat{\langle X_E\rangle}_{-}\Bigr),
\label{S-eq:vhat}
\end{equation}
where $\widehat{\langle X_E\rangle}_{\pm}$ is the mean of the $\pm1$ outcomes of $X_E$
over the $m=10^{5}$ shots with input $|{\pm}\rangle$, with the standard error
\begin{equation*}
\mathrm{se}(\hat v_{\pm})\;=\;\frac{1}{2}\left(\frac{1-\widehat{\langle X_E\rangle}_{+}^{2}}{m}+\frac{1-\widehat{\langle X_E\rangle}_{-}^{2}}{m}\right)^{1/2}.
\end{equation*}
For the depolarising model, the difference of the two noisy probe states
remains proportional to $X_E$ for every $\gamma$, so $X_E$ stays the
Helstrom-optimal observable. The contrast
$v_{\pm}=\frac{1}{2}\bigl({\langle X_E\rangle_{+}-\langle X_E\rangle_{-}}\bigr)$ of the noisy probe states
therefore equals their trace-distance bias $\Vis(\Lambda_E^{\mathrm{noisy}})$ identically. The basis change and the readout flips of the
measurement scale $\langle X_E\rangle$ by $(1-e_1)(1-2e_m)$, so that
\begin{equation*}
\mathbb{E}\bigl[\hat v_{\pm}\bigr]\;=\;(1-e_1)(1-2e_m)\,\Vis(\Lambda_E^{\mathrm{noisy}})\;\leqslant\;\Vis(\Lambda_E^{\mathrm{noisy}}).
\end{equation*}
Direct density-matrix evaluation confirms this identity and the bound
$\Vis(\Lambda_E^{\mathrm{noisy}})^{2}+(1-2\bar L)^{2}\leqslant1$ on the noisy density matrices at
every $\gamma$. In the noiseless family $V_\gamma$, the contrast equals $\Vis$. At $\gamma=0$,
the probe holds no information, so $\Vis(\Lambda_E^{\mathrm{noisy}})=0$, and the estimate
fluctuates symmetrically about zero. The trapped-ion value $\hat v_{\pm}=-0.00303\pm0.00224$ lies within
$1.4$ standard errors of zero. In the second, the encoded protocol of \hyperref[S-prop:encoding]{Proposition~\ref*{S-prop:encoding}} runs on
four qubits, the coin $C$, the coin friend's memory $M_{\bar F}$, the spin $S$ and
the spin friend's memory $M_F$. The preparation applies $R_y\bigl(2\arccos\sqrt a\bigr)$
to $C$ and a controlled-NOT gate from $C$ to $M_{\bar F}$. It then applies the
controlled-Hadamard gate from $C$ to $S$, compiled as a controlled-NOT gate
between the rotations
$R_y\bigl(\frac{\pi}{4}\bigr)$ and $R_y\bigl(-\frac{\pi}{4}\bigr)$ of $S$. A controlled-NOT gate from $S$ to
$M_F$ completes it. Setting $1$ reads the memory,
and settings $2$ and $3$ undo the recording, apply $R_y(-\theta)$ to the system and
read it. The nine setting pairs use the angles of \hyperref[S-tab:glfsettings]{Table~\ref*{S-tab:glfsettings}} at
$a=\frac{1}{3}$. The coin record is also prepared and read from
$M_{\bar F}$ after it has crossed either the safe channels of spin preparation and
spin measurement or the logical Hadamard gate. The logical Hadamard gate undoes
the recording, applies $H$ and redoes the recording. In the third, the Darwinian
ladder on $n+2$ qubits prepares $\Bigl|\psi\bigl(\frac{1}{3}\bigr)\Bigr\rangle$ and copies $F$'s record
into $n$ memories with $n$ controlled-NOT gates. It then applies the same gates
in reverse order, applies Hadamard gates to both systems and reads every
qubit.
The estimator of the signature is $12$ times the frequency of the outcome
$(1,1,0,\dots,0)$, for $n=1,\dots,8$.

In the fourth, the refused transfer of \hyperref[S-prop:frimports]{Proposition~\ref*{S-prop:frimports}} runs on five qubits. The coin is
prepared in $|1\rangle$ and recorded, the spin is prepared and $F$ records it. A further
controlled-NOT gate copies $z$ from $M_F$ into a register outside $F$'s laboratory, which makes
$F$'s outcome definite, and a reading of this register selects the branch $z=+\frac{1}{2}$. $W$'s coherent
measurement then undoes $F$'s recording, applies $H$ and reads $S$. The frequency of $w=\ok$ in the
branch estimates $L_{\mathrm{sel}}$. For the whole chain, $\bar W$'s coherent measurement of the coin
laboratory precedes $W$'s, and the branch $\bar w=\ok$ is selected as well, which gives
$L_{\mathrm{chain}}$ (without noise, conditioning on $\bar w=\ok$ and $z=+\frac{1}{2}$ leaves the same state
$|\ok_{\bar L}1_L\rangle$ as it does for the preparation $\bigl|\psi\bigl(\frac{1}{3}\bigr)\bigr\rangle$, because $z=+\frac{1}{2}$ implies $r=\text{tails}$). The trigger probability $P_\psi(\bar w=\ok)$ and the direct probability of $(\ok,\ok)$ are read from
the encoded protocol at $a=\frac{1}{3}$ with coherent measurements. The standard error of the price
follows from its two factors by linear propagation.

\begin{table*}[htbp]
\centering
\caption{Gate-level emulation of the key circuits. For each noise set, the
first entry is the expectation of the estimator computed from the density
matrix, and the second is the estimate from $10^{5}$ shots per circuit with
its standard error. The decline per copy is the least-squares slope over
$n=1,\dots,8$, fitted to the density-matrix values and, with weights, to the shot
estimates. The noisy Helstrom bias $\Vis(\Lambda_E^{\mathrm{noisy}})$ is computed from the density matrix alone.}
\label{S-tab:emulation}
\small
\begin{ruledtabular}
\begin{tabular}{lccc}
Quantity & Ideal & Trapped-ion set & Superconducting set \\
\hline
$\GLF$ at $a=\frac{1}{3}$ & $0.7627$ & $0.6892$;\; $0.7101\pm0.0096$ & $0.2055$;\; $0.2013\pm0.0103$ \\
Coin-record leakage, safe channels & $0$ & $0.0018$;\; $0.0017\pm0.0001$ & $0.0151$;\; $0.0148\pm0.0003$ \\
Coin-record leakage, logical Hadamard & $0.5$ & $0.5000$;\; $0.4998\pm0.0011$ & $0.5000$;\; $0.5008\pm0.0011$ \\
Readout at $\gamma=\frac{\pi}{4}$, mean leakage $\bar L$ & $0.5$ & $0.5000$;\; $0.5003\pm0.0011$ & $0.5000$;\; $0.5016\pm0.0011$ \\
Readout at $\gamma=\frac{\pi}{4}$, contrast $\hat v_{\pm}$ & $1$ & $0.9943$;\; $0.9943\pm0.0002$ & $0.9562$;\; $0.9567\pm0.0007$ \\
Readout at $\gamma=\frac{\pi}{4}$, Helstrom bias & $1$ & $0.9965$ & $0.9767$ \\
Signature $12\,p_{\ok\ok}$ at $n=8$ & $1$ & $0.9787$;\; $0.9647\pm0.0103$ & $0.8452$;\; $0.8412\pm0.0097$ \\
Decline of $12\,p_{\ok\ok}$ per copy & $0$ & $0.32\%$;\; $(0.64\pm0.16)\%$ & $2.3\%$;\; $(2.37\pm0.16)\%$ \\
Leakage of $w=\fail$ from $\bar F$ to $F$, branch $z=+\frac{1}{2}$ & $0.5$ & $0.5000$;\; $0.5028\pm0.0022$ & $0.5000$;\; $0.4984\pm0.0022$ \\
Chain price $P_\psi(\bar w=\ok)\,L_{\mathrm{chain}}$ & $0.0833$ & $0.0845$;\; $0.0836\pm0.0008$ & $0.0920$;\; $0.0905\pm0.0008$ \\
Direct probability $P_\psi(\bar w=\ok,w=\ok)$ & $0.0833$ & $0.0837$;\; $0.0851\pm0.0009$ & $0.0860$;\; $0.0856\pm0.0009$ \\
\end{tabular}
\end{ruledtabular}
\end{table*}

\hyperref[S-tab:emulation]{Table~\ref*{S-tab:emulation}} collects the results. The encoded circuits violate the
genuine Local Friendliness facet for both noise sets, by $74$ and $20$ standard
errors. The coin record leaks with probability close to $\frac{1}{2}$ across the
logical Hadamard gate, as \hyperref[S-prop:frimports]{Proposition~\ref*{S-prop:frimports}}(iii) predicts for a second reading
of the record. The refused transfer leaks one half in the branch $z=+\frac{1}{2}$ for both noise
sets, because depolarising noise favours neither value of $w$. Without the copy of $z$, $F$'s recording
remains reversible, and the same circuits return $w=\ok$ with probability $0.0039$ and $0.0286$ in the
density-matrix evaluation. Gate noise alone therefore accounts for less than $3\%$, and the loss of one
half comes from $F$'s definite outcome. In the density-matrix values, the
price of the chain lies above $\frac{1}{12}$, since gate noise raises the trigger probability from
$\frac{1}{6}$ to $0.1690$ and $0.1840$. It
also exceeds the direct probability of $(\ok,\ok)$, the right-hand side of
\hyperref[S-eq:chainprice]{Eq.~(\ref*{S-eq:chainprice})}, because the inferences of the chain hold only approximately in the
noisy state (\hyperref[S-rem:chainstable]{Remark~\ref*{S-rem:chainstable}}). Across the safe
channels, the measured leakage is set by readout and preparation errors. The density-matrix
evaluation also computes the noisy Helstrom bias $\Vis(\Lambda_E^{\mathrm{noisy}})$ directly
on the noisy probe states. Every readout point satisfies
$\Vis(\Lambda_E^{\mathrm{noisy}})^{2}+(1-2\bar L_{\mathrm{noisy}})^{2}\leqslant1$, with largest values
$0.9930$ and $0.9539$ over $\gamma$ for the two noise sets. Each shot estimate lies
inside the allowed region or within three standard errors of its boundary
(Figure~\ref{fig:tradeoff} of the main text). A least-squares fit to the
density-matrix values over $n=1,\dots,8$ gives a decline of the Darwinian signature
by $0.32\%$ per copy for the trapped-ion set and $2.3\%$ for the superconducting
set. A weighted fit to the shot estimates
gives $(0.64\pm0.16)\%$ and $(2.37\pm0.16)\%$ per copy, which differ from the
density-matrix slopes by $2.0$ and $0.5$ standard errors. Figure~\ref{fig:darwin}b of
the main text shows both, with lines joining the density-matrix values.

\clearpage
\bibliography{refs}

\end{document}